\documentclass[a4paper,12pt]{article}
\pdfoutput=1
\usepackage{bbm}
\usepackage{amsfonts,amsthm,amsmath,amssymb,latexsym,graphics,braket,color,ascmac,subfigure,caption}
\usepackage[dvipdfm]{graphicx}
\usepackage{bm}
\usepackage{cite}
\usepackage{booktabs}
\usepackage[backref=page]{hyperref}
\renewcommand{\Re}{\operatorname{Re}}
\renewcommand{\Im}{\operatorname{Im}}
\numberwithin{equation}{section}
\begin{document}
\begin{titlepage}
\begin{flushright}
{\small \today}
 \\
\end{flushright}

\begin{center}

\vspace{1cm}

\hspace{3mm}{\bf \Large Non-equilibrium dynamics of multi-entropy \vspace{2mm}\\ in quantum many-body systems} \\[3pt] 

\vspace{1cm}

\renewcommand\thefootnote{\mbox{$\fnsymbol{footnote}$}}
Takanori {Anegawa}${}^{1}$\footnote{takanegawa@gmail.com},
Akihiro {Miyata}${}^{2,3}$\footnote{
a.miyata@maizuru-ct.ac.jp},
Shota {Suzuki}${}^{4}$\footnote{
chso25001@g.nihon-u.ac.jp}, and
Kotaro {Tamaoka}${}^{4}$\footnote{tamaoka.kotaro@nihon-u.ac.jp}\\
\vspace{5mm}

${}^{1}${\small \sl Yonago College, National Institute of Technology
Yonago, Tottori 683-8502, Japan}\\
${}^{2}${National Institute of Technology, Maizuru College, Kyoto 625-8511, Japan}\\
${}^{3}${Yukawa Institute for Theoretical Physics, Kyoto University, Kyoto 606-8502, Japan}\\
${}^{4}${\small \sl Department of Physics, College of Humanities and Sciences, Nihon University, \\Sakura-josui, Tokyo 156-8550, Japan}\\

\end{center}

\vspace{5mm}

\noindent
\abstract
We study the time evolution of multi-entropy in thermofield double
(TFD) states for various quantum many-body systems. In holographic CFTs, the genuine multi-entropy can grow
linearly even after all the entanglement entropies have saturated,
probing the continued growth of the Einstein-Rosen bridge.
In the free Dirac fermion CFT at high temperature, each connected
overlap of two intervals in the quasi-particle picture contributes
a universal constant to the second R\'enyi genuine multi-entropy.
We confirm this numerically by extending the correlator method to canonical purifications and time-evolved TFD states.
We also observe appreciable growth of this quantity in both an
interacting integrable spin chain and the quartic SYK model.
This paper is the extended version of \cite{Anegawa:2026yee} and
presents many new physical results. These include a universal relation between holographic multi-entropy and the entanglement wedge cross section, a link between stepwise
changes in the growth rate and the black hole interior, and
asynchronous evolution of the genuine multi-entropy and mutual
information beyond holography, among others.
\end{titlepage}
\setcounter{footnote}{0}
\renewcommand\thefootnote{\mbox{\arabic{footnote}}}
\tableofcontents
\flushbottom
\section{Introduction and Summary}

The entanglement entropy is a basic probe of non-equilibrium dynamics in
quantum many-body systems: its growth after a quantum quench describes
how an isolated system approaches thermal
equilibrium~\cite{Calabrese:2005in,Calabrese:2007rg,Kim:2013etb,Nahum:2016muy}.
It also plays a central role in the AdS/CFT
correspondence~\cite{Maldacena:1997re}, where the Ryu-Takayanagi formula
and its covariant generalization~\cite{Ryu:2006bv,Hubeny:2007xt} equate
the entanglement entropy of a boundary region with the area of a bulk
extremal surface. This relation has led to the idea that the bulk
spacetime emerges from the entanglement structure of the boundary
state~\cite{VanRaamsdonk:2010pw,Maldacena:2013xja}.

In the AdS/CFT correspondence, the real-time dynamics of entanglement is therefore tied
to the dynamics of spacetime, and especially to the black hole
interior. The thermofield double (TFD)
state of two copies of a
holographic CFT is dual to the two-sided eternal black
hole~\cite{Maldacena:2001kr}. In particular, evolving the TFD state forward in time on both boundaries can be viewed as a global quench. Under this evolution, the Einstein-Rosen bridge connecting the two
exteriors grows linearly in time. This behavior is reflected in the
linear growth of the entanglement entropy of a region with components
on both boundaries~\cite{Hartman:2013qma}. For finite subsystems, however, the
entanglement entropy saturates at a time of the order of the subsystem
size, when the extremal surface no longer passes through the interior.
On the other hand, even after this saturation, the Einstein-Rosen bridge keeps growing as long as the semiclassical description is valid.
This mismatch, summarized by the phrase ``entanglement is not
enough''~\cite{Susskind:2014moa}, motivated the proposal that relates
the size of the interior to holographic complexity~\cite{Susskind:2014rva}. 

Since the entanglement entropy probes only bipartite entanglement for pure states, it is natural to ask whether multi-partite entanglement can capture
the continued growth of the black hole interior after the entropy
saturates. Indeed, recent work in holography has suggested the importance of
multi-partite entanglement. The monogamy of mutual
information~\cite{Hayden:2011ag} had led to the conjecture that the
entanglement among boundary regions is mostly bipartite at leading order
in $1/G_N$~\cite{Cui:2018dyq}. However, the entanglement wedge cross
section~\cite{Takayanagi:2017knl,Nguyen:2017yqw} and a natural candidate of the boundary dual,
the reflected entropy~\cite{Dutta:2019gen}, showed that this is not the
case: holographic states must contain a large amount of tri-partite
entanglement~\cite{Akers:2019gcv}, as quantified, for instance, by the
Markov gap~\cite{Hayden:2021gno}. In quantum many-body systems, the
Markov gap takes universal values in the ground states of
$(1+1)$-dimensional critical systems~\cite{Zou:2020bly} and of
$(2+1)$-dimensional topological phases with ungappable
edges~\cite{Siva:2021cgo}.

A natural multi-partite generalization of the entanglement entropy called multi-entropy has been introduced by~\cite{Gadde:2022cqi} (see also~\cite{Penington:2022dhr}). While multi-entropy is defined for general $q$-parties, in this paper, we will focus on the $q=3$ case as the simplest generalization.
For a
normalized pure state $|\psi\rangle$ on three parties $A$, $B$ and $C$,
the tri-partite $n$-th R\'enyi multi-entropy is defined by
\begin{equation}
 S^{(3)}_n(A:B:C)=\frac{1}{n(1-n)}\log Z^{(3)}_n,\qquad
 Z^{(3)}_n=\langle\psi|^{\otimes n^2}\,
 \Sigma_A(g_A)\,\Sigma_B(g_B)\,|\psi\rangle^{\otimes n^2}.
 \label{eq:intro-multi-entropy}
\end{equation}
Here the $n^2$ replicas are labeled by the sites $(x_1,x_2)$ of an
$n\times n$ periodic lattice, $g_A$ and $g_B$ are the cyclic shifts
$x_1\to x_1+1$ and $x_2\to x_2+1$, and $\Sigma_X(g)$ permutes the
replicas of the party $X$ by $g$. The same construction for two parties
gives the R\'enyi entropy $S_n$. The multi-entropy is defined by
$S^{(3)}=\lim_{n\to1}S^{(3)}_n$ and is symmetric in the three parties.
For holographic states, it was proposed in~\cite{Gadde:2022cqi} that
$S^{(3)}$ is given by $1/(4G_N)$ times the area of the minimal web of
codimension-two surfaces that is anchored on the boundaries of the three
regions and divides the bulk into three parts, each adjacent to one of
them~\footnote{The status of this proposal is more subtle than that of the
Ryu-Takayanagi formula. For integer $n>2$, the bulk saddle breaks part
of the replica symmetry~\cite{Penington:2022dhr}, so the
Lewkowycz-Maldacena argument~\cite{Lewkowycz:2013nqa} does not apply
directly to the multi-entropy. See~\cite{Gadde:2024taa} for a more
general analysis of when replica symmetry is preserved in the bulk in
AdS$_3$/CFT$_2$.}. In AdS$_3$, this web is a network of geodesics joined at trivalent
junctions, where they meet at angles
$2\pi/3$~\cite{Gadde:2022cqi,Harper:2024ker}.

Since the multi-entropy also receives contributions from bipartite
entanglement, it is useful to consider the genuine
multi-entropy~\cite{Iizuka:2024pzm,Iizuka:2025ioc}
\begin{equation}
 \mathrm{GM}^{(3)}_n(A:B:C)=S^{(3)}_n(A:B:C)
 -\frac12\bigl[S_n(A)+S_n(B)+S_n(C)\bigr],
 \label{eq:intro-GM}
\end{equation}
which vanishes for any state that consists only of bipartite
entanglement between pairs of the three parties. We write
$\mathrm{GM}^{(3)}=\lim_{n\to1}\mathrm{GM}^{(3)}_n$. For $n=2$, the
multi-entropy requires no analytic continuation, and the genuine
multi-entropy can be written as~\cite{Liu:2024ulq,Iizuka:2025ioc,Iizuka:2025elr}
\begin{equation}
 \mathrm{GM}^{(3)}_2(A:B:C)
 =\frac12\Bigl[S_R^{(2,2)}(A:B)-I_2(A:B)\Bigr],
 \label{eq:intro-GM2}
\end{equation}
where $S_R^{(2,2)}$ is the R\'enyi reflected entropy with both replica
indices equal to two and $I_2$ is the second R\'enyi mutual information.
It is thus one half of a R\'enyi analogue of the Markov gap. See
also~\cite{Iizuka:2026qqg,Iizuka:2026ahd} for the junction law of the
genuine multi-entropy.

The multi-entropy and its generalizations have since been studied
extensively: in
holography~\cite{Gadde:2023zzj,Gadde:2024taa,Iizuka:2024pzm,Iizuka:2025ioc,Iizuka:2025caq,Iizuka:2025bcc,Yuan:2024yfg,Iizuka:2025elr,Anegawa:2025prn,Chen:2026rew},
in random tensor networks and random
states~\cite{Penington:2022dhr,Akers:2024pgq,Hu:2026bhg,Akella:2026bci,Iizuka:2025pqq},
in conformal field theories and other many-body
systems~\cite{Harper:2024ker,Harper:2025uui,Berthiere:2025toi,
Camargo:2026xrd,Tasuki:2026hti,Iizuka:2026mlw,Zhang:2026pkk,
Czech:2026jil,Czech:2026dgm,Akella:2026nbc,Ma:2026wrv,
Camargo:2026mtd},
and in topological phases and topological field
theories~\cite{Liu:2024ulq,Sohal:2026tpv,Akella:2026rbe,
Yuan:2025dgx,Melnikov:2026tka,Chang:2026uds}.

Most of these studies concern static situations, such as vacuum and
ground states, static black holes, and random states. Much less is known
about how multi-partite entanglement is generated and redistributed in
real time.
This is in contrast to the entanglement entropy, whose linear growth after a
quench is well understood both in integrable systems, in terms of the
quasi-particle picture~\cite{Calabrese:2005in,Calabrese:2007rg}, and in
chaotic and holographic
systems~\cite{Liu:2013iza,Kim:2013etb,Nahum:2016muy,Mezei:2016wfz}. The
study of the real-time dynamics of multi-partite entanglement has started
only recently.
Tri-partite entanglement in quantum dynamics was studied
in~\cite{Berthiere:2024sio,Zhou:2026mvi}, and the multi-party
entanglement signals of~\cite{Balasubramanian:2024ysu}
in~\cite{Balasubramanian:2025jhq}. Multi-partite measures including the
multi-entropy were studied after local quenches~\cite{Fujiki:2026qdt},
in the AdS$_3$-Vaidya geometry~\cite{Ju:2026lst}, and in other
non-equilibrium settings~\cite{Liu:2026cec,Gaudin:2026xcj}. 

In the companion paper~\cite{Anegawa:2026yee}, we pointed out that
multi-partite entanglement continues to probe the black hole interior
after the entanglement entropy has saturated.
We divided the TFD state into an interval $A$ in the left CFT, an
interval $B$ in the right CFT, and the remainder $C$, and showed that in
the BTZ black hole the genuine multi-entropy
$\mathrm{GM}^{(3)}(A:B:C)$ continues to grow linearly after all the
entanglement entropies, and hence all the mutual informations among the
three parties, have saturated. The geodesic network that computes
$S^{(3)}$ stretches through the Einstein-Rosen bridge and keeps probing
the growing interior until a network lying outside the horizon takes
over. The multi-entropy of black holes in AdS$_3$/CFT$_2$ was studied
earlier in~\cite{Anegawa:2025prn}; see
also~\cite{Iizuka:2026kbo,Anegawa:2026npk,Anegawa:2026hjf,Basu:2026yir,Basu:2026wik} for related
studies of wormholes with multi-partite entanglement.

The purpose of this paper is twofold. First, we give a detailed account
of the holographic computation of~\cite{Anegawa:2026yee} and extend it
to more general configurations of the subsystems. Second, we study the
same quantity in non-holographic many-body systems, in order to clarify
which features of its dynamics are universal and which are
characteristic of holographic theories. To this end, we consider the
time evolution of the TFD state in the free Dirac fermion CFT, in free
and interacting fermion chains, and in the Sachdev-Ye-Kitaev (SYK)
model~\cite{Sachdev:1992fk,KitaevTalks,Maldacena:2016hyu}. In the
holographic CFT we consider the limit $n\to1$ and assume that, in
time-dependent geometries, $S^{(3)}$ is given by the extremal geodesic
network of the smallest length, in analogy with the covariant
prescription for the entanglement entropy~\cite{Hubeny:2007xt}. In the
other systems we mainly consider $n=2$ and use~\eqref{eq:intro-GM2}. 

\subsection*{Summary of results}
Throughout this paper, $A$ and $B$ are subsystems of the left and right
copies of the TFD state, $C$ is the remainder, and the state is evolved
with left and right Hamiltonian, $H_L+H_R$. Our main results are summarized as follows.

\begin{itemize}
\item \textbf{Multi-entropy and entanglement wedge cross section}\\
Using the embedding-space formalism, we first clarify the geometry of
geodesic networks in locally AdS$_3$ spacetimes
(Section~\ref{subsec:holo-embedding-space}).
This leads to a universal relation between the holographic multi-entropy in
a particular phase and the entanglement wedge cross section
(Section~\ref{subsec:holo-ewcs}):
\begin{equation}
 S^{(3)}\big|_{\text{t-channel}}(A:B:C)
 =\bigl[S(AB)+E_W(A:B)\bigr]\big|_{\text{connected}}
 +\frac{1}{4G_N}\log\frac{16}{27}.
 \label{eq:intro-ewcs}
\end{equation}
Here ``t-channel'' denotes the phase of the multi-entropy given by the
geodesic network with two trivalent junctions, and ``connected'' means
that $S(AB)$ and $E_W(A:B)$ are evaluated on the two geodesics
connecting $A$ and $B$ and on their common perpendicular. This relation implies that the Markov gap
and the genuine tri-partite multi-entropy probe essentially the same
aspects of multi-partite entanglement away from the phase transition. Importantly, on the other hand, the phase transition of the holographic multi-entropy does not
coincide with that of $S(AB)$ and the entanglement wedge cross section: the
t-channel network can remain dominant even after the connected phase has
ceased to dominate $S(AB)$. This mismatch is the origin of the dynamics
described next.
We also derive~\eqref{eq:intro-ewcs} in the CFT, where $E_W$
comes from the semiclassical conformal block and the constant from both the
three-point coefficients of the twist operators and the normalization of the conformal block.

\item \textbf{Growth after the entanglement entropies have saturated}\\
For intervals $A$ and $B$ facing each other on the two boundaries of the
BTZ black hole at high temperature, the dominant network at early times
connects the two boundaries through the Einstein-Rosen bridge. As the
bridge grows, the legs of the network stretch while the segment between
the junctions shrinks, and $S^{(3)}$ grows linearly in time. At first, this
growth is cancelled by that of $S(C)/2$, and the genuine multi-entropy
stays at the constant value contributed by the two junctions. Once the
extremal surface for $S(C)$ has moved out of the interior,
all the entanglement entropies and mutual informations are constant, while
the network still follows the geodesics through the interior, which are no
longer minimal for the entanglement entropy. From then on, the genuine
multi-entropy grows linearly at a rate equal to twice the thermal entropy
density, until a network lying outside the horizon takes over.
Such a
window exists when $A$ and $B$ together occupy more than half of the
total system. We extend the result of~\cite{Anegawa:2026yee} to
intervals of different sizes and find that the late-time value is
largest when $A$, $B$ and $C$ have the same size. For displaced intervals of equal size, we also find a regime in which
the genuine multi-entropy grows linearly in two stages while all the
entanglement entropies remain constant. The growth rate doubles when
the second pair of junctions of the four-vertex network crosses the
horizon.

\item \textbf{Overlap counting for free fermions and the effect of interactions}\\
In the free Dirac fermion CFT and in the free fermion chain
(Sections~\ref{sec:freefermionCFT} and~\ref{sec:spin-chain}), the
behavior is qualitatively different. In the quasi-particle picture, the
entangled pairs shared by $A$ and $B$ are those emitted from the overlap
of $A$ with $B$ displaced by the distance $2t$ traveled by a pair. The
mutual information is proportional to the length of this overlap. The
genuine multi-entropy $\mathrm{GM}^{(3)}_2$, in contrast, only counts
its connected components: at high temperature each component contributes
$\tfrac12\log2$, a universal number fixed by the three-point coefficient
of the twist operators~\cite{Harper:2024ker,Tasuki:2026hti}, which is
the free-field counterpart of the junction contribution in holography.
Therefore, $\mathrm{GM}^{(3)}_2$ is piecewise constant and never grows
linearly.
On a
circle, the overlap can have two components and $\mathrm{GM}^{(3)}_2$
reaches $\log2$. We derive these results by decomposing the replica
manifold into long cylinders, and confirm them in the hopping chain
using the correlator method~\cite{cheong2003manybodydensitymatricesfree,Peschel_2003,Bueno:2020vnx,Siva:2021cgo},
which we extend to canonical purifications and to time-evolved TFD
states. For displaced intervals, the chain shows additional plateaus,
which suggest that left- and right-moving quasi-particles contribute
separately. We also find that $\mathrm{GM}^{(3)}_2$ grows appreciably even
in the interacting integrable chain (Section~\ref{subsec:interacting-TFD}), indicating
that such growth does not require integrability breaking.

\item \textbf{Block size and alignment in the SYK model}\\
Even in the quadratic SYK model, which is free and integrable, $\mathrm{GM}^{(3)}_2$ grows significantly (Section~\ref{sec:syk}).
For small aligned blocks $A$ and $B$, whose fermion mode labels match across the two copies, $\mathrm{GM}^{(3)}_2$ is in fact larger at late times in the quadratic model than in the chaotic quartic model.
As we vary the common block size, the late-time value in the quartic model closely follows the average for Haar-random pure states~\cite{Iizuka:2025ioc} and reaches its maximum when the three subsystems have comparable dimensions.
Near this maximum, $\mathrm{GM}^{(3)}_2$ is considerably larger than in the quadratic model.
We also compare aligned and shifted blocks for a nearly balanced partition in the quartic model.
For aligned blocks, $\mathrm{GM}^{(3)}_2$ grows as the mutual information $I_2(A:B)$ decreases substantially.
By the time $I_2(A:B)$ saturates, $\mathrm{GM}^{(3)}_2$ is already close to its late-time value.
When we shift $B$ to minimize the number of shared mode labels, $\mathrm{GM}^{(3)}_2$ grows by nearly the same amount even though $I_2(A:B)$ stays close to its initial value.

\end{itemize}

These results suggest that a universal constant contribution from each
connected overlap of $A$ and $B$ is common to the free and holographic CFTs.
We also find that, in both the holographic CFT and the quartic SYK model,
the genuine multi-entropy can grow while the mutual information remains
nearly constant. In the holographic CFT, this mismatch in their time
evolution manifests itself as sustained linear growth of the genuine
multi-entropy after the mutual information has saturated, reflecting
the continued growth of the Einstein-Rosen bridge. 

\subsection*{Organization of the paper}

In Section~\ref{sec:holo}, we study the holographic CFT. After
developing the embedding-space formalism for geodesic networks
(Section~\ref{subsec:holo-embedding-space}) and deriving the relation to
the entanglement wedge cross section (Section~\ref{subsec:holo-ewcs}),
we analyze aligned and displaced intervals in the BTZ black hole
(Section~\ref{subsec:holo-examples}). In
Section~\ref{sec:freefermionCFT}, we study the free Dirac fermion CFT on
the thermal cylinder and on the torus. In Section~\ref{sec:spin-chain},
we present the correlator method and the numerical results for
free and interacting fermion chains. In Section~\ref{sec:syk}, we study
the SYK model. Section~\ref{sec:discussion} is devoted to discussion.
Appendix~\ref{app:displaced-embedding} contains the analytic
construction of the four-vertex network, and
Appendix~\ref{app:four-vertex-numerics} its numerical check.

\paragraph{Note added}
After obtaining the results of Section~\ref{sec:freefermionCFT}, we
became aware of an interesting work~\cite{Tasuki:2026hti}, which computes the tri-partite
R\'enyi multi-entropy of the compact boson in the vacuum state. At finite
temperature, the replica surface in Section~\ref{sec:freefermionCFT} of ours is a genus-five cover of
the thermal torus. For the compact boson at the Dirac radius, which
corresponds to a sum over the fermion spin structures, the winding-sum
method of~\cite{Tasuki:2026hti} can be applied to express the ratio
in~\eqref{eq:GMratio} in terms of period integrals on this cover and its
quotients.
In this paper, we focus on the high-temperature limit and use a
decomposition of the replica manifold into cylinders, which makes the
physical origin and analytic expression of the result more transparent.
\newpage
\section{Holographic CFT}
\label{sec:holo}
In this section, we study the time evolution of the tri-partite
multi-entropy for intervals on opposite boundaries of the BTZ black hole.
In Section~\ref{subsec:holo-embedding-space}, we first compute the
length of a geodesic network with two trivalent junctions in embedding
space.
In Section~\ref{subsec:holo-ewcs}, we relate the length of this network to
the entanglement wedge cross section and rederive the same relation from the CFT.
In Section~\ref{subsec:holo-examples}, we consider aligned and displaced
intervals on the left and right boundaries.
For displaced intervals, a network with four junctions also becomes
relevant. Its construction is given in
Appendix~\ref{app:displaced-embedding}.
\subsection{Embedding space formalism}
\label{subsec:holo-embedding-space}
We first derive some useful relations for geodesic networks in the embedding
space $\mathbb{R}^{2,2}$. Setting the AdS radius to one, we represent AdS$_3$ as
\begin{align}
    X\cdot X=-(X^0)^2-(X^1)^2+(X^2)^2+(X^3)^2=-1.
    \label{eq:embedding-hyperboloid}
\end{align}
For a spacelike geodesic parametrized by proper length $s$, we have
\begin{align}
    \dot X(s)\cdot\dot X(s)=1,
\end{align}
where the dot denotes the derivative with respect to $s$. Varying
\eqref{eq:embedding-hyperboloid} and differentiating it with respect to $s$,
we obtain
\begin{align}
    X\cdot\delta X=0,\qquad X\cdot\dot X=0,\qquad
    X\cdot\ddot X=-1.
\end{align}
Since the geodesic equation requires $\ddot X$ to be normal to the
hyperboloid, namely $\ddot X^A\propto X^A$, the last relation fixes $\ddot
X^A=X^A$. The solution is
\begin{align}
    X^A(s)=X^A(0)\cosh s+\dot X^A(0)\sinh s.
    \label{eq:embedding-geodesic}
\end{align}
\subsubsection*{A trivalent junction}
Let us next consider three geodesic segments $X_i(s)$ $(i=1,2,3)$ meeting at
a junction $J=X_i(0)$, where $s$ increases away from the junction. Requiring
the total length to be stationary under a variation $\delta J$ of the
junction with the other endpoints fixed, we obtain
\begin{align}
    \left(\sum_{i=1}^3\dot X_i(0)\right)\cdot\delta J=0,
    \qquad J\cdot\delta J=0.
\end{align}
Since $\delta J$ is an arbitrary vector tangent to the hyperboloid at $J$,
the sum of the tangent vectors must be proportional to $J$:
\begin{align}
    \sum_{i=1}^3\dot X_i^A(0)=\lambda J^A,
    \qquad \lambda\in\mathbb R.
\end{align}
Contracting this with $J$ and using $J\cdot\dot X_i(0)=0$, we find
$\lambda=0$. Therefore, the junction condition reads
\begin{align}
    \sum_{i=1}^3\dot X_i^A(0)=0.
    \label{eq:embedding-junction}
\end{align}
Squaring $\dot X_i(0)+\dot X_j(0)=-\dot X_k(0)$ for distinct $i,j,k$,
and using $\dot X_i(0)\cdot\dot X_i(0)=1$, we obtain
\begin{align}
    \dot X_i(0)\cdot\dot X_j(0)=-\frac12\qquad(i\ne j).
    \label{eq:embedding-angle}
\end{align}
Since the Gram matrix $G_{ij}\equiv\dot X_i(0)\cdot\dot X_j(0)$ has
eigenvalues $0$, $3/2$ and $3/2$, the three tangent vectors span a spacelike
two-plane, in which they meet at angles $2\pi/3$.

For a segment ending on the asymptotic boundary, the geodesic
\eqref{eq:embedding-geodesic} approaches the null direction $J+\dot X_i(0)$
as $s\to\infty$. Denoting the null vector of its boundary endpoint by
$P_i\propto J+\dot X_i(0)$ with $-J\cdot P_i>0$, we find
\begin{align}
    \dot X_i^A(0)=\frac{P_i^A}{-J\cdot P_i}-J^A.
    \label{eq:embedding-boundary-tangent}
\end{align}
For two such segments attached to the same junction,
\eqref{eq:embedding-angle} then reads
\begin{align}
    \dot X_i(0)\cdot\dot X_j(0)
    &=1+\frac{P_i\cdot P_j}{(-J\cdot P_i)(-J\cdot P_j)}
      =-\frac12,\nonumber\\
    (-J\cdot P_i)(-J\cdot P_j)&=\frac23(-P_i\cdot P_j).
    \label{eq:embedding-pair-product}
\end{align}
To express this relation in terms of lengths, we regulate the boundary
points as $X=r_bP+O(1/r_b)$ with a radial cutoff $r_b$. Since the geodesic
distance between two points $X_i$ and $X_j$ is
$\operatorname{arccosh}(-X_i\cdot X_j)$, the regulated lengths are, up to
terms that vanish as $r_b\to\infty$,
\begin{align}
    L(J,P_i)&=\log r_b+\log(-2J\cdot P_i),\nonumber\\
    L(P_i,P_j)&=2\log r_b+\log(-2P_i\cdot P_j).
    \label{eq:embedding-lengths}
\end{align}
Substituting \eqref{eq:embedding-pair-product}, we obtain
\begin{align}
    L(J,P_i)+L(J,P_j)
    =L(P_i,P_j)+2\log\frac{2}{\sqrt3}.
    \label{eq:embedding-pair-length}
\end{align}
Note that this relation holds as long as the segments $i$ and $j$ end on the
boundary; the third segment may end on another junction in the bulk.
\subsubsection*{Distance between two trivalent junctions}

\begin{figure}[tbp]
\centering
\includegraphics[width=0.98\linewidth]{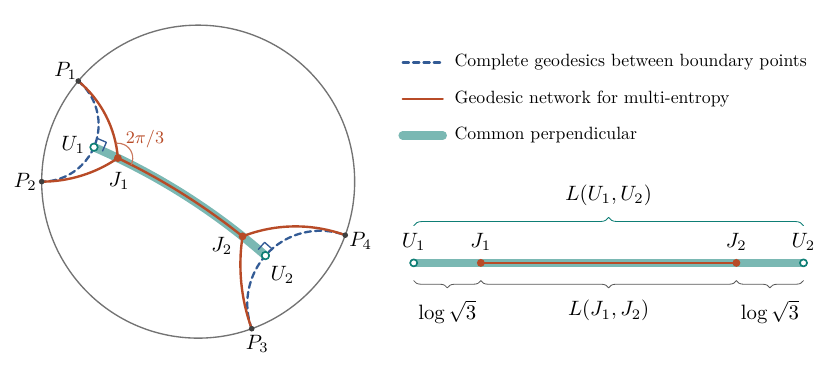}
\caption{Geodesic network with two junctions in a generic (asymmetric)
configuration. The dashed blue curves are the complete geodesics connecting
$(P_1,P_2)$ and $(P_3,P_4)$. The extension of the internal segment $J_1J_2$
is their common perpendicular, whose feet are $U_1$ and $U_2$.
The junction condition fixes
$L(U_1,J_1)=L(J_2,U_2)=\log\sqrt3$. Interestingly, the common perpendicular is related to the entanglement wedge cross section.}
\label{fig:embedding-common-perpendicular}
\end{figure}
Let us next consider a network with four external legs, two trivalent
junctions and one internal segment, shown in
Figure~\ref{fig:embedding-common-perpendicular}. We call it the
``t-channel'' network. To determine the length of the internal segment, we
relate it to the geodesics connecting the boundary endpoints.
Suppose that the first two segments at a junction $J$ end on the boundary
points $P_1$ and $P_2$. From \eqref{eq:embedding-junction} and
\eqref{eq:embedding-boundary-tangent}, we have
\begin{align}
    \frac{P_1}{-J\cdot P_1}+\frac{P_2}{-J\cdot P_2}
    &=2J-\dot X_3(0),\nonumber\\
    \frac{P_1}{-J\cdot P_1}-\frac{P_2}{-J\cdot P_2}
    &=\dot X_1(0)-\dot X_2(0).
    \label{eq:embedding-boundary-plane}
\end{align}
The first combination lies both in the plane spanned by $P_1$ and $P_2$ and
in the plane spanned by $J$ and $\dot X_3(0)$, while the second one is
orthogonal to $J$ and $\dot X_3(0)$ by \eqref{eq:embedding-angle}. Since the
geodesic containing the third segment lies in the latter plane, it
intersects the plane spanned by $P_1$ and $P_2$ at a point proportional to
$2J-\dot X_3(0)$. Comparing this with \eqref{eq:embedding-geodesic}, we find
that the intersection is at
\begin{align}
    \tanh s=-\frac12,\qquad s=-\log\sqrt3.
    \label{eq:embedding-foot-location}
\end{align}
The negative sign means that this point, which we denote by $U$, lies on the
extension of the third segment beyond the junction:
\begin{align}
    U^A\equiv X_3^A(-\log\sqrt3)
    &=\frac{2J^A-\dot X_3^A(0)}{\sqrt3}\nonumber\\
    &=\frac{1}{\sqrt3}\left(
      \frac{P_1^A}{-J\cdot P_1}+\frac{P_2^A}{-J\cdot P_2}\right).
    \label{eq:embedding-foot}
\end{align}
On the other hand, the complete geodesic connecting $P_1$ and $P_2$, which
extends to the boundary on both sides, is given by
\begin{align}
    X^A(s)=\frac{e^sP_1^A+e^{-s}P_2^A}{\sqrt{-2P_1\cdot P_2}},
    \qquad -\infty<s<\infty.
    \label{eq:embedding-complete-geodesic}
\end{align}
It is the intersection of the plane spanned by $P_1$ and $P_2$ with the
hyperboloid, and $X\cdot X=-1$ and $\dot X\cdot\dot X=1$ follow from
$P_i\cdot P_i=0$.
Using \eqref{eq:embedding-pair-product}, one can check that the point $U$ in
\eqref{eq:embedding-foot} lies on this geodesic at
\begin{align*}
    s_\ast=\frac12\log\frac{-J\cdot P_2}{-J\cdot P_1},
    \qquad X^A(s_\ast)=U^A.
\end{align*}

The two geodesics intersect orthogonally at $U$. Indeed, the second
combination in \eqref{eq:embedding-boundary-plane}, $\dot X_1(0)-\dot
X_2(0)$, is tangent to the complete geodesic at $U$, since it lies in the
plane spanned by $P_1$ and $P_2$ and is orthogonal to $U$. On the other
hand, the tangent vector of the extended third segment at $U$ is
\begin{align}
    \dot X_3(-\log\sqrt3)=\frac{-J+2\dot X_3(0)}{\sqrt3}.
\end{align}
It is orthogonal to $\dot X_1(0)-\dot X_2(0)$ by \eqref{eq:embedding-angle}.
Namely, $U$ is the foot of the perpendicular from $J$ to the complete
geodesic. Since $s$ is the proper length, \eqref{eq:embedding-foot-location}
implies that the distance between $U$ and the junction is
\begin{align}
    L(U,J)=\log\sqrt3.
    \label{eq:embedding-foot-distance}
\end{align}

Let us now apply this result to the t-channel network, whose junctions $J_1$
and $J_2$ are attached to $(P_1,P_2)$ and $(P_3,P_4)$, respectively.
Extending the internal segment beyond each junction, we reach the feet $U_1$
and $U_2$ on the complete geodesics connecting $(P_1,P_2)$ and $(P_3,P_4)$.
In other words, the extended internal segment is the common perpendicular of
these two geodesics. Since the four points are ordered as $U_1,J_1,J_2,U_2$
along it, we obtain
\begin{align}
    L(U_1,U_2)
    &=L(U_1,J_1)+L(J_1,J_2)+L(J_2,U_2)\nonumber\\
    &=L(J_1,J_2)+\log3.
    \label{eq:embedding-internal-length}
\end{align}
Thus the length of the internal segment is $L(U_1,U_2)-\log3$, and the
t-channel network exists only for $L(U_1,U_2)>\log3$.

It remains to express the length of the common perpendicular in terms of the
boundary points. Let $U_1(s_1)$ and $U_2(s_2)$ be points on the complete
geodesics \eqref{eq:embedding-complete-geodesic} for $(P_1,P_2)$ and
$(P_3,P_4)$, respectively. The geodesic connecting them is the common
perpendicular when its length, $L(U_1,U_2)=\operatorname{arccosh}(-U_1\cdot
U_2)$, is stationary with respect to $s_1$ and $s_2$:
\begin{align}
    \frac{\partial(-U_1\cdot U_2)}{\partial s_1}
    =\frac{\partial(-U_1\cdot U_2)}{\partial s_2}=0.
    \label{eq:embedding-perpendicular-stationarity}
\end{align}
This leads to
\begin{align}
    e^{2(s_1+s_2)}=\frac{-P_2\cdot P_4}{-P_1\cdot P_3},
    \qquad
    e^{2(s_1-s_2)}=\frac{-P_2\cdot P_3}{-P_1\cdot P_4}.
\end{align}
Substituting these into $-U_1\cdot U_2$, we find
\begin{align}
    L(U_1,U_2)=\operatorname{arccosh}\!\left[
    \frac{\sqrt{(-P_1\cdot P_3)(-P_2\cdot P_4)}
          +\sqrt{(-P_1\cdot P_4)(-P_2\cdot P_3)}}
         {\sqrt{(-P_1\cdot P_2)(-P_3\cdot P_4)}}\right].
    \label{eq:embedding-common-perpendicular}
\end{align}
This result can also be written in terms of the cross ratios. For the
ordering of the endpoints in
Figure~\ref{fig:embedding-common-perpendicular}, we define $z$ and $\bar z$
by
\begin{align}
    z\bar z
    &=\frac{(-P_1\cdot P_4)(-P_2\cdot P_3)}
            {(-P_1\cdot P_3)(-P_2\cdot P_4)},\nonumber\\
    (1-z)(1-\bar z)
    &=\frac{(-P_1\cdot P_2)(-P_3\cdot P_4)}
            {(-P_1\cdot P_3)(-P_2\cdot P_4)}.
    \label{eq:embedding-cross-ratios}
\end{align}
Note that $z$ and $\bar z$ are independent real variables in Lorentzian
signature. For $0<z,\bar z<1$, \eqref{eq:embedding-common-perpendicular}
splits into the holomorphic and anti-holomorphic parts:
\begin{align}
    L(U_1,U_2)
    &=\operatorname{arccosh}\!\left[
      \frac{1+\sqrt{z\bar z}}{\sqrt{(1-z)(1-\bar z)}}\right]
      \nonumber\\
    &=\frac12\log\frac{1+\sqrt z}{1-\sqrt z}
      +\frac12\log\frac{1+\sqrt{\bar z}}{1-\sqrt{\bar z}}.
    \label{eq:embedding-cross-ratio-length}
\end{align}
Note that \eqref{eq:embedding-internal-length} and
\eqref{eq:embedding-common-perpendicular} determine the length of the
internal segment without solving for the positions of $J_1$ and $J_2$, and
without assuming any reflection symmetry.

Finally, by \eqref{eq:embedding-pair-length}, the total length of the two
legs attached to each junction is equal to the length of the complete
geodesic connecting their endpoints plus $2\log(2/\sqrt3)$. Adding the
length of the internal segment, we obtain
\begin{align}
    &\sum_{i=1}^{2}L(J_1,P_i)+\sum_{i=3}^{4}L(J_2,P_i)+L(J_1,J_2)
    \nonumber\\
    &\qquad=L(P_1,P_2)+L(P_3,P_4)+L(U_1,U_2)+\log\frac{16}{27}.
    \label{eq:embedding-network-length}
\end{align}
Here the constant comes from $4\log(2/\sqrt3)-\log3=\log(16/27)$. Together
with \eqref{eq:embedding-common-perpendicular}, this gives the total length
in terms of the four boundary points only. For the BTZ black hole, each
boundary point has images under $\phi\sim\phi+2\pi$, and the $P_i$ should be
understood as points on the covering space; the choice of the images
specifies how the network winds around the horizon.

\subsection{Connection to the entanglement wedge cross section}
\label{subsec:holo-ewcs}
The above result is directly related to the entanglement wedge cross
section~\cite{Takayanagi:2017knl,Nguyen:2017yqw}. Suppose that the complete
geodesics connecting $(P_1,P_2)$ and $(P_3,P_4)$ form the RT surface for
$AB$, so that the entanglement wedge of $AB$ is connected. Then their common
perpendicular is nothing but the minimal cross section of the entanglement
wedge separating $A$ and $B$, and we have
\begin{align}
    L(P_1,P_2)+L(P_3,P_4)&=4G_NS(AB),\nonumber\\
    L(U_1,U_2)&=4G_NE_W(A:B).
\end{align}
Dividing \eqref{eq:embedding-network-length} by $4G_N$, we obtain
\begin{align}
    S^{(3)}\big|_{\text{t-channel}}(A:B:C)
    &=\bigl[S(AB)+E_W(A:B)\bigr]\big|_{\text{connected}}
      +\frac{1}{4G_N}\log\frac{16}{27},
    \label{eq:embedding-ewcs-relation}
\end{align}
where $C$ is the complement of $AB$. As in \eqref{eq:intro-ewcs}, the
left-hand side is evaluated on the t-channel network, and ``connected''
means that $S(AB)$ and $E_W(A:B)$ are evaluated on the above geodesics and
their common perpendicular, whether or not they are the minimal ones. Of
course, the left-hand side gives the multi-entropy only when this network
satisfies the homology condition and is the minimal one. Note that the phase
transition of $S^{(3)}$ does not coincide in general with that of $S(AB)$
and $E_W(A:B)$, or of the reflected entropy (Markov gap) dual to the latter. This difference will be
important in Section~\ref{subsec:holo-examples}.

\subsubsection*{Derivation from CFT}
The same relation can also be derived in the CFT, assuming that the
four-point function of the twist operators is dominated by a single
conformal block at large $c$\footnote{The CFT derivation was already given in~\cite{Gadde:2023zzj}. We repeat it here to emphasize
the relation to the entanglement wedge cross section $E_W$.
Their $z$ corresponds to our $1-z$.
We also note a minor typo in the last term of their~(6.13).}.
We normalize the two-point functions of the twist operators to unity. For
the tri-partite multi-entropy, the external twist operators and the twist
operator exchanged in this channel have the same conformal weights,
\begin{align}
 h_n=\bar h_n=\frac{c}{24}(n^2-1).
 \label{eq:block-twist-weights}
\end{align}
We factor out the two-point functions for the pairs $(P_1,P_2)$ and
$(P_3,P_4)$, and denote the remaining holomorphic conformal block by
$\mathcal F_n(z)$, normalized as $\mathcal F_n(z)\sim(1-z)^{h_n}$ for
$z\to1$. Taking the large-$c$ limit first and then expanding around $n=1$,
we obtain~\cite{Fitzpatrick:2014vua, Hirai:2018jwy,Kusuki:2019evw}
\begin{align}
 \log\mathcal F_n(z)
 =h_n\left[
 \log4-\log\frac{1+\sqrt z}{1-\sqrt z}
 \right]
 +O\!\left(c(n-1)^2\right)+O(c^0).
 \label{eq:ope-normalized-block}
\end{align}
Here the constant $\log4$ is fixed by the above normalization, since
$(1+\sqrt z)/(1-\sqrt z)\sim4/(1-z)$ as $z\to1$. Combining the holomorphic
and anti-holomorphic parts, we find at leading order in $c$
\begin{equation}
 -\left.\partial_n\log\!\left[
 \mathcal F_n(z)\overline{\mathcal F}_n(\bar z)
 \right]\right|_{n=1}
 =E_W(A:B)-\frac{c}{6}\log4.
 \label{eq:block-ewcs-shift}
\end{equation}

Let $C_n$ be the three-point coefficient of the twist operators, which
appears once for each junction. In holographic CFTs, it is expected to
satisfy~\cite{Harper:2024ker}
\begin{equation}
 \kappa\equiv
 -\left.\partial_n\log C_n\right|_{n=1}
 =\frac{c}{2}\log\frac{2}{\sqrt3}=\frac{3}{4G_N}\log\frac{2}{\sqrt3}.
\label{eq:twist-ope-kappa}
\end{equation}
In the last equality, we have used the Brown-Henneaux relation~\cite{Brown:1986nw} $c=\frac{3}{2G_N}$. Since the conformal block is multiplied by two such coefficients and the
two-point functions give $S(AB)$, we reproduce
\eqref{eq:embedding-ewcs-relation} from \eqref{eq:block-ewcs-shift} and
\eqref{eq:twist-ope-kappa}~\footnote{The same combination $S(AB)+E_W(A:B)$ appears in the
$t$-channel calculation of the odd (entanglement)
entropy~\cite{Tamaoka:2018ned,Mollabashi:2020ifv}
for two disjoint intervals. Our result suggests that a similar
constant term may also be needed for the odd entropy.
As in the case of the multi-entropy, however, the analytic
continuation to $n=1$ requires some care, since the dominant
bulk saddles in the $t$-channel break replica symmetry for
integer $n>2$~\cite{Dong:2024gud}.}.

\subsection{Time evolution in the BTZ black hole}
\label{subsec:holo-examples}

We consider the TFD state dual to the two-sided BTZ black
hole. The metric in either exterior is
\begin{align}
 ds^2=-(r^2-r_+^2)dt^2+\frac{dr^2}{r^2-r_+^2}+r^2d\phi^2,
 \label{eq:holo-btz}
\end{align}
where we compactify the spatial direction as $\phi\sim\phi+2\pi$. 
The embedding coordinates in either exterior are
\begin{align}
 X^0 &= \frac{r}{r_+}\cosh(r_+\phi), \nonumber\\
 X^1 &= \frac{\sqrt{r^2-r_+^2}}{r_+}\sinh(r_+t), \nonumber\\
 X^2 &= \frac{r}{r_+}\sinh(r_+\phi), \nonumber\\
 X^3 &= \pm\frac{\sqrt{r^2-r_+^2}}{r_+}\cosh(r_+t).
 \label{eq:holo-btz-embedding}
\end{align}
The plus and minus signs in $X^3$ correspond to the right and left
exteriors,
respectively; the two are related by the analytic continuation
$t\to-t+i\beta/2$ with $\beta=2\pi/r_+$. We take $t$ to increase towards the
future on both boundaries and evolve the TFD state with $H_L+H_R$, so that
$t_L=t_R=t$.

We take $A$ and $B$ to be intervals of angular sizes $L_A$ and $L_B$
on the left and right boundaries, respectively,
and denote the complement of $AB$ by $C$. The multi-entropy $S^{(3)}(A:B:C)$
is given by $1/(4G_N)$ times the length of the minimal geodesic network that
divides the bulk into three regions homologous to $A$, $B$ and $C$.

In what follows, we consider two configurations in the large-$r_+$ limit,
which is equivalent to the high-temperature limit $\beta=2\pi/r_+\to0$. In
the first one, $A$ and $B$ have the same center in $\phi$ but can have
different sizes (aligned intervals). In the second one, $A$ and $B$ have the
same size but their centers are displaced, such that their angular ranges
overlap in two disjoint regions (displaced intervals).

\subsubsection{Aligned intervals}
\label{subsec:holo-aligned}

We take the intervals to be
\begin{align}
 A=[-L_A/2,L_A/2]_L,\qquad B=[-L_B/2,L_B/2]_R,
 \qquad 0<L_B\leq L_A<2\pi .
 \label{eq:holo-unequal-regions}
\end{align}
We focus on the case $L_A+L_B>2\pi$, since only in this case $\mathrm{GM}^{(3)}$ grows linearly in time. The
endpoints of $A$ and $B$ correspond to the boundary null vectors given by
\begin{align}
 P_{A\pm}&=\frac1{r_+}\left(\cosh\frac{r_+L_A}{2},\sinh(r_+t),
            \pm\sinh\frac{r_+L_A}{2},-\cosh(r_+t)\right),\nonumber\\
 P_{B\pm}&=\frac1{r_+}\left(\cosh\frac{r_+L_B}{2},\sinh(r_+t),
            \pm\sinh\frac{r_+L_B}{2},\cosh(r_+t)\right).
 \label{eq:holo-aligned-endpoints}
\end{align}
Let us first consider the entanglement entropies. The geodesics for $S(A)$
and $S(B)$ lie in the respective exteriors, and their lengths in the
large-$r_+$ limit are $2\log(r_b/r_+)+r_+L_A$ and $2\log(r_b/r_+)+r_+L_B$ at
the leading order. We will call an exterior geodesic a ``cap'' over a boundary
interval if they together bound a disk on a constant-time slice. Note that
the cap over the interval itself is always the minimal one in the
large-$r_+$ limit; there is no transition to the configuration consisting of
the cap over its complement and the horizon.
For $S(AB)$, we also have to consider the geodesics connecting the two
boundaries, which we call the cross-boundary geodesics. From
\eqref{eq:embedding-lengths}, the length of the geodesic connecting
$P_{A\pm}$ and $P_{B\pm}$ at large $r_+$ is
\begin{align}
 L(P_{A\pm},P_{B\pm})=2\log\frac{r_b}{r_+}
 +r_+\max\!\left\{\frac{L_A-L_B}{2},\,2t\right\}
 +\mathcal{O}(r_+^0).
 \label{eq:holo-aligned-cross-boundary}
\end{align}
At early times the length is determined by the angular separation of the
endpoints, and it starts to grow linearly at $2t=(L_A-L_B)/2$. For
$S(C)=S(AB)$, there are three candidates: the two cross-boundary geodesics,
the caps over $A$ and $B$ (the interval caps), and the caps over the
complements $A^c$ and $B^c$ on the respective boundaries (the complementary
caps). Taking the minimum, we obtain
\begin{align}
 &4G_NS(C)-4\log\frac{r_b}{r_+}\nonumber\\[-2pt]
 &\qquad=r_+\min\!\left\{2\max\!\left\{2t,\frac{L_A-L_B}{2}\right\},
                  \,L_A+L_B,\,4\pi-L_A-L_B\right\}
 +\mathcal O(r_+^0).
 \label{eq:holo-aligned-EE}
\end{align}

\begin{figure}[!tp]
 \centering
 \includegraphics[width=.95\linewidth]{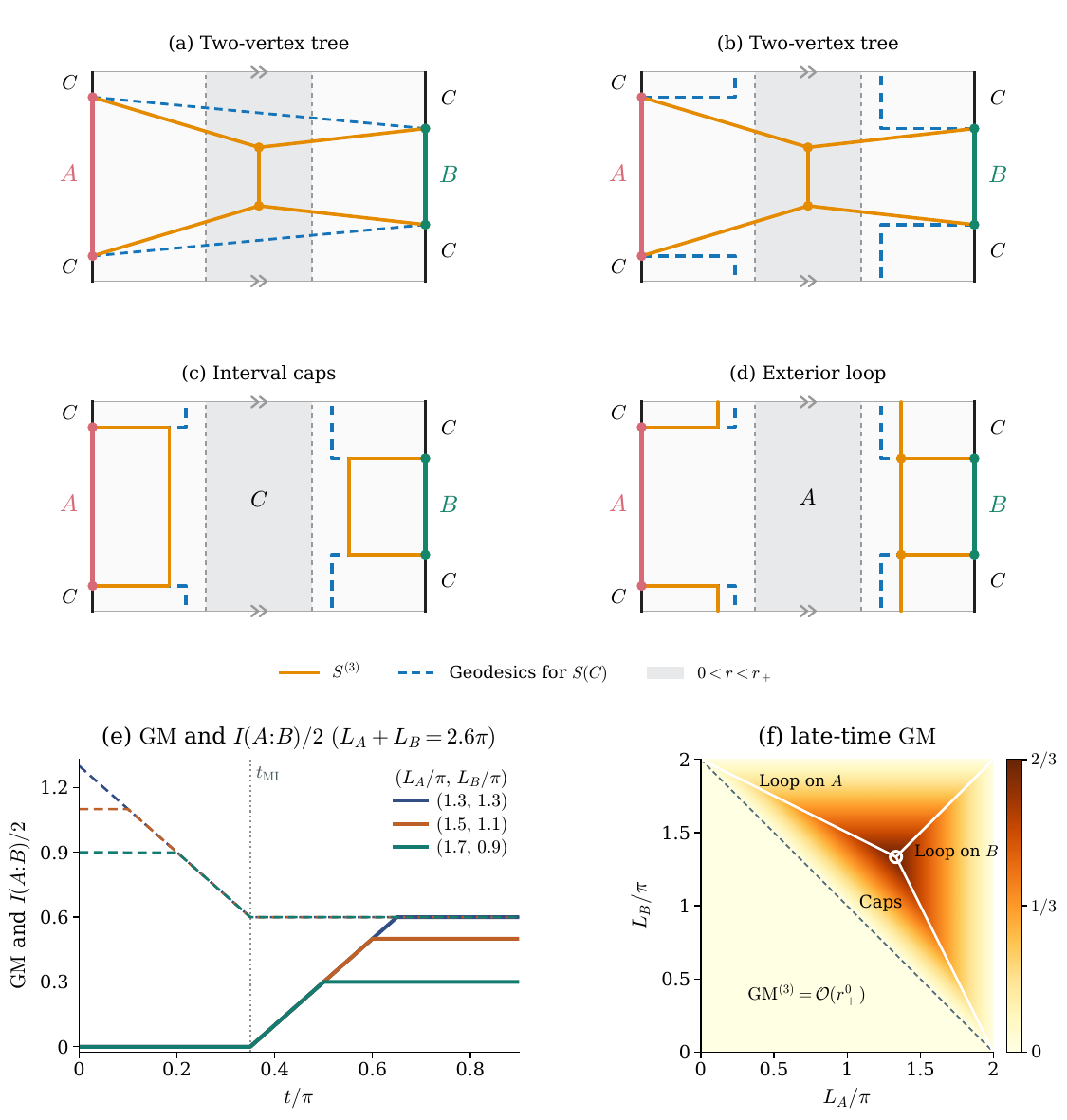}
 \caption{Aligned intervals with $L_A+L_B>2\pi$ at large $r_+$.
 (a,b) The two-vertex tree (orange), which gives $S^{(3)}$ before and after
 the geodesics for $S(C)$ (dashed blue) change to the complementary caps.
 (c,d) The two candidates for $S^{(3)}$ at late times: the interval caps
 and the exterior loop with a complementary cap. In (a--d), the upper and
 lower edges are identified. (e) The genuine multi-entropy (solid) and
 $I(A:B)/2$ (dashed) for equal and unequal sizes with $L_A+L_B=2.6\pi$.
 (f) The late-time value of the genuine multi-entropy in units of
 $\pi r_+/(4G_N)$.
 The circle marks the maximum at $L_A=L_B=4\pi/3$.}
 \label{fig:holo-aligned}
\end{figure}

Let us next evaluate the multi-entropy $S^{(3)}$. As mentioned in the
introduction, we assume that $S^{(3)}$ is given by the extremal geodesic
network of the smallest length. There are three candidates, shown in
Figure~\ref{fig:holo-aligned}(a--d). The first one is the t-channel network
of Section~\ref{subsec:holo-embedding-space}, in which the legs from
$P_{A+}$ and $P_{B+}$ meet at one junction and those from $P_{A-}$ and
$P_{B-}$ at the other. We call it the two-vertex tree, or simply the tree.
Substituting $(P_{A+},P_{B+},P_{B-},P_{A-})$ for $(P_1,P_2,P_3,P_4)$
in \eqref{eq:embedding-common-perpendicular}, we find
\begin{align}
 L(U_1,U_2)=2\operatorname{arcsinh}
 \sqrt{\frac{2\sinh(r_+L_A/2)\sinh(r_+L_B/2)}
 {\cosh(2r_+t)+\cosh[r_+(L_A-L_B)/2]}} .
\end{align}
The total length of the tree then follows from
\eqref{eq:embedding-network-length} as
\begin{align}
 \mathcal L_{\rm conn}=4\log\frac{r_b}{r_+}
 +r_+\left[\frac{L_A+L_B}{2}
           +\max\!\left\{2t,\frac{L_A-L_B}{2}\right\}\right]
 +8G_N\kappa+\mathcal O(r_+^0).
 \label{eq:holo-aligned-conn-large}
\end{align}
Here $\kappa=\frac{3}{4G_N}\log(2/\sqrt3)$ is the contribution of each
junction to $S^{(3)}$; it coincides with \eqref{eq:twist-ope-kappa} for
$c=3/(2G_N)$. The tree starts to grow at $t=(L_A-L_B)/4$, when the
cross-boundary geodesics \eqref{eq:holo-aligned-cross-boundary} start to
grow. After that, the total length of the four legs grows at the rate
$4r_+$, while the internal segment shrinks at the rate $2r_+$. Therefore the
tree grows at half the rate of the cross-boundary geodesics for $S(C)$, and
it remains the minimal network even after $S(C)$ has saturated. This is why
the multi-entropy can probe the black hole interior at later times than the
entanglement entropy.

The other two candidates lie entirely outside the horizon. One of them
consists of the interval caps (Figure~\ref{fig:holo-aligned}(c)), whose
total length is $4\log(r_b/r_+)+r_+(L_A+L_B)$ at leading order. The other
consists of a loop winding around the horizon in the right exterior, to
which the two legs from the endpoints of $B$ are attached, and the
complementary cap over $A^c$ (Figure~\ref{fig:holo-aligned}(d)). We call it
the exterior loop with a complementary cap. Let $(r_0,\pm\phi_0)$ be the
positions of the two junctions on the loop on a constant-time slice, so that
the two arcs of the loop span the angles $2\phi_0$ and $2\pi-2\phi_0$.
Extremizing the length with respect to $\phi_0$ and $r_0$, we find
$\phi_0=L_B/2+\mathcal O(r_+^{-1})$ and
\begin{align}
 -\frac{2}{\sqrt{r_0^2-r_+^2}}+\frac{4}{r_0}=0,
 \qquad r_0=\frac{2r_+}{\sqrt3}.
 \label{eq:holo-loop-radial}
\end{align}
The loop with the two legs has length $2\log(r_b/r_+)+2\pi
r_++8G_N\kappa+\mathcal O(r_+^0)$ in either exterior. Since $L_A\ge L_B$,
the complementary cap is shorter when it is over $A^c$, namely when the loop
is in the right exterior. The total length is then
\begin{align}
 \mathcal L_{\rm wind}=4\log\frac{r_b}{r_+}+r_+(4\pi-L_A)
 +8G_N\kappa+\mathcal O(r_+^0).
 \label{eq:holo-aligned-wind}
\end{align}
Comparing the two, we find that at late times the interval caps dominate for
$2L_A+L_B<4\pi$, while the exterior loop with a complementary cap dominates
for $2L_A+L_B>4\pi$.

For $L_A+L_B>2\pi$, the minimal surface for $S(C)$ changes from the
cross-boundary geodesics to the complementary caps at $4t=4\pi-L_A-L_B$.
Since $S(A)$ and $S(B)$ are time independent, all the mutual informations
saturate at this time. For example, \eqref{eq:holo-aligned-EE} leads to~\cite{Goto:2021gve}
\begin{align}
 \frac{1}{2} I(A:B)=\frac{r_+}{4G_N}
 \max\!\left\{\frac{L_A+L_B}{2}
 -\max\!\left\{2t,\frac{L_A-L_B}{2}\right\},\,
 L_A+L_B-2\pi\right\}+\mathcal O(r_+^0).
 \label{eq:holo-aligned-MI}
\end{align}
On the other hand, the tree, which passes through the black hole interior,
remains the minimal network until its length
\eqref{eq:holo-aligned-conn-large} reaches that of the shorter of the two
exterior networks. The saturation times of the mutual information and the
genuine multi-entropy are thus
\begin{align}
 t_{\rm MI}&=\pi-\frac{L_A+L_B}{4},\qquad
 t_{\rm GM}=\min\!\left\{\frac{L_A+L_B}{4},\,
                       2\pi-\frac{3L_A+L_B}{4}\right\}.
 \label{eq:holo-aligned-times}
\end{align}
From the definition \eqref{eq:intro-GM}, we then obtain
\begin{align}
 \mathrm{GM}^{(3)}
 =\begin{cases}
 2\kappa,&0\le t\le t_{\rm MI},\\
 \dfrac{r_+}{2G_N}(t-t_{\rm MI})+2\kappa,&t_{\rm MI}<t<t_{\rm GM},\\
 \min\!\left\{\dfrac{r_+}{4G_N}(L_A+L_B-2\pi),\,
               \dfrac{r_+}{4G_N}(2\pi-L_A)+2\kappa\right\},&t\ge t_{\rm GM}
 \end{cases}
 +\mathcal O(r_+^0).
 \label{eq:holo-aligned-GM}
\end{align}
For $t<t_{\rm MI}$, the growth of $S^{(3)}$ is cancelled by that of
$S(C)/2$. For $t_{\rm MI}<t<t_{\rm GM}$, the genuine multi-entropy grows
linearly although all the entanglement entropies have saturated; namely, it
keeps probing the growing Einstein-Rosen bridge.
At fixed $L_A+L_B$, the late-time value depends on $L_A-L_B$ only when the
exterior loop dominates, as shown in Figure~\ref{fig:holo-aligned}(e,f). For
$L_A+L_B\le2\pi$, on the other hand, both $S(C)$ and $S^{(3)}$ change to the
interval caps at the same time at leading order. In this case,
$\mathrm{GM}^{(3)}\simeq2\kappa$ before the transition and it vanishes
afterwards.
For $L_A=L_B=L>\pi$, these results reduce to $t_{\rm MI}=\pi-L/2$ and $t_{\rm
GM}=\min\{L/2,\,2\pi-L\}$ obtained in~\cite{Anegawa:2026yee}.

\subsubsection{Displaced intervals}
\label{subsubsec:holo-displaced}

\begin{figure}[!tp]
 \centering
 \includegraphics[width=.94\linewidth]{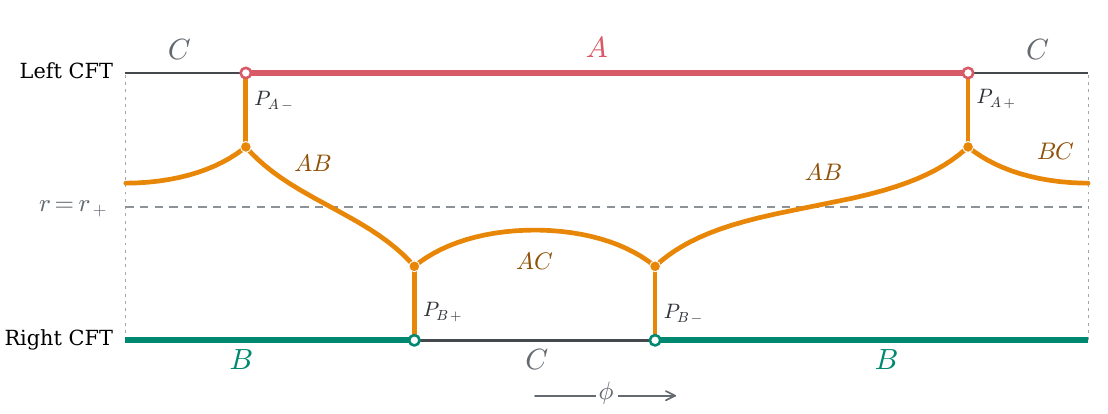}
 \caption{The four-vertex geodesic network on the $t=0$ slice. The upper and lower
 lines represent the two boundary circles, cut at the same angle.
 The left and right edges are identified. The orange cycle crosses the
 bifurcation circle (dashed) along the two segments that separate the
 bulk regions homologous to $A$ and $B$, one in each angular overlap.
 We denote these segments by $AB$ and the other two internal segments
 by $AC$ and $BC$, according to the regions they separate.}
 \label{fig:holo-displaced-cycle}
\end{figure}

Let us next consider intervals of the same size $L$ on the two boundaries,
whose centers are separated by $d$. We take $\pi<L<2\pi$ and
$2\pi-L<d\le\pi$, and keep $L$ and $d$ fixed in the large-$r_+$
limit.\footnote{In the other cases, only the phases already encountered for
the aligned intervals appear.} Explicitly, the intervals are
\begin{align}
 A=[-L/2,L/2]_L,\qquad B=[d-L/2,d+L/2]_R.
 \label{eq:holo-displaced-regions}
\end{align}
The angular ranges of $A$ and $B$ overlap in two disjoint regions of widths
$L+d-2\pi$ and $L-d$, which we call the short and long overlaps,
respectively. In this case, there is a new candidate for $S^{(3)}$, shown in
Figure~\ref{fig:holo-displaced-cycle}: the four legs from the endpoints of
$A$ and $B$ end on a closed curve that winds once around the horizon. We
call it the four-vertex network.

\begin{figure}[!tp]
 \centering
 \includegraphics[width=.93\linewidth]{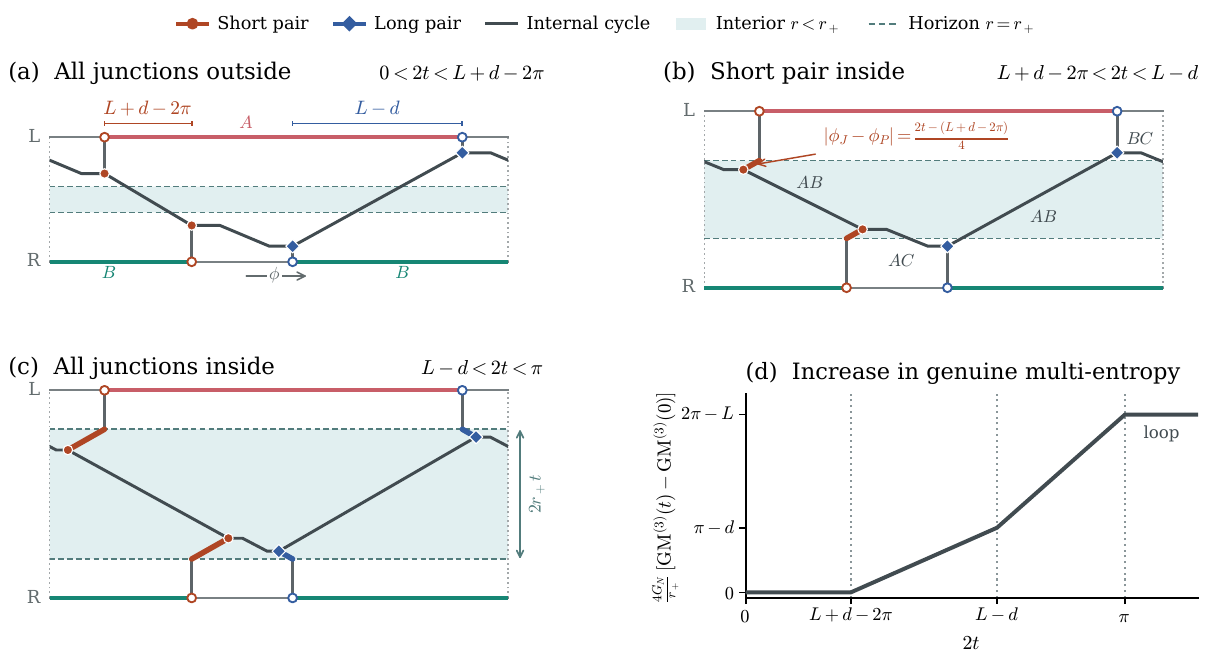}
 \caption{Time evolution of the four-vertex network for
 $\max\{L-\pi,\tfrac32(2\pi-L)\}<d<\pi$ at large $r_+$.
 (a--c) The horizontal coordinate is $\phi$. The shaded region is the
 black hole interior, whose length along a geodesic connecting the two
 boundaries at a fixed angle is $2r_+t$ at leading order. The disks and
 diamonds are the junctions in the short and long overlaps, respectively.
 The thick colored lines are the parts of the legs behind the horizon,
 and the gray lines are the internal segments. (d) The increase of
 $\mathrm{GM}^{(3)}$. At $2t=\pi$, the exterior loop with a complementary
 cap becomes dominant and $\mathrm{GM}^{(3)}$ saturates.}
 \label{fig:holo-extremal-cycle}
 \par\smallskip
 \begingroup
 \captionof{table}{Lengths of the segments of the four-vertex network in
 Figure~\ref{fig:holo-extremal-cycle} at leading order in $r_+$. In addition, the four junctions contribute $16G_N\kappa$
 to the total length.}
 \label{tab:holo-displaced-branch-lengths}
 \par\smallskip
 \small
 \setlength{\tabcolsep}{4pt}
 \renewcommand{\arraystretch}{1.28}
 \begin{tabular*}{\linewidth}{@{\extracolsep{\fill}}lccc@{}}
 \toprule
 Segment & (a) & (b) & (c) \\[-3pt]
 & $0<2t<L+d-2\pi$ & $L+d-2\pi<2t<L-d$ & $L-d<2t<\pi$ \\
 \midrule
 Each leg in the short overlap & $0$ & $\tfrac{2t-L-d+2\pi}{4}$ & $\tfrac{2t-L-d+2\pi}{4}$ \\
 Each leg in the long overlap & $0$ & $0$ & $\tfrac{2t-L+d}{4}$ \\
 Short $AB$ ($J_1J_2$) & $L+d-2\pi$ & $t+\tfrac{L+d-2\pi}{2}$ & $t+\tfrac{L+d-2\pi}{2}$ \\
 Long $AB$ ($J_3J_4$) & $L-d$ & $L-d$ & $t+\tfrac{L-d}{2}$ \\
 $AC$ or $BC$ & $2\pi-L$ & $2\pi-L-\tfrac{2t-L-d+2\pi}{4}$ & $\tfrac{3\pi-L}{2}-t$ \\
 \midrule
 Internal cycle & $2\pi$ & $2\pi$ & $2\pi$ \\
 Total & $2\pi$ & $2\pi+t-\tfrac{L+d-2\pi}{2}$ & $3\pi-L+2t$ \\
 \bottomrule
 \end{tabular*}
 \endgroup
\end{figure}

In what follows, we restrict ourselves to the range
\begin{align*}
 \frac{4\pi}{3}<L<2\pi,\qquad
 \max\!\left\{L-\pi,\frac32(2\pi-L)\right\}<d\le\pi .
\end{align*}
In this range, both pairs of junctions cross the horizon while the
four-vertex network is dominant, and the exterior loop with a complementary
cap dominates at late times. For $d<\pi$, the junctions in the two overlaps
cross the horizon at different times, as shown in
Figure~\ref{fig:holo-extremal-cycle}. For $d=\pi$, both overlaps have width
$L-\pi$ and the two crossings occur at the same time.

The length of each segment at large $r_+$ is summarized in
Table~\ref{tab:holo-displaced-branch-lengths}. These lengths and the
positions of the junctions are derived in
Appendix~\ref{app:displaced-embedding}.

At $t=0$, the network lies on the time-reflection-symmetric slice, and at
large $r_+$ the four-vertex network is the minimal one whenever there are
two overlaps. Each leg extends radially from the cutoff surface to a
junction and has length $\log(r_b/r_+)+\log(2/\sqrt3)$, while an internal
segment of angular width $\Delta\phi$ has length
$r_+\Delta\phi+2\log(2/\sqrt3)$, up to corrections that vanish at large
$r_+$. Since the four widths sum to $2\pi$ and the minimal surface for
$S(C)$ consists of the two complementary caps, the UV divergence and the
term proportional to the horizon length $2\pi r_+$ cancel in
$\mathrm{GM}^{(3)}$. We are left with $\kappa$ for each junction:
\begin{align}
 \mathrm{GM}^{(3)}(0)\simeq \frac{3}{G_N}\log\frac{2}{\sqrt3}=4\kappa .
 \label{eq:holo-displaced-static-GM}
\end{align}

\begin{figure}[!tp]
 \centering
 \includegraphics[width=.99\linewidth]{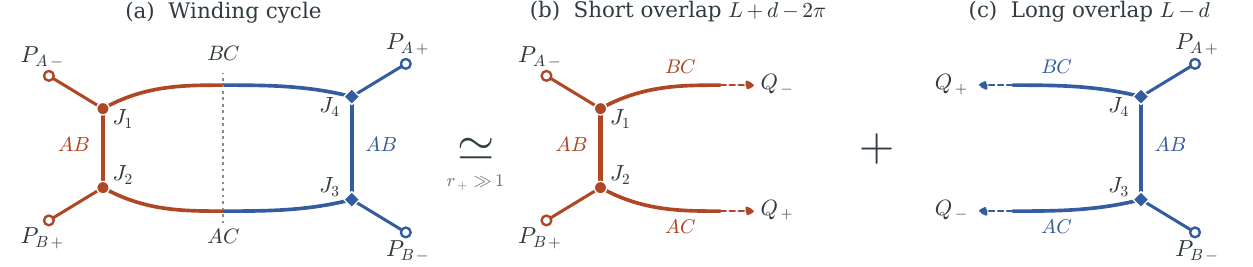}
 \caption{The four-vertex network (a) and the two trees into which it
decomposes in the large-$r_+$ limit (b,c).
The dotted line intersects
 the $BC$ and $AC$ segments and separates the two pairs of junctions.
 The dashed arrows denote the limiting directions $Q_\pm$ in embedding
 space. The change in the total length in (a) from $t=0$ is the sum of
 the changes in (b) and (c).}
 \label{fig:holo-displaced-two-vertex}
\end{figure}

For $t>0$, we have to extremize the total length with respect to the
positions of the four junctions. This problem simplifies at large $r_+$,
where the $AC$ and $BC$ segments in
Figure~\ref{fig:holo-displaced-two-vertex}(a) are much longer than the AdS
radius. At leading order, the tangent vector of such a segment at one end
does not depend on the position of the other end. We can therefore replace
the segment near each end by a geodesic extending to $\phi\to\pm\infty$ on
the covering space of the BTZ black hole, as indicated by the dashed arrows
in Figure~\ref{fig:holo-displaced-two-vertex}(b,c). In the embedding space,
these directions correspond to the null vectors $Q_\pm=(1,0,\pm1,0)$.
As we show in Appendix~\ref{app:displaced-embedding}, the length of each of
these segments then splits into two terms, each of which depends on only one
junction. Therefore, the extremization reduces to two independent problems
for the two-vertex tree: one for $J_1$ and $J_2$ in the short overlap, and
the other for $J_3$ and $J_4$ in the long overlap. We can thus apply
\eqref{eq:embedding-network-length} to each overlap separately, with the
pairs of endpoints $(P_{A-},Q_-)$ and $(P_{B+},Q_+)$ for the short overlap,
and $(P_{B-},Q_-)$ and $(P_{A+},Q_+)$ for the long overlap. Since the
winding contribution $2\pi r_+$ is time independent, the change of the total
length from $t=0$ is the sum of those of the two trees.

The behavior of each pair of junctions can be understood as follows. For
$t_L=t_R=t$, the part behind the horizon of a geodesic connecting the two
boundaries at a fixed angle has length $2r_+t$ at leading
order~\cite{Hartman:2013qma}, while the arc of the horizon within an overlap
of width $\Delta\phi$ has length $r_+\Delta\phi$. These two lengths coincide
at $2t=\Delta\phi$. At this time, the two junctions in the overlap cross the
horizon and their angular separation starts to increase. For $d<\pi$, this
happens first in the short overlap at $2t=L+d-2\pi$, and then in the long
overlap at $2t=L-d$.

Let us describe the time evolution in more detail. The legs are $P_{A-}J_1$
and $P_{B+}J_2$ in the short overlap, and $P_{B-}J_3$ and $P_{A+}J_4$ in the
long overlap, as shown in Figure~\ref{fig:holo-displaced-two-vertex}. For
$2t<L+d-2\pi$ (Figure~\ref{fig:holo-extremal-cycle}(a)), all the junctions
are outside the horizon and, at leading order, have the same angular
coordinates as the corresponding boundary endpoints. The $AC$ and $BC$
segments also lie outside the horizon, while each $AB$ segment passes
through the Einstein-Rosen bridge. The part of an $AB$ segment behind the
horizon has length $2r_+t$ and the parts outside have total length
$r_+(\Delta\phi-2t)$, so that its total length $r_+\Delta\phi$ is time
independent at leading order.

For $L+d-2\pi<2t<L-d$ (Figure~\ref{fig:holo-extremal-cycle}(b)), the
junctions $J_1$ and $J_2$ are behind the horizon and the short $AB$ segment
lies entirely in the interior, while the long $AB$ segment still connects
the two exteriors. The length of the short $AB$ segment is now
$r_+(t+\Delta\phi/2)$ with $\Delta\phi=L+d-2\pi$. Since its midpoint is
fixed by the reflection symmetry, each of $J_1$ and $J_2$ is displaced in
angle by $(t-\Delta\phi/2)/2$ from the corresponding boundary endpoint, away
from the midpoint. At leading order, the part of each leg behind the horizon
has length $r_+$ times this displacement, so that the two legs grow at the
total rate $r_+$. On the other hand, each of the $AC$ and $BC$ segments now
has one end behind the horizon and shrinks at the rate $r_+/2$. This cancels
the growth of the short $AB$ segment.

For $L-d<2t<\pi$ (Figure~\ref{fig:holo-extremal-cycle}(c)), all the
junctions, and hence all the internal segments, are behind the horizon. Both
$AB$ segments grow, while the $AC$ and $BC$ segments shrink at both ends, so
that the total length of the internal cycle is still $2\pi r_+$ at leading
order. Since all four legs now grow, the total length of the network is
$r_+(3\pi-L+2t)$ at leading order after subtracting the UV divergence.

Since the minimal surface for $S(C)$ remains the two complementary caps, all
the entanglement entropies are time independent. Therefore the change of
$\mathrm{GM}^{(3)}$, shown in Figure~\ref{fig:holo-extremal-cycle}(d), is
given by the change of the total length of the network divided by $4G_N$.
For $d<\pi$, the growth rate is $r_+/(4G_N)$ after the first pair of
junctions has crossed the horizon, and it doubles to $r_+/(2G_N)$ after the
second pair has also crossed it, as long as the four-vertex network is
dominant. At finite $r_+$, the slope changes smoothly over a time scale of
order $1/r_+$ around each crossing.
Note that, for $t>0$, the multiway maximin prescription may select a
different network, since it first minimizes the total length on each
achronal slice and then maximizes over the slices.

\paragraph*{Comparison with the competing networks.}
Let us now compare the four-vertex network in
Figure~\ref{fig:holo-displaced-two-vertex}(a) with the other three
candidates, which are of the same types as those for the aligned intervals
in Figure~\ref{fig:holo-aligned}(a--d): the tree, the interval caps, and the
exterior loop with a complementary cap. The multi-entropy $S^{(3)}(t)$ is
given by the smallest of their lengths divided by $4G_N$. Since all of them
have the same UV divergence $4\log(r_b/r_+)$, it is sufficient to compare
the coefficients of $r_+$.
The total length $\mathcal L_{\rm cyc}$ of the four-vertex network,
including the four legs, is the sum of the winding contribution $2\pi r_+$
and the contributions of the two trees in the two overlaps. The length
$\mathcal L_{\rm conn}$ of the tree is obtained by substituting the
endpoints of \eqref{eq:holo-displaced-regions} into
\eqref{eq:embedding-network-length}. Keeping the contributions of the
junctions explicit, we find
\begin{align}
 \frac{\mathcal L_{\rm cyc}-4\log(r_b/r_+)}{r_+}
 &=2\pi+\max\!\left\{0,t-\tfrac{L+d-2\pi}{2}\right\}
             +\max\!\left\{0,t-\tfrac{L-d}{2}\right\}
             +\frac{16G_N\kappa}{r_+}+\mathcal O(r_+^{-1}),
 \label{eq:holo-displaced-cycle-ext}\\
 \frac{\mathcal L_{\rm conn}-4\log(r_b/r_+)}{r_+}
 &=\max\{2t,d\}
    +\tfrac12\big[\max\{2t,L-d\}+\max\{2t,L+d\}\big]
    +\frac{8G_N\kappa}{r_+}+\mathcal O(r_+^{-1}).
 \label{eq:holo-displaced-tree-ext}
\end{align}
In the same units, the interval caps have total length $2L$. For the
exterior loop with a complementary cap, the loop in the right exterior
together with its two legs contributes $2\pi+8G_N\kappa/r_+$ and the
complementary cap over $A^c$ contributes $2\pi-L$, which gives
$4\pi-L+8G_N\kappa/r_+$ in total; the same holds with $A$ and $B$ exchanged.
At leading order, the interval caps are shorter for $L<4\pi/3$, and the
exterior loop with a complementary cap is shorter for $L>4\pi/3$.

\begin{figure}[t]
 \centering
 \includegraphics[width=.98\linewidth]{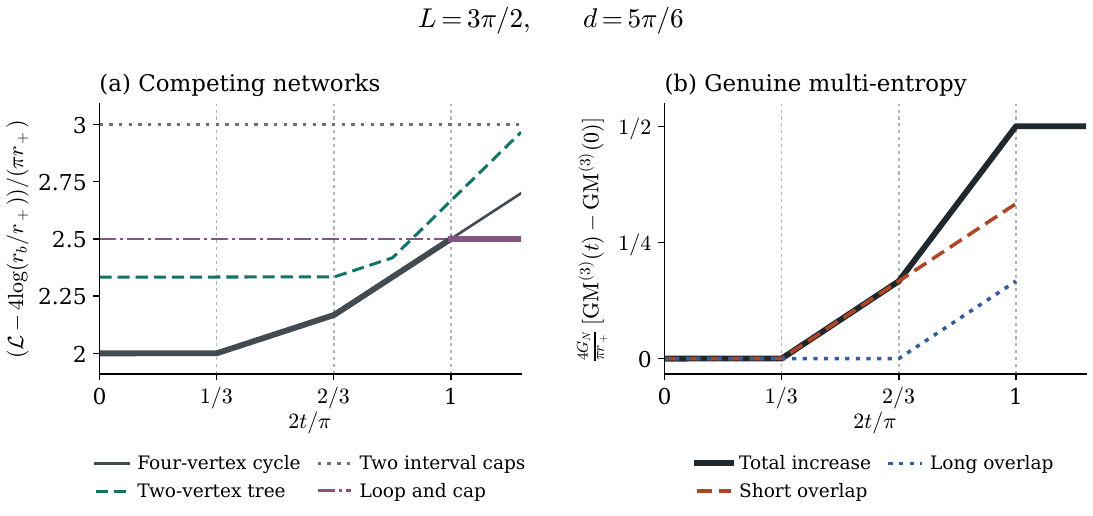}
 \caption{Displaced intervals with $L=3\pi/2$ and $d=5\pi/6$ at
 large $r_+$. (a) Total lengths of the four candidate networks after
 subtracting their common UV divergence.
The thick portions of the curves indicate the dominant network at each time.
(b) Increase of the genuine multi-entropy from its initial value
 $\mathrm{GM}^{(3)}(0)\simeq4\kappa$. The junctions in the short and
 long overlaps cross the horizon at $2t/\pi=1/3$ and $2/3$,
 respectively. The solid curve is the sum of the two contributions
 until the transition to the exterior loop with a complementary cap at
 $2t/\pi=1$.}
 \label{fig:displaced-networks-and-gm}
\end{figure}

At $t=0$, the coefficient of $r_+$ is $2\pi$ for the four-vertex network and
$L+d$ for the tree, and the four-vertex network is the shortest of the four
whenever there are two overlaps. At $2t=L-d$, when the junctions in the long
overlap cross the horizon, the coefficients for the four-vertex network and
the tree are $3\pi-d$ and $L+\max\{L-d,d\}$, respectively. Comparing the
four lengths at this time, we find that the four-vertex network is still
dominant if $d>L-\pi$ and $L+\max\{L,2d\}>3\pi$.

For $0\le2t\le\pi$, we have $\max\{2t,L+d\}=L+d$, and the contributions from
the long overlap cancel in the difference between the coefficients for the
tree and the four-vertex network. This difference takes its minimum value
$d-\tfrac32(2\pi-L)$ at $2t=d$. Hence, for $d>\tfrac32(2\pi-L)$, the
four-vertex network is shorter than the tree for $0\le2t\le\pi$. If
$d>L-\pi$ in addition, both pairs of junctions cross the horizon before the
exterior loop with a complementary cap takes over. This transition occurs
when $3\pi-L+2t=4\pi-L$, namely at $2t=\pi$, where $\mathrm{GM}^{(3)}$
saturates, as shown in Figure~\ref{fig:holo-extremal-cycle}(d).

To summarize, for $4\pi/3<L<2\pi$ and
$\max\{L-\pi,\tfrac32(2\pi-L)\}<d\le\pi$, the multi-entropy at large $r_+$
is given by
\begin{align}
 S^{(3)}(t)&=\frac{1}{G_N}\log\frac{r_b}{r_+}\nonumber\\[2pt]
 &\quad+\begin{cases}
  \dfrac{2\pi r_+}{4G_N}+4\kappa, & 0\le 2t\le L+d-2\pi,\\
  \dfrac{r_+}{4G_N}\bigl(2\pi+t-\tfrac{L+d-2\pi}{2}\bigr)+4\kappa, & L+d-2\pi<2t\le L-d,\\
  \dfrac{r_+}{4G_N}(3\pi-L+2t)+4\kappa, & L-d<2t\le\pi,\\
  \dfrac{r_+}{4G_N}(4\pi-L)+2\kappa, & 2t>\pi
 \end{cases}
 +\mathcal O(r_+^0).
 \label{eq:holo-displaced-selected-length}
\end{align}
Here the first three lines correspond to the four-vertex network in
Figure~\ref{fig:holo-extremal-cycle}(a)--(c), and the last one to the
exterior loop with a complementary cap. Since
$\tfrac12[S(A)+S(B)+S(C)]\simeq\frac{1}{G_N}\log\frac{r_b}{r_+}+\frac{\pi
r_+}{2G_N}$ is time independent, we obtain
\begin{align}
 \mathrm{GM}^{(3)}(t)
 =\begin{cases}
  4\kappa, & 0\le 2t\le L+d-2\pi,\\
  \dfrac{r_+}{4G_N}\bigl(t-\tfrac{L+d-2\pi}{2}\bigr)+4\kappa, & L+d-2\pi<2t\le L-d,\\
  \dfrac{r_+}{4G_N}(2t+\pi-L)+4\kappa, & L-d<2t\le\pi,\\
  \dfrac{r_+}{4G_N}(2\pi-L)+2\kappa, & 2t>\pi
 \end{cases}
 +\mathcal O(r_+^0).
 \label{eq:holo-displaced-selected-gm}
\end{align}
Namely, $\mathrm{GM}^{(3)}$ stays at $4\kappa$ while all the junctions are
outside the horizon, grows linearly in two stages as the two pairs of
junctions fall behind the horizon, and finally saturates. This behavior is
shown in Figure~\ref{fig:displaced-networks-and-gm} for $L=3\pi/2$ and
$d=5\pi/6$.

\section{Free fermion CFT}
\label{sec:freefermionCFT}
In this section, we study the time evolution of the genuine multi-entropy
$\mathrm{GM}^{(3)}_2$ in the TFD state of the massless Dirac fermion.
As in the previous section, we focus on the high-temperature
limit. We show that in this limit, the result is independent of the spatial spin structure of the fermion.

In Section~\ref{subsec:thermal-cylinder}, we first consider the theory
on the infinite line, where the Euclidean geometry is a thermal cylinder.
In Section~\ref{subsec:torus}, we place the theory on a spatial circle
and study finite-size effects on the thermal torus. The plateau values
agree well with the numerical results for the periodic spin chain
in Section~\ref{sec:spin-chain}.

\subsection{Preliminaries: the thermal cylinder}
\label{subsec:thermal-cylinder}
Let us consider the TFD state of two copies of the massless Dirac fermion on
the infinite line at inverse temperature $\beta$. We take $A$ and $B$ to be
the interval $[0,L]$ in the left and right copies, respectively, and $C$ to
be the complement of $AB$. More general configurations can be treated in the
same way.

In the energy eigenbasis, the TFD state is given by
\begin{equation}
 |\mathrm{TFD}\rangle=\frac{1}{\sqrt{Z(\beta)}}\sum_j e^{-\beta E_j/2}
      |j\rangle_L |j\rangle_R,\qquad
 Z(\beta)=\operatorname{Tr}e^{-\beta H}.
\end{equation}
For operators $X$ and $Y$ acting on the left and right copies, respectively,
we have
\begin{equation}
 \langle\mathrm{TFD}|X_LY_R|\mathrm{TFD}\rangle
 =\frac{1}{Z(\beta)}\operatorname{Tr}
       \bigl(e^{-\beta H/2}X\,e^{-\beta H/2}Y^{\mathsf T}\bigr).
 \label{eq:dirac-tfd-trace}
\end{equation}
Thus the cuts for $A$ and $B$ are separated by half of the thermal circle on
the Euclidean cylinder. The transpose reverses the orientation of the cut
for $B$; in terms of the twist operators introduced below, it exchanges the
twist and anti-twist operators at its endpoints (see~\cite{Caputa:2015waa}, for example). After
the analytic continuation to real time, the holomorphic coordinates of the
four endpoints are
\begin{equation}
 w_1=-t,\qquad w_2=L-t,\qquad
 w_3=L+t+i\beta/2,\qquad w_4=t+i\beta/2 .
 \label{eq:coordinates}
\end{equation}
The first two endpoints belong to $A$ and the last two to $B$.
We have numbered them in the order $x_1<x_2<x_3<x_4$ on the plane
obtained by the conformal map $x=-\exp(-2\pi w/\beta)$. This map
preserves the spatial order on $A$ and reverses it on $B$.

\subsubsection*{Entropies as twist correlators}

The R\'enyi entropy is defined as $S_n(A)=(1-n)^{-1}\log\operatorname{Tr}\rho_A^n$.
To compute the trace, we glue $n$ copies of the cylinder cyclically along
$A$, which amounts to inserting the twist operator $\sigma_n$ at $w_1$ and
the anti-twist operator $\widetilde{\sigma}_n$ at $w_2$. For the Dirac
fermion ($c=1$), they have the conformal weights $h_n=\bar{h}_n=(n-1/n)/24$.
The R\'enyi and von Neumann entropies are then given by
\begin{equation}
 S_n(A)=\frac{1}{1-n}\log
 \big\langle\sigma_n(w_1)\widetilde{\sigma}_n(w_2)\big\rangle_\beta,
 \qquad
 S(A)=\lim_{n\to1} S_n(A).
\end{equation}
Here $\langle\cdots\rangle_\beta$ denotes the normalized correlation
function on the thermal cylinder, and the anti-holomorphic coordinates are
suppressed.

Let us now focus on $n=2$, where the twist operator exchanges the two
replicas and has the conformal weights $h_2=\bar{h}_2=1/16$. For a single
interval, we have
\begin{align}
 e^{-S_2(A)} &=
   \big\langle\sigma_2(w_1)\widetilde{\sigma}_2(w_2)\big\rangle_\beta ,
   \nonumber\\
 e^{-S_2(B)} &=
   \big\langle\sigma_2(w_3)\widetilde{\sigma}_2(w_4)\big\rangle_\beta .
\end{align}
Mapping the cylinder to the plane gives
\begin{equation}
 e^{-S_2(A)}=e^{-S_2(B)}
 =\left\langle\sigma_2(0)\widetilde{\sigma}_2\!\left(
   \frac{\beta}{\pi}\sinh\frac{\pi L}{\beta}\right)\right\rangle_{\mathbb C}.
 \label{eq:dirac-cylinder-two-point}
\end{equation}

For the union $AB$, we insert the twist and anti-twist operators on both
intervals,
\begin{equation}
 e^{-S_2(AB)}=
 \big\langle\sigma_2(w_1)\widetilde{\sigma}_2(w_2)
            \sigma_2(w_3)\widetilde{\sigma}_2(w_4)
 \big\rangle_\beta .
\end{equation}
The second R\'enyi mutual information $I_2(A:B)=S_2(A)+S_2(B)-S_2(AB)$ is
then given by the ratio
\begin{equation}
 e^{I_2(A:B)}=
 \frac{\big\langle\sigma_2(w_1)\widetilde{\sigma}_2(w_2)
                  \sigma_2(w_3)\widetilde{\sigma}_2(w_4)
       \big\rangle_\beta}
      {\big\langle\sigma_2(w_1)\widetilde{\sigma}_2(w_2)\big\rangle_\beta
       \big\langle\sigma_2(w_3)\widetilde{\sigma}_2(w_4)\big\rangle_\beta}.
\end{equation}

For the multi-entropy $S_2^{(3)}(A:B:C)$, we need four replicas. The sheets
are permuted by $g_A=(12)(34)$ across the cut on $A$ and by $g_B=(13)(24)$
across the cut on $B$, while each sheet is glued to itself on $C$. Denoting
by $\sigma_g$ the twist operator associated with the permutation $g$, we
have
\begin{equation}
 e^{-2S_2^{(3)}(A:B:C)}=
 \big\langle\sigma_{g_A}(w_1)\sigma_{g_A^{-1}}(w_2)
            \sigma_{g_B}(w_3)\sigma_{g_B^{-1}}(w_4)
 \big\rangle_\beta .
\end{equation}

Finally, since the total state is pure, we have $S_2(C)=S_2(AB)$, and the
genuine multi-entropy is given by
\begin{equation}
 \mathrm{GM}^{(3)}_2=S_2^{(3)}(A:B:C)
 -\tfrac12\bigl[S_2(A)+S_2(B)+S_2(AB)\bigr].
\end{equation}
In terms of the correlation functions of the twist operators, this reads
\begin{equation}
 e^{-2\mathrm{GM}^{(3)}_2}
 =\frac{\big\langle\sigma_{g_A}(w_1)\sigma_{g_A^{-1}}(w_2)
                   \sigma_{g_B}(w_3)\sigma_{g_B^{-1}}(w_4)
         \big\rangle_\beta}
        {\big\langle\sigma_2(w_1)\widetilde{\sigma}_2(w_2)\big\rangle_\beta^{2}
         \big\langle\sigma_2(w_3)\widetilde{\sigma}_2(w_4)\big\rangle_\beta^{2}}
        \, e^{-I_2(A:B)} .
 \label{eq:dirac-normalized-moments}
\end{equation}
The squares in the denominator appear because each twist operator for
$S_2^{(3)}$ exchanges two pairs of sheets. As a result, the numerator and
the denominator have the same scaling dimension at each endpoint, and the
conformal factors of the map from the cylinder to the plane cancel in this
ratio, as they do in $e^{I_2(A:B)}$.

\subsubsection*{The two OPE limits}
As mentioned above, the transpose in \eqref{eq:dirac-tfd-trace} exchanges
the twist and anti-twist operators on $B$. To see how this affects the cross
ratio, let us first order the endpoints of each interval according to the
physical spatial coordinate, namely as $(w_1,w_2,w_4,w_3)$ in the notation
of \eqref{eq:coordinates}. With $x_{ij}=x_i-x_j$, the corresponding cross
ratio is
\begin{equation}
 z_{\rm sp}=\frac{x_{12}x_{43}}{x_{14}x_{23}}
 =-\frac{\sinh^2(\pi L/\beta)}{\cosh^2(2\pi t/\beta)} .
\end{equation}
To bring the correlator to the standard ordering of the twist and anti-twist
operators, we exchange the two endpoints of $B$. The cross ratio relevant
for the OPE is therefore
\begin{equation}
 z=\frac{x_{12}x_{34}}{x_{13}x_{24}}
   =\frac{z_{\rm sp}}{z_{\rm sp}-1},\qquad
 1-z=\frac{x_{14}x_{23}}{x_{13}x_{24}}=\frac{1}{1-z_{\rm sp}}.
 \label{eq:planez}
\end{equation}
For the aligned intervals at equal times, this gives
\begin{equation}
 z=\bar z=\frac{\sinh^2(\pi L/\beta)}
                  {\sinh^2(\pi L/\beta)+\cosh^2(2\pi t/\beta)} .
 \label{eq:z}
\end{equation}
In the high-temperature limit $\beta\to0$, we have $z\to0$ for $2t>L$ and
$z\to1$ for $2t<L$.

In the limit $z\to0$, the twist and anti-twist operators on each interval
fuse into the identity, and both four-point functions factorize into the
products of the two-point functions for the single intervals. Therefore the
ratios in $e^{I_2(A:B)}$ and \eqref{eq:dirac-normalized-moments} approach
one, and we obtain
\begin{align}
I_2(A:B)\to0,\qquad\mathrm{GM}^{(3)}_2\to0,\qquad (z\to0).
\end{align}
In the limit $z\to1$, the two inner endpoints $x_2$ and $x_3$ approach each
other. For the second R\'enyi entropy, the twist operators at these points
exchange the same pair of sheets, and hence their OPE again starts from the
identity. For $S^{(3)}_2$, on the other hand, the sheets are permuted by
$g_A^{-1}g_B=(14)(23)$ around a loop enclosing $x_2$ and $x_3$. The two OPEs
thus take the form
\begin{align}
 \widetilde{\sigma}_2(x_2)\sigma_2(x_3)
 &\ \sim\ |x_{23}|^{-1/4}\,\mathbf 1,\nonumber\\
 \sigma_{g_A^{-1}}(x_2)\sigma_{g_B}(x_3)
 &\ \sim\ (C_2^{(3)})^*\,|x_{23}|^{-1/4}
           \sigma_{g_A^{-1}g_B}(x_3),
 \label{eq:dirac-fusion}
\end{align}
where $C_2^{(3)}$ is the three-point coefficient of the twist operators, the
same as the one for adjacent intervals. The two powers of $|x_{23}|$
coincide: the identity has dimension zero, while $\sigma_{g_A^{-1}g_B}$
exchanges two pairs of sheets and has scaling dimension $1/4$, the same as
$\sigma_{g_A^{-1}}$ and $\sigma_{g_B}$. For $S^{(3)}_2$, the remaining
three-point function is
\begin{equation}
 \big\langle\sigma_{g_A}(x_1)\sigma_{g_A^{-1}g_B}(x_3)
             \sigma_{g_B^{-1}}(x_4)\big\rangle
 =\frac{C_2^{(3)}}{|x_{13}x_{14}x_{34}|^{1/4}} .
 \label{eq:dirac-threepoint}
\end{equation}
Thus we obtain a factor $(C_2^{(3)})^*$ from the OPE and $C_2^{(3)}$ from
the three-point function. After dividing by the two-point functions for the
single intervals, both four-point functions have the same leading power of
$1-z$~\cite{Harper:2024ker}:
\begin{align}
e^{I_2(A:B)}&\sim(1-z)^{-1/4},\\
\frac{e^{-2S_2^{(3)}}}{\bigl(e^{-S_2(A)}e^{-S_2(B)}\bigr)^2}
 &\sim |C_2^{(3)}|^2(1-z)^{-1/4}.
\end{align}
The common power cancels in \eqref{eq:dirac-normalized-moments}.

To summarize, the four-point functions factorize into the two-point
functions in the limit $z\to0$, while the only nontrivial input in the limit
$z\to1$ is the three-point coefficient $C_2^{(3)}$. Therefore, both limits
can be evaluated without specifying the spin structure of the fermion. The
coefficient is determined by the conformal anomaly associated with the
covering map as $C_2^{(3)}=2^{-c/2}$~\cite{Harper:2024ker,Tasuki:2026hti},
where the partition function on the sphere is normalized to one. For the
massless Dirac fermion ($c=1$), we obtain
\begin{equation}
\lim_{z\to1}\mathrm{GM}^{(3)}_2
 =-\log |C_2^{(3)}|=\tfrac12\log 2 .
 \label{eq:ope-plateau}
\end{equation}
Thus, in both limits, the results are the same for the fermionic replica
trace and for the sum over the spin structures on the replica manifold.

Using the relation between $z$ and $t$ in \eqref{eq:z}, we obtain
\begin{equation}
\mathrm{GM}^{(3)}_{2,\mathrm{cyl}}
 =\begin{cases}
    \tfrac12\log 2, & 0\leq 2t<L,\\[2pt]
    0, & 2t>L,
  \end{cases} \qquad (\beta\to0).
 \label{eq:GMcyl}
\end{equation}
For comparison, the second R\'enyi mutual information in the
high-temperature limit is given by
\begin{equation}
 I_2(A:B)
 =\begin{cases}
    \dfrac{\pi}{2\beta}(L-2t), & 0\leq 2t<L,\\[6pt]
   0, & 2t>L,
  \end{cases}
 \qquad (\beta\to0),
\end{equation}
up to order $\beta^0$ terms. As is well known, the leading behavior of the mutual information is
explained by the quasi-particle picture. The two quasi-particles of each
entangled pair move in opposite directions at the speed of light, and their
separation at time $t$ is $2t$. Therefore the pairs shared by $A$ and $B$
are those emitted from a region of length $\max(L-2t,0)$, to which the
mutual information is proportional. The genuine multi-entropy
$\mathrm{GM}^{(3)}_2$ is nonvanishing under the same condition, but its
value $\tfrac12\log2$ does not depend on the length of this region.
\subsection{High-temperature limit on the torus}
\label{subsec:torus}
Next, we consider the system on a circle of circumference $2\pi$, again in
the high-temperature limit. In this limit, the replica manifold decomposes
into a sequence of long cylinders, whose circumferences in the thermal
direction depend on how the sheets are glued. Taking this into account, we
can apply the results of the previous subsection to each cylinder.

As in the previous subsection, the entangled pairs shared by $A$ and $B$ are
those emitted from the overlap of $A$ and $B$ displaced by $2t$. We will see
that each connected component of this overlap contributes $\tfrac{1}{2}\log
2$ to $\mathrm{GM}^{(3)}_2$ in the high-temperature limit. On the circle,
the overlap can have two connected components, in which case
$\mathrm{GM}^{(3)}_2=\log2$, twice the value on the infinite line. We also generalize this counting rule to displaced intervals,
for which the overlaps are counted separately for the two chiralities.

\subsubsection*{A single interval}

\begin{figure}[t]
 \centering
 \includegraphics[width=.52\linewidth]{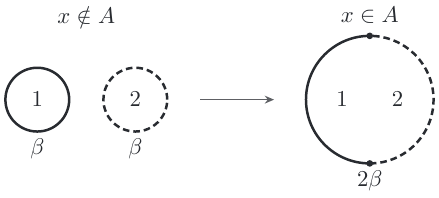}
 \caption{Thermal circles for $\operatorname{Tr}\rho_A^2$.
 Joining sheets 1 and 2 changes the vacuum energy from
 $2E_0(\beta)$ to $E_0(2\beta)$.}
 \label{fig:ordinary}
\end{figure}

As a warm-up, let us consider the purity $\operatorname{Tr}\rho_A^2$, which
gives the second R\'enyi entropy. At a fixed spatial point, we go around the
thermal circle and see how the two replicas are connected (see
Figure~\ref{fig:ordinary}). Outside $A$, the two sheets are disconnected and
each has its own thermal circle of circumference $\beta$. Inside $A$, the
two sheets are exchanged under $\tau\to\tau+\beta$, so that they form a
single thermal circle of circumference $2\beta$. The fermion is antiperiodic
around each of these circles, and its vacuum energy on a circle of
circumference $\ell$ is
\begin{equation}
 E_0(\ell)=-\frac{\pi}{6\ell}.
 \label{eq:energies}
\end{equation}

In the high-temperature limit, only the vacuum on each thermal circle
contributes to the propagation along the spatial direction. The contribution
from outside $A$ cancels against the normalization, and we are left with the
energy difference $E_0(2\beta)-2E_0(\beta)$ over the distance $L$. Thus, up
to an $L$-independent prefactor, we have
\begin{align}
 \operatorname{Tr}\rho_A^2=\operatorname{Tr}\rho_B^2
 &\propto
 \frac{e^{-(2\pi-L)2E_0(\beta)}e^{-LE_0(2\beta)}}
      {e^{-2\pi\,2E_0(\beta)}}
 \nonumber\\
 &=e^{-\pi L/(4\beta)}.
 \label{eq:purity}
\end{align}
Here the denominator is the normalization factor $Z(\beta)^2\simeq(e^{-2\pi
E_0(\beta)})^2$ of $\rho_A^2$, evaluated in the same approximation. The
prefactor that we omitted depends on the UV cutoff and cancels in $I_2$ and
$\mathrm{GM}^{(3)}_2$. Therefore, up to an $L$-independent term, the second
R\'enyi entropy is
\begin{equation}
 S_2(A)=S_2(B)\simeq\frac{\pi L}{4\beta}.
 \label{eq:single-torus}
\end{equation}

\subsubsection*{Time dependence and replica connections}

\begin{figure}[t]
 \centering
 \includegraphics[width=.79\linewidth]{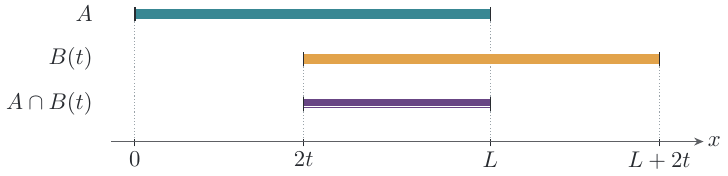}
 \caption{Projected intervals in the holomorphic coordinate for $0<2t<L$.
 The overlap on the covering line has length $L-2t$.}
 \label{fig:shift}
\end{figure}

To decompose the torus into cylinders at each time $t$, we shift the
holomorphic coordinates in \eqref{eq:coordinates} by $t$. This gives
the effective intervals
\begin{equation}
 A=[0,L],\qquad B(t)=[2t,L+2t]\quad (\mathrm{mod}\ 2\pi).
 \label{eq:AB}
\end{equation}
They are displaced by $2t$ relative to each other, while their lengths
remain $L$ (see Figure~\ref{fig:shift}). For the anti-holomorphic
coordinates, a shift by $-t$ gives $[0,L]$ and $[-2t,L-2t]$ instead. Since
the reflection $x\mapsto L-x$ (mod $2\pi$) leaves $A$ invariant and maps one
configuration to the other, the two chiralities have the same overlap
lengths and the same number of connected overlaps. We can therefore describe
both of them by the overlap of $A$ and $B(t)$.

\begin{figure}[t]
 \centering
 \includegraphics[width=.91\linewidth]{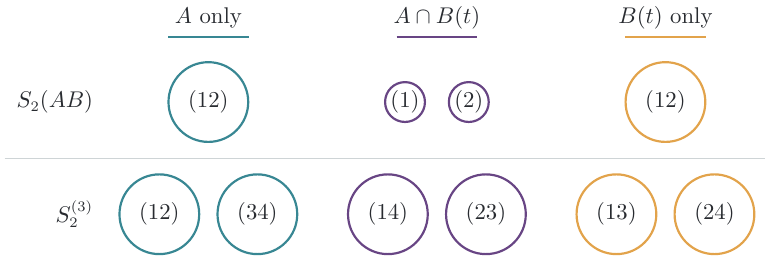}
 \caption{Cycles of the sheet permutation after one thermal period.
 The small and large circles have circumference $\beta$ and $2\beta$,
 respectively. The fermion is antiperiodic around each circle.}
 \label{fig:channels}
\end{figure}

Figure~\ref{fig:channels} shows how the replica sheets are joined in
each region. For $S_2(AB)$, crossing either branch cut exchanges the
two replicas. A region covered by only one interval thus has a single
thermal circle of circumference $2\beta$. In the overlap, crossing
both cuts returns us to the original sheet, giving two circles of
circumference $\beta$.

For $S_2^{(3)}$, each cut exchanges the four sheets in pairs, with a
different pairing for $A$ and $B$. Both a region covered by only one
interval and an overlap have two thermal circles of circumference
$2\beta$. To see this in the overlap, consider the path starting on
sheet~1,
\begin{equation}
 1\xrightarrow{B}3\xrightarrow{A}4
  \xrightarrow{B}2\xrightarrow{A}1.
 \label{eq:overlap-path}
\end{equation}
Successive crossings are separated by $\beta/2$ in Euclidean time,
so the path reaches sheet~4 after one thermal period and closes
after two.

From \eqref{eq:single-torus}, the second R\'enyi entropy per unit length is
$\pi/(4\beta)$. A region covered by only one interval contributes equally to
$S_2(A)+S_2(B)$ and to $S_2(AB)$, while the overlap contributes twice to
$S_2(A)+S_2(B)$ and does not contribute to $S_2(AB)$. Hence we obtain
\begin{equation}
 I_2(A:B)=\frac{\pi}{2\beta}\,|A\cap B(t)|+\mathcal{O}(\beta^0),
 \label{eq:MI-overlap}
\end{equation}
where $|A\cap B(t)|$ is the total overlap length on the circle.
In the quasi-particle picture, the number of entangled pairs shared
by $A$ and $B$ is proportional to this length.

For $\mathrm{GM}_2^{(3)}$, we consider the ratio
\begin{equation}
 e^{-2\mathrm{GM}_2^{(3)}}
 = \frac{e^{-2S_2^{(3)}}}
        {\operatorname{Tr}\rho_A^2\,\operatorname{Tr}\rho_B^2\,
         \operatorname{Tr}\rho_{AB}^2}.
 \label{eq:GMratio}
\end{equation}
In each segment of $A\cup B(t)$, the vacuum energy for the numerator is
$2E_0(2\beta)$, instead of $4E_0(\beta)$ for four disconnected replicas. In
the denominator, the replicas are connected in two of the three purities:
those of $A$ and $B$ in the overlap, and those of the interval in question
and of $AB$ in a segment covered by only one interval. Each of them gives
$E_0(2\beta)-2E_0(\beta)$, and their sum coincides with the shift of the
vacuum energy in the numerator,
\begin{equation}
 2E_0(2\beta)-4E_0(\beta)
 =2\bigl[E_0(2\beta)-2E_0(\beta)\bigr].
 \label{eq:energy-cancel}
\end{equation}
Outside both intervals, the replicas are disconnected and the vacuum energy
is not shifted. Therefore the exponential factors from the propagation of
the vacuum cancel in \eqref{eq:GMratio}, and $\mathrm{GM}_2^{(3)}$ in the
high-temperature limit is determined only by the OPE coefficients of the
twist operators.
\begin{figure}[t]
 \centering
 \includegraphics[width=.92\linewidth]{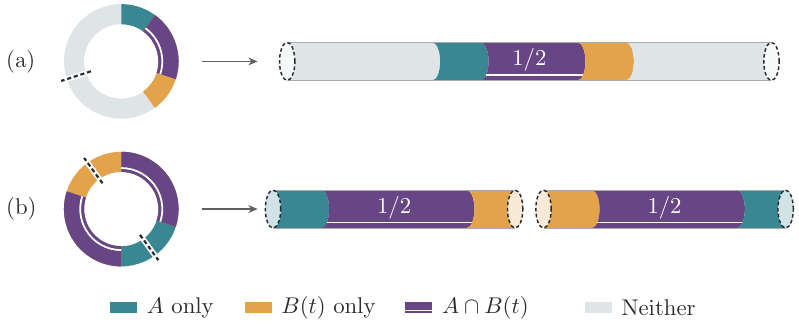}
 \caption{Decomposition of the torus into cylinders for (a) one overlap and
 (b) two overlaps. The dashed lines indicate the cuts, across which there
 are four circles of circumference $\beta$ in (a) and two circles of
 circumference $2\beta$ in (b).}
 \label{fig:cutting}
\end{figure}

\subsubsection*{Factorization in the high-temperature limit}

On the infinite line, \eqref{eq:ope-plateau} implies
$e^{-2\mathrm{GM}^{(3)}_2}\to|C_2^{(3)}|^2=1/2$ for a single overlap. To
apply this result to the torus, we regard the spatial direction as the
Euclidean time and insert a complete set of states at each cut in
Figure~\ref{fig:cutting}. If the cut lies in a segment much longer than
$\beta$, only the vacuum on each thermal circle contributes. Since the
corresponding exponential factors cancel in \eqref{eq:GMratio}, the
remaining correlation functions can be evaluated on infinitely long
cylinders. Moreover, since the vacuum on each thermal circle is even under
the fermion parity, the insertion of $(-1)^F$ for the periodic boundary
condition in the spatial direction does not affect the result.

For a single overlap, we cut the torus in the region outside both intervals,
as in Figure~\ref{fig:cutting}(a), and obtain the cylinder with a single
overlap considered above. For two overlaps, we cut it once in the segment
covered only by $A$ and once in the segment covered only by $B$, as in
Figure~\ref{fig:cutting}(b), so that each of the resulting cylinders
contains one connected component of $A\cap B(t)$. When both overlaps and the
segments between them are much longer than $\beta$, the ratio
\eqref{eq:GMratio} factorizes into the product of those for the two
cylinders, and we obtain
\begin{equation}
 e^{-2\mathrm{GM}^{(3)}_2}
 \longrightarrow |C_2^{(3)}|^4
 =\left(\tfrac12\right)^2=\tfrac14,
 \qquad
 \mathrm{GM}^{(3)}_2\longrightarrow\log 2 .
 \label{eq:overlap-rule}
\end{equation}

\begin{figure}[t]
 \centering
 \includegraphics[width=.87\linewidth]{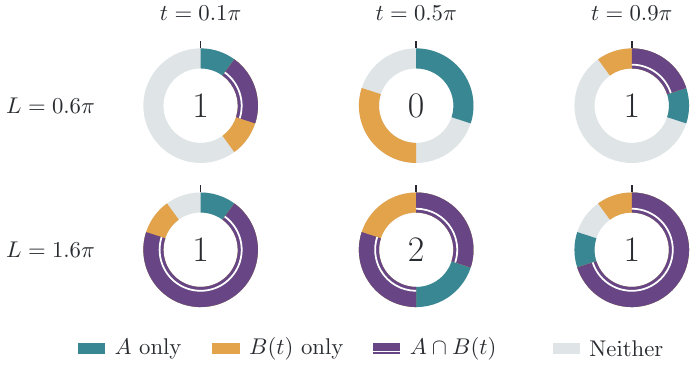}
 \caption{Overlap of $A$ and $B(t)$ on the circle. The number at the
 center of each circle is the number of connected components of
 $A\cap B(t)$. The spatial coordinate increases clockwise from the
 tick at $x=0$.}
 \label{fig:geometry}
\end{figure}

Thus, in the high-temperature limit, $I_2(A:B)$ is proportional to
the total length of $A\cap B(t)$, as in \eqref{eq:MI-overlap},
while each connected component contributes $\tfrac12\log 2$ to
$\mathrm{GM}_2^{(3)}$.

\subsubsection*{Time evolution of {\boldmath $I_2(A:B)$ and $\mathrm{GM}_2^{(3)}$}}
Let us summarize the time evolution of $I_2(A:B)$ and $\mathrm{GM}_2^{(3)}$
in the high-temperature limit. Since $B(t)$ in \eqref{eq:AB} is periodic in
$t$ with period $\pi$, it is sufficient to consider $0\le t\le\pi$. From
\eqref{eq:AB}, we have
\begin{equation}
 |A\cap B(t)|=\max(L-2t,0)+\max(L+2t-2\pi,0).
 \label{eq:length}
\end{equation}
The second term is the overlap with the part of $B(t)$ that winds
around the circle, as illustrated in Figure~\ref{fig:geometry}.

For $0<L<\pi$, there is at most one connected overlap, and we find
\begin{equation}
 \begin{array}{c|ccc}
  2t & (0,L) & (L,2\pi-L) & (2\pi-L,2\pi) \\ \hline
  \displaystyle\lim_{\beta\to0}\frac{2\beta}{\pi}I_2(A:B)
     & L-2t & 0 & L+2t-2\pi \\[3pt]
  \displaystyle\lim_{\beta\to0}\mathrm{GM}^{(3)}_2
     & \tfrac12\log2 & 0 & \tfrac12\log2
 \end{array}
 \label{eq:shortGM}
\end{equation}
The region outside both intervals has total length at least $2\pi-2L$ and
consists of at most two components. Hence we can always cut the circle in a
segment outside both intervals whose length is at least $\pi-L$. For
$\beta\ll\pi-L$, only the vacuum propagates through this segment, which is
why the result on the infinite line gives the correct plateau values for
$L<\pi$. For $2\pi-L<2t<2\pi$, we use the image $[2t-2\pi,L+2t-2\pi]$ of
$B(t)$, which overlaps with $[0,L]$.

For $\pi<L<2\pi$, the intervals always overlap.
For $\pi-L/2<t<L/2$, both terms in \eqref{eq:length} are positive and there
are two connected overlaps. Their total length is $2L-2\pi$, and each of the
two segments between them, which are covered by only one interval, has
length $2\pi-L$. We find
\begin{equation}
 \begin{array}{c|ccc}
  2t & (0,2\pi-L) & (2\pi-L,L) & (L,2\pi) \\ \hline
  \displaystyle\lim_{\beta\to0}\frac{2\beta}{\pi}I_2(A:B)
     & L-2t & 2L-2\pi & L+2t-2\pi \\[3pt]
  \displaystyle\lim_{\beta\to0}\mathrm{GM}^{(3)}_2
     & \tfrac12\log2 & \log2 & \tfrac12\log2
 \end{array}
 \label{eq:longGM}
\end{equation}
For $2\pi-L<2t<L$, each of the two cylinders in Figure~\ref{fig:cutting}(b)
contains one overlap and contributes $\tfrac12\log2$. This decomposition is
valid for $L-2t,\ L+2t-2\pi,\ 2\pi-L\gg\beta$. Near the transition times,
one of the overlap lengths becomes of order $\beta$, and the plateaus are
smoothly connected.

\subsubsection*{Generalization to displaced intervals}

Let us now take $A=[0,L]$ and $B=[d,L+d]$ (mod $2\pi$). In computing the fermionic replica partition functions, we keep
the spin structure on each replica surface fixed. The twist
operators permute the replicas without mixing the two chiralities
of the free Dirac fermion. Thus, the ratio of twist correlators
in \eqref{eq:GMratio} factorizes into holomorphic and
anti-holomorphic parts. As in \eqref{eq:AB}, these depend on $t$ and $d$ only through
$d+2t$ and $d-2t$, respectively.

Let us denote the ratio in \eqref{eq:GMratio} by $R(t,d)$ and write

 \begin{align}
  R(t,d)  &= F(2t+d)\,\bar F(-2t+d),\\
  R(t,-d) &= F(2t-d)\,\bar F(-2t-d).
 \end{align}

For aligned intervals, the two arguments are $2t$ and $-2t$.
If we combine the holomorphic part of the first line with the
anti-holomorphic part of the second, the arguments are
$2(t+d/2)$ and $-2(t+d/2)$. This gives the ratio for aligned
intervals at $t+d/2$. The other pair gives the ratio at $t-d/2$.
Thus we have
 \begin{align}
 R(t,d)R(t,-d)
 =\underbrace{F(2t+d)\,\bar F(-2t-d)}_{R(t+d/2,\,0)}
  \,\underbrace{F(2t-d)\,\bar F(-2t+d)}_{R(t-d/2,\,0)}.
 \end{align}
The reflection $x\mapsto L-x$ leaves $A$ invariant and maps
$[d,L+d]$ to $[-d,L-d]$. Hence $R(t,d)=R(t,-d)$, and the left-hand
side is simply $R(t,d)^2$. Taking the logarithm and using
$\log R(t,d)=-2\mathrm{GM}^{(3)}_2(t,d)$, we obtain
\begin{equation}
 \mathrm{GM}^{(3)}_2(t,d)
 =\frac12\left[
 \mathrm{GM}^{(3)}_2\left(t+\frac d2,0\right)
 +\mathrm{GM}^{(3)}_2\left(t-\frac d2,0\right)
 \right].
 \label{eq:dirac-displaced}
\end{equation}
It follows from \eqref{eq:shortGM} and \eqref{eq:longGM} that, at high
temperature, each connected overlap for a given chirality contributes
$\tfrac14\log 2$ to $\mathrm{GM}_2^{(3)}$. For sufficiently small
$d>0$, each transition occurs $d/2$ earlier for one chirality and
$d/2$ later for the other. This explains the additional plateaus in
Figure~\ref{fig:shiftedGM22} at
$\tfrac14\log 2$ for $L<\pi$ and $\tfrac34\log 2$ for $L>\pi$.

\section{Spin-chain}
\label{sec:spin-chain}
In this section, we describe the correlator method to compute $\mathrm{GM}_2^{(3)}$ for TFD states in spin-chain models. The correlator method is a highly useful technique for calculating entanglement entropy and was proposed and developed in \cite{cheong2003manybodydensitymatricesfree,Peschel_2003}. An extension to reflected entropy was discussed in \cite{Bueno:2020vnx,Siva:2021cgo}. 
The purpose of this section is to provide a rigorous description of these methods and to extend them to TFD states.

\subsection{The correlator method and canonical purification}
We first review the correlator method for fermionic Gaussian states and explain how the canonical purification can be implemented in terms of correlation and covariance matrices. 
\subsubsection*{Setup}
In this section, we consider the $N$-site one-dimensional hopping model with periodic boundary condition with the following Hamiltonian
\begin{align}
 {\mathbf H}=-J\sum_{i=1}^{N}(c_i^\dagger c_{i+1}+c_{i+1}^\dagger c_i)=\sum_{i,j=1}^N c_i^\dagger H_{ij}c_j, \qquad c_{N+1}=c_1.
 \label{eq:1dhopH}
\end{align}
Here $J$ denotes the hopping amplitude and $c_i,c_i^\dagger$ are Dirac fermion annihilation and creation operators, satisfying $\{c_i,c_j^\dagger\}=\delta_{ij},\ \{c_i,c_j\}=\{c_i^\dagger,c_j^\dagger\}=0$. 
Also, $H_{ij}$ is an element of the single-particle Hamiltonian matrix, which we denote by $H$. This is an $N\times N$ Hermitian matrix and is distinct from the original many-body Hamiltonian $\mathbf H$. Since $H$ is Hermitian, a unitary matrix $S$ can be chosen so that $S^\dagger H S$ is diagonal. For the periodic hopping chain, one convenient choice is the plane-wave basis,
\begin{align}
 \psi_k(j)=\frac{e^{ikj}}{\sqrt N},\qquad \sum_i\psi_k^*(i)\psi_{k'}(i)=\delta_{kk'},\qquad S_{ik}=\psi_k(i).
 \label{eq:1dhoppsi}
\end{align}
where the allowed momenta are $k=\frac{2\pi m}{N}$ with $m=0,1,\ldots,N-1$, as required by the periodic boundary condition. 
Defining $F_k =\sum_i S_{ki}^\dagger c_i,\ c_i=\sum_kS_{ik} F_k$ gives $\{F_k,F_{k'}^\dagger\}=\delta_{kk'},\ \{F_k,F_{k'}\}=\{F_k^\dagger,F_{k'}^\dagger\}=0$ and
\begin{align}
 {\mathbf H} =\sum_k E_kF_k^\dagger F_k, \qquad E_k=-2J\cos k.
\label{eq:1dhopdiag}
\end{align}

And, we denote the vacuum state and the occupied state of the $i$-th site as $\ket{0_i}$ and $\ket{1_i}$, respectively. 
The subscript $i$ may be omitted, or they may be written collectively as $\ket{n_i}$ (where $n_i = 0$ or $1$). To ensure clarity, note that we define a basis of $N$-sites as 
\begin{align}
\ket{\vec n}=\prod_{i=1}^N(c_i^\dagger)^{n_i}\ket{\Omega} = (c_1^\dagger)^{n_1}(c_2^\dagger)^{n_2}\cdots (c_N^\dagger)^{n_N}\ket{\Omega} = \ket{n_1}\otimes\ket{n_2} \cdots \otimes \ket{n_N}.
\end{align}
here we choose $\ket{\Omega} = \ket{0_1} \otimes\ket{0_2} \cdots \otimes \ket{0_N}$ as the reference state. The basis generated by acting on $\ket{\Omega}$ with products of the creation operators $c^\dagger_i$ is called the {\it site basis}. 
Note that $i$ is in ascending order from left to right and $n_i \in \{0,1\}$ and $\vec{n} = (n_1, n_2 ,\cdots,n_N)$. 
From here on, we will denote the product of the indices sorted in ascending order from the left as $\prod_{i=1}^Na_i = a_1 a_2 \cdots a_N$, and the product of the indices sorted in descending order from the left as $\prod_{i=N}^1a_i = a_N a_{N-1} \cdots a_1$.

\subsubsection*{The correlation matrix formulation} 
In the following, we consider a state $\ket{\Psi}$ defined on these $N$-sites that satisfies Wick's theorem, which we refer to as a {\it Gaussian state}. In this subsection, we further assume that this state is {\it number-conserving}, meaning that its density matrix commutes with the particle-number operator.

We define the correlation matrix $C$ whose component is $C_{ij} = \braket{\Psi|c_i^\dagger c_j|\Psi}$. Partition the $N$ sites into subsystems $A$ and $\bar A$, and let $\rho_A={\rm Tr}_{\bar A}\ket{\Psi}\bra{\Psi}$. For $i,j\in A$, the restricted correlation matrix can be written as
\begin{align}
(C_A)_{ij} \equiv \left. C_{ij}\right|_{i,j \in A}
={\rm Tr}_A(\rho_Ac_i^\dagger c_j).
\end{align}
Since Wick's theorem continues to hold for correlation functions restricted to a subsystem, the reduced density matrix $\rho_A$ is also Gaussian. Furthermore, the number-conserving property is preserved, so $\rho_A$ can be written as
\begin{align}
 \rho_A \propto \exp\left[-\sum_{i,j=1}^{N_A}c_i^\dagger h_{ij}c_j\right].
 \label{eq:gaussiandm}
\end{align}
Here $N_A$ is the number of sites in $A$. The matrix $h$ is called the single-particle entanglement Hamiltonian; it should not be confused with the physical Hamiltonian $H$. $h$ is taken Hermitian by  Hermiticity of $\rho$. So we can take a unitary matrix $U$ which diagonalize $h$ so that $h=U^\dagger{\rm diag}(\varepsilon_1,\ldots,\varepsilon_{N_A})U$. Defining $d_r=\sum_iU_{ri}c_i$, these satisfy the same canonical anticommutation relations as $c_i$ and number operator commute with each other, then
\begin{align}
 \rho_A \propto \prod_{r=1}^{N_A} e^{-\varepsilon_rd_r^\dagger d_r}
\end{align}
Since $d_r^\dagger$ and $c_i^\dagger$ are simply unitary transformation, they can share the same vacuum state. So we can also decompose $\ket{\Omega} = \bigotimes_{r=1}^N \ket{\tilde{0}_r}$ where $\ket{\tilde{0}_r}$ is vacuum state for $r$-th mode $d_r$. 
And let us denote the excited state of $r$-th mode as $\ket{\tilde{1}_r}$. Here, too, $r$ is sometimes omitted, or it may simply be written as $\ket{\tilde m_r}$ (${\tilde m_r} = 0$ or $1$).
We refer to this as the \emph{entanglement-mode basis}. 
For a general $N$-mode system, we define the entanglement-mode basis as
\begin{align}
\ket{\vec {\tilde{m}}}=\prod_{r=1}^{N}(d_r^\dagger)^{\tilde{m}_r} \ket{\Omega} = \ket{\tilde{m}_1} \otimes  \ket{\tilde{m}_2} \cdots \otimes \ket{\tilde{m}_N}
\end{align}
where $\vec{\tilde m} = (\tilde m_1,\tilde m_2,\cdots,\tilde m_N) \in \{0,1\}^{N}$. In this basis, normalized $\rho_A$ can be written as
\begin{align}
 \rho_A= \frac{1}{\mathcal Z} \sum_{\vec{\tilde m} \in \{0,1\}^{N_A}} e^{-\sum_r \varepsilon_r \tilde m_r} \ket{\vec {\tilde{m}}}\bra{\vec {\tilde{m}}},\ \qquad {\mathcal Z}=\prod_{r=1}^{N_A} Z_r,\ \qquad Z_r = 1+e^{-\varepsilon_r}
 \label{eq:rhoAfor}
\end{align}
Writing as tensor product, then 
\begin{align}
 \rho_A= \bigotimes_{r=1}^{N_A} ((1-p_r) \ket{\tilde{0}_r}\bra{\tilde{0}_r} + p_r\ket{\tilde{1}_r}\bra{\tilde{1}_r} ),\ \qquad p_r = \frac{e^{-\varepsilon_r}}{1+e^{-\varepsilon_r}}
\end{align}
Using $c_i=\sum_rU_{ri}^*d_r$ and $\braket{\vec{\tilde{m}}|d_r^\dagger d_s |\vec{\tilde{m}}} = \delta_{rs}\tilde{m}_r$, we find
\begin{align}
 (C_A)_{ij}
 &=\sum_{r,s}U_{ri}U_{sj}^* {\rm Tr}_A(\rho_A d_r^\dagger d_s)  =\sum_rU_{ri}p_rU_{rj}^*.
\end{align}
Thus, the eigenvalues of $C_A$ are precisely the entanglement-mode occupations $p_r$. Moreover, one can generally show that, in matrix form, $C_A=(I+e^{h^*})^{-1}$. Therefore, $h$ and $C_A$ can be diagonalized using the same unitary matrix, up to complex conjugation. 

Once $p_r$ is obtained by diagonalization, we can calculate the von Neumann entropy
\begin{align}
 S(\rho_A)&=-{\rm Tr}\rho_A\log\rho_A =-\sum_r[p_r\log p_r+(1-p_r)\log(1-p_r)],
\end{align}
and the $n$-th R\'enyi entropies,
\begin{equation}
 S_n(\rho_A)=\frac{1}{1-n}\log{\rm Tr}\rho_A^n =\frac{1}{1-n}\log\prod_r[p_r^n+(1-p_r)^n].
 \label{eq:renyiC}
\end{equation}

\subsubsection*{The correlation matrix for Slater determinant states} 
From the above, for number-conserving Gaussian states, the Gaussian property allows us to extract the entanglement modes by diagonalizing the correlation matrix.
Therefore, to apply this method, it is necessary to evaluate the correlation matrix directly. The details depend on the Gaussian state under consideration, but here we use {\it Slater determinant state} as an example of number-conserving Gaussian state. 

Let $\mathcal E$ be the set of occupied energy levels. The Slater determinant state $\ket{\Psi}$ is
\begin{align}
\ket{\Psi}=\prod_{k\in\mathcal E}F_k^\dagger\ket{\Omega}.
\end{align}
Note that here, just as in the case of entanglement modes, the diagonalization into the energy basis is performed via a unitary transformation from site basis, so the vacuum state can be taken as common to both cases. 
Since each $F_k^\dagger$ is a simple linear combination of site creation operators, this state is generally a superposition of site-basis states with the same total particle number. 
Therefore, this state is number-conserving, since $\hat N|\Psi\rangle=|\mathcal E||\Psi\rangle$ implies $[\rho,\hat N]=0$ for $\rho=|\Psi\rangle\langle\Psi|$. In the energy basis,
\begin{align}
\braket{\Psi | F_k^\dagger F_{k'} | \Psi} = 
\begin{cases}
1 & k = k' \in \mathcal{E}\\
0 & \text{otherwise}
\end{cases}
\end{align}
This result is independent of the ordering of $F_k^\dagger$ in $\ket{\Psi}$. Consequently, its two-point correlation matrix is
\begin{align}
 C_{ij}&=\braket{\Psi|c_i^\dagger c_j|\Psi}
 =\sum_{k,k'}S_{ik}^*S_{jk'}\braket{\Psi|F_k^\dagger F_{k'}|\Psi}
 =\sum_{k\in\mathcal E}S_{ik}^*S_{jk}.
 \label{eq:slaterC}
\end{align}
The anomalous correlators $\langle c_ic_j\rangle$ and $\langle c_i^\dagger c_j^\dagger\rangle$ vanish because the particle number is fixed; the remaining normal correlator is $\langle c_ic_j^\dagger\rangle=\delta_{ij}-C_{ji}$. And note that $C$ is Hermitian. 

Slater determinant states were considered here merely as simple examples of number-conserving Gaussian states whose two-point correlation functions can be evaluated explicitly.
Note that the method using the correlation matrix is not restricted to Slater determinant states, but can be applied to any number-conserving Gaussian state whose two-point correlation functions are known.
However, if the state has nonvanishing anomalous correlations, the more general covariance matrix formalism introduced below is required.

\subsubsection*{The covariance matrix formulation}
Let us introduce the computational method using a covariance matrix.
Although this method requires the evaluation of larger matrices, this applies to general fermionic Gaussian states, including states with anomalous pairing correlations that are not number-conserving.

This formulation uses Majorana operators, $ x_i=c_i+c_i^\dagger,\ y_i=-i(c_i-c_i^\dagger)$, which obey $\{x_i,x_j\}=\{y_i,y_j\}=2\delta_{ij},\ \{x_i,y_j\}=0$.
Collect them into the column vector $\Psi=(x_1,\ldots,x_N,y_1,\ldots,y_N)^T$, so that $\{\Psi_a,\Psi_b\}=2\delta_{ab}$ where $\Psi_a$ is $a$-th component of $\Psi$. Restricting this to subsystem $A$ gives the $2N_A$ component vector $\Psi_A$. Let us define the covariance matrix by
\begin{equation}
\Gamma_A \equiv i\bigl(\langle\Psi_A\Psi_A^T\rangle-I\bigr), \qquad (\Gamma_A)_{ab}=\frac{i}{2}\langle[\Psi_a,\Psi_b]\rangle.
 \label{eq:gammadef}
\end{equation}
Since this is a real antisymmetric matrix, using a real orthogonal matrix $O$, it can be transformed into the standard form. In other words, if we let the parameters be $\lambda_r$, then
\begin{align}
\tilde\Gamma_A = O\Gamma_AO^T = \begin{pmatrix}0&\Lambda\\-\Lambda&0\end{pmatrix},
 \qquad \Lambda \equiv {\rm diag}(\lambda_1,\ldots,\lambda_{N_A})
 \label{eq:tildegamma}
\end{align}
From here on, we define the transformed Majorana operators by 
\begin{align}
\tilde\Psi_A=O\Psi_A, 
\label{eq:PsiandO1}
\end{align}
where $(\tilde x_1,\ldots,\tilde x_{N_A},\tilde y_1,\ldots,\tilde y_{N_A})^T \equiv \tilde\Psi_A$. We then introduce $d_r=(\tilde x_r+i\tilde y_r)/2$, which satisfy
\begin{align}
\langle d_r^\dagger d_s \rangle = \frac{1+\lambda_r}{2}\delta_{rs},\qquad \langle d_r d_s \rangle = \langle d_r^\dagger d_s^\dagger \rangle = 0
\end{align}
For Gaussian states, the reduced density matrix is completely determined by the two-point correlation functions. Therefore, as in \eqref{eq:rhoAfor}, we obtain
\begin{align}
 \rho_A &= \bigotimes_{r=1}^{N_A} ((1-p_r) \ket{\tilde{0}_r}\bra{\tilde{0}_r} + p_r\ket{\tilde{1}_r}\bra{\tilde{1}_r} )= \frac{1}{\mathcal Z}\prod_{r=1}^{N_A} e^{-\varepsilon_r d_r^\dagger d_r},\qquad p_r = \frac{1+\lambda_r}{2}=\frac{e^{-\varepsilon_r}}{1+e^{-\varepsilon_r}}
 \label{eq:rdmforgengau}
\end{align}
Here, $\ket{\tilde 0_r}$ and $\ket{\tilde 1_r}$ denote the vacuum and occupied states defined with respect to $d_r$, respectively. Unlike the number-conserving case, the operators $d_r$ are generally related to $c_i$ by a Bogoliubov transformation\footnote{Since $\tilde\Psi_A=O\Psi_A$ with a general real orthogonal matrix $O$, and the Majorana operators are linear combinations of $c_i$ and $c_i^\dagger$, the resulting $d_r=(\tilde x_r+i\tilde y_r)/2$ generally contains both $c_i$ and $c_i^\dagger$.}. Consequently, the entanglement-mode vacuum for general Gaussian state $|\Omega_d\rangle\equiv\bigotimes_{r=1}^{N_A}|\tilde{0}_r\rangle$ does not necessarily coincide with the site vacuum $|\Omega\rangle$. So, we define the entanglement-mode basis for general Gaussian state as
\begin{align}
\ket{\vec{\tilde m}}_d \equiv \prod_{r=1}^{N_A} (d_r^\dagger)^{\tilde m_r} \ket{\Omega_d}
\end{align}
In addition, note that this $d_r$ satisfies canonical anticommutation relations\footnote{When $O$ is divided into blocks as shown in 
$O = \left(\begin{array}{cc}
P & Q \\
R & S
\end{array}\right)$, the transformation of $x,y$, and $\tilde x, \tilde y$, is 
\begin{align*}
\tilde x_r = \sum_i (P_{ri} x_i + Q_{ri}y_i),\qquad \tilde y_r = \sum_i (R_{ri} x_i + S_{ri}y_i).
\end{align*}
Using this, we can explicitly express the relationship between $d_r$ and $c_i$, and by also utilizing the orthogonality of $O$, we can prove it.}. Nevertheless, since $d_r$ diagonalize $\rho_A$ also in the general Gaussian case, we retain the same notation $d_r$ and $p_r$ for the entanglement modes and their occupation probabilities.

Since $p_r = \frac{1+\lambda_r}{2}$, the second R\'enyi entropy is
\begin{align}
 S_2(A)&=-\log\prod_{r=1}^{N_A}
 \left[\left(\frac{1+\lambda_r}{2}\right)^2
       +\left(\frac{1-\lambda_r}{2}\right)^2\right]
 =-\log\prod_{r=1}^{N_A}\frac{1+\lambda_r^2}{2}.
\end{align}
Moreover,
\begin{align}
 \det\left(\frac{I-\tilde\Gamma_A^2}{2}\right)
 =\prod_{r=1}^{N_A}\left(\frac{1+\lambda_r^2}{2}\right)^2.
\end{align}
Since the determinant is invariant under orthogonal changes of basis,
\begin{equation}
 S_2(A)=-\frac12\log\det\left(\frac{I-\Gamma_A^2}{2}\right).
 \label{eq:S2Gamma}
\end{equation}
Thus one may work directly with the site-basis covariance matrix without explicitly bringing it to canonical form. 

Therefore, if we evaluate $\Gamma_A$ using the site-basis, we can immediately calculate $S_2(A)$. General Gaussian states have normal correlations $(C_A)_{ij} = \langle c_i^\dagger c_j\rangle$ and anomalous correlation $(D_A)_{ij} = \langle c_i c_j\rangle$ for $i,j\in A$ in general. By using this, the components can be obtained as
\begin{align}
 \langle x_ix_j\rangle &=\langle c_ic_j+c_ic_j^\dagger+c_i^\dagger c_j+c_i^\dagger c_j^\dagger\rangle =\delta_{ij}+2i\Im (C_A + D_A)_{ij},\\
 \langle x_iy_j\rangle & = - \langle y_jx_i\rangle =\langle-i c_ic_j+i c_ic_j^\dagger-i c_i^\dagger c_j+i c_i^\dagger c_j^\dagger\rangle =i\delta_{ij}-2i\Re (C_A + D_A)_{ij},\\
 \langle y_iy_j\rangle &=\langle- c_ic_j+ c_ic_j^\dagger+ c_i^\dagger c_j-c_i^\dagger c_j^\dagger\rangle =\delta_{ij}+2i\Im (C_A - D_A)_{ij}.
\end{align}
Consequently, in site basis with ordering $(x_1 \cdots, x_{N_A}, y_1, \cdots, y_{N_A})$, from $ \langle\Psi_A\Psi_A^T\rangle=I-i\Gamma_A$, the covariance matrix can be written as
\begin{align}
 \Gamma_A&=\begin{pmatrix}
 -2\Im (C_A+D_A)&-I+2\Re (C_A+D_A)\\
 I-2\Re (C_A+D_A)^T&-2\Im (C_A-D_A)
 \end{pmatrix}.
 \label{eq:GammaC}
\end{align}
In particular, $D_A = 0$ for number-conserving states. Thus, \eqref{eq:GammaC} shows that the restricted correlation matrix $C_A$ and $D_A$ completely determines the restricted covariance matrix $\Gamma_A$.
\begin{quote}
\emph{Summary so far}: the second R\'enyi entropy can be computed by diagonalizing $C_A$ and using \eqref{eq:renyiC} with $n=2$ for number-conserving Gaussian states, or, more generally, by constructing $\Gamma_A$ from \eqref{eq:GammaC} and using \eqref{eq:S2Gamma} for general Gaussian states. For number-conserving states, these two methods are equivalent.
\end{quote}

The main advantage of these methods is their computational efficiency. For a general state, the reduced density matrix has dimension $2^{N_A}\times 2^{N_A}$, so its direct diagonalization requires $O(8^{N_A})$ operations using standard algorithms. For Gaussian states, however, the entanglement entropy can be computed from correlation or covariance matrices of size $O(N_A)$, reducing the computational cost of diagonalization to $O(N_A^3)$.

\subsubsection*{Correlation and covariance matrices of $\rho^{(2)}$}
Ultimately, we want to compute 2nd R\'enyi tri-partite entropy $S_2^{(3)}(A:B:C)$ and 2nd R\'enyi genuine tri-partite entropy $\text{GM}_2^{(3)}(A:B:C)$ for pure tri-partite states defined on the three subsystems ABC that partition the $N$-site system by using the following formula \cite{Liu:2024ulq,Iizuka:2025ioc,Iizuka:2025elr}
\begin{align}
S_2^{(3)}(A:B:C)&=\frac{1}{2}S_R^{(2,2)}(A:B) + S_2(AB)\\
\mathrm{GM}_2^{(3)}(A:B:C) &=\frac{1}{2} \left[ S_R^{(2,2)}(A:B)-I_2(A:B) \right].
 \label{eq:tfd-GM}
\end{align}
Here $ I_2(A:B)=S_2(A)+S_2(B)-S_2(AB)$ is the second R\'enyi mutual information and $S_R^{(2,2)}(A:B)$ is the second R\'enyi reflected entropy of $AA'$ in the canonical purification of $\rho^{(2)}_{AB}$ which is the normalized squared density matrix on subsystem $AB$,
\begin{align}
 \rho_{AB}^{(2)} \equiv \frac{\rho_{AB}^2}{{\rm Tr}\rho_{AB}^2} =\bigotimes_{r=1}^{N_{AB}} \frac{\ket{\tilde0_r}\bra{\tilde0_r}+e^{-2\varepsilon_r}\ket{\tilde1_r}\bra{\tilde1_r}}{1+e^{-2\varepsilon_r}}.
\end{align}
In the following, we treat $AB$ as a single subsystem and apply the formulas derived above, replacing $C_A$ and $\Gamma_A$ with $C_{AB}$ and $\Gamma_{AB}$, respectively. 
Since $\rho_{AB}^{(2)}$ is obtained from $\rho_{AB}$ by simply replacing $\varepsilon_r$ with $2\varepsilon_r$, the corresponding correlation matrix $C_{AB}^{(2)}$ can be expressed as follows:
\begin{align}
 (C_{AB}^{(2)})_{ij}
 ={\rm Tr}(\rho_{AB}^{(2)}c_i^\dagger c_j)
 =\sum_rU_{ri}p_r^{(2)}U_{rj}^*,
 \qquad
 p_r^{(2)}=\frac{e^{-2\varepsilon_r}}{1+e^{-2\varepsilon_r}}
 =\frac{p_r^2}{p_r^2+(1-p_r)^2}.
\end{align}
Since $p_r$ is also an eigenvalue of $C_{AB}$ when diagonalized with the same $U$, $C_{AB}^{(2)}=C_{AB}^2\bigl[C_{AB}^2+(I-C_{AB})^2\bigr]^{-1}$ is held in the site basis.
Using this approach, the covariance matrix $\Gamma^{(2)}_{AB}$ defined by $\rho^{(2)}_{AB}$ can also be constructed from $\Gamma_{AB}$, which was calculated using $\rho_{AB}$. Specifically, since \eqref{eq:tildegamma} can be expressed as
\begin{align}
 \tilde{\Gamma}_{AB} \equiv \bigoplus_{r=1}^{N_{AB}} \tilde{B}_r, \qquad \tilde{B}_r=\begin{pmatrix}0&\lambda_r\\-\lambda_r&0\end{pmatrix},
 \qquad \tilde{B}_r^2=-\lambda_r^2I_2.
\end{align}
by appropriately changing the basis. Then
\begin{align}
 2\tilde{B}_r(I-\tilde{B}_r^2)^{-1}
 =\begin{pmatrix}0&\lambda_r^{(2)}\\-\lambda_r^{(2)}&0\end{pmatrix},
 \qquad \lambda_r^{(2)} \equiv \frac{2\lambda_r}{1+\lambda_r^2}
 =2p_r^{(2)}-1.
\end{align}
Transforming back by using $O$ from canonical form gives new covariance matrix $\Gamma_{AB}^{(2)}$ for $\rho^{(2)}_{AB}$ as \begin{align}
\Gamma_{AB}^{(2)}=2\Gamma_{AB}(I-\Gamma_{AB}^2)^{-1}.
\end{align}

\subsubsection*{Canonical purification: the 00/11 representation}
We next construct the canonical purification (CP). Although the immediate application is to $\rho_{AB}^{(2)}$, we will discuss this in the context of a general density matrix $\rho$ on $\mathcal H$. In the following CP construction, $N$ denotes the number of fermionic modes on which $\rho$ acts.
Introduce an auxiliary Hilbert space
$\mathcal H'$ and fix the antiunitary identification
\begin{equation}
 \mathcal P:\mathcal H\longrightarrow\mathcal H',\qquad
 \mathcal P\left(\sum_{\vec n \in \{0,1\}^N} a_{\vec n}\ket{ \vec n}\right)=\sum_{\vec n \in \{0,1\}^N} a_{\vec n}^*\ket {\vec n}'.
 \label{eq:antiunitaryP}
\end{equation}
Here $\{\ket{\vec n}\}$ is the chosen site basis and $\{\ket{ \vec n}'\}$ is its auxiliary copy. However site basis of auxiliary system is defined as descending order from the left 
\begin{align}
\ket{\vec n}' =\prod_{i=N}^1(c_i^{\prime \dagger})^{n_i}\ket\Omega'=\ket{n_N}'\otimes \ket{n_{N-1}}' \cdots \otimes \ket{n_1}',\ \qquad
\ket \Omega' = \bigotimes_{i=N}^1 \ket{0_i}'.
\end{align}
We will discuss the convenience of interpreting it this way later. 
The induced operator-to-state map and canonical purification $\ket{\rm CP}$ is defined as
\begin{equation}
 {\rm vec}_{\mathcal P}(\ket u\bra v) \equiv \ket u\otimes\mathcal P\ket v,
 \qquad \ket{\rm CP}\equiv {\rm vec}_{\mathcal P}(\sqrt\rho).
 \label{eq:vecP}
\end{equation}
First, let’s clarify the relationship between the fermion operators of original and auxiliary copy. For any site basis of auxiliary copy,
\begin{align}
\mathcal{P}c_i^\dagger \mathcal{P}^{-1}\ket{\vec{n}}'=\mathcal{P}c_i^\dagger \ket{\vec{n}} = (-1)^{\sum_{j<i} n_j} (1-n_i) \ket{n_1 ,\cdots, 1,\cdots}'
\end{align}
holds. On the other hand, $c_i^{\prime\dagger}\Pi_c'
\ket{\vec n}'$ gives the same result, where
$\Pi_c'\equiv(-1)^{N_c'}$ is the site-fermion
parity operator on the auxiliary system, with
$N_c'=\sum_{i=1}^N c_i^{\prime\dagger}c_i'$
\footnote{In the original system, we define
$\Pi_c\equiv(-1)^{\hat N_c}$, where
$\hat N_c=\sum_{i=1}^N c_i^\dagger c_i$.}. So 
\begin{align}
\mathcal{P} c_i^\dagger \mathcal{P}^{-1} = c_i^{\prime \dagger} \Pi_c'\ \qquad \mathcal{P} c_i \mathcal{P}^{-1} = \Pi_c' c_i^{\prime}
\label{eq:Pandc}
\end{align}
holds. The canonical purification can be denoted as $\ket{\rm CP}=\sum_{\vec n, \vec m}(\sqrt\rho)_{\vec n \vec m}\ket{\vec n}\ket {\vec m}'$ in components. The original reduced density matrix satisfies ${\rm Tr}_{\mathcal H'}\ket{\rm CP}\bra{\rm CP}=\rho$.
Writing $X_{nm}=(\sqrt\rho)_{\vec n \vec m}$, tracing out the original system instead gives
\begin{align}
 \rho_{\mathcal H'}
 &=\sum_{n,m,k}X_{kn}X_{km}^*\ket{\vec n}'\bra{\vec m}'
 =\sum_{n,m}(X^TX^*)_{nm}\ket{\vec n}'\bra{\vec m}'
 =\sum_{n,m}\rho^\ast_{\vec n \vec m}\ket{\vec n}'\bra{\vec m}'.
\end{align}
So this indicates auxiliary system has to satisfy $\bra{\vec n}'\rho_{\mathcal H'} \ket{\vec m}'  = \rho_{\vec n \vec m}^\ast= \braket{\vec n|' \mathcal P \rho\mathcal P^{-1} |\vec m}'$. From this, $\rho_{\mathcal H'} = \mathcal P \rho\mathcal P^{-1}$ holds for general Gaussian state.

Especially, for a number-conserving Gaussian density matrix, we can write 
\begin{align}
\rho=\mathcal Z^{-1}e^{-c^\dagger hc},\ \qquad \rho_{\mathcal H'} =\mathcal Z^{-1}e^{-c'{}^\dagger h^Tc'}.
\label{eq:rhoandrhoprime}
\end{align}
In fact, Using \eqref{eq:Pandc} and the Hermiticity of $h$, we obtain the following identity
\begin{align}
\mathcal P (c^\dagger h c) \mathcal P^{-1} = \sum_{ij} h_{ij}^\ast c_i^{\prime \dagger}\left(\Pi_c' \right)^2 c_j^{\prime } = \sum_{ij} h_{ij}^\ast c_i^{\prime \dagger} c_j^{\prime} =  c^{\prime \dagger} h^T c^{\prime}
\end{align}
where we use Hermicity $h^\dagger=h$. Thus entanglement Hamiltonian in auxiliary copy is regarded as $h^T$. Since $UhU^\dagger={\rm diag}(\varepsilon_r),\ U^*h^TU^T={\rm diag}(\varepsilon_r)$, the two sets of entanglement modes are
\begin{align}
d_r=\sum_iU_{ri}c_i,\qquad d_r'=\sum_iU_{ri}^\ast c_i'.
 \label{eq:conjugatemodes}
\end{align}
The complex conjugation in the auxiliary transformation is required by the antiunitarity of $\mathcal P$. Next, let us consider how $\mathcal{P}$ acts entanglement-mode basis. From \eqref{eq:Pandc} and ${\mathcal P} \Pi_c \mathcal P^{-1} = \Pi_c'$ which can be derived from $\Pi_c=\prod_{i=1}^N(1-2c_i^\dagger c_i)$,
\begin{align}
\mathcal{P} \ket{\vec{\tilde{m}}} &= \prod_{r=1}^N \left( \sum_i U_{ri} c_i^{\prime \dagger} \Pi_c'\right)^{\tilde{m}_r}\ket{\Omega}' = (-1)^{k(k-1)/2} \prod_{r=1}^N \left( \sum_i U_{ri} c_i^{\prime \dagger} \right)^{\tilde{m}_r}\ket{\Omega}'\notag \\
&= \prod_{r=N}^1 \left( \sum_i U_{ri} c_i^{\prime \dagger} \right)^{\tilde{m}_r}\ket{\Omega}'
\label{eq:Ptom0011}
\end{align}
where $k=\sum_r \tilde{m}_r$. The extra sign in first line arises because $\Pi_c'$ is anti-commutative with $c_i^{\prime \dagger}$. In second line, by changing the order of index $r$ to descending order from left, this sign can be absorbed. Since $d^{\prime \dagger} = U c^{\prime \dagger}$ in this 00/11 CP, then this is just $\ket{\vec{\tilde m}}' = \prod_{r=N}^1 (d_r^{\prime \dagger})^{\tilde m_r} \ket{\Omega}'$. So, in this definition, $\mathcal{P} \ket{\vec{\tilde{m}}} =\ket{\vec{\tilde{m}}}' $ holds. In the entanglement-mode basis, the purification takes the familiar form
\begin{equation}
 \ket{\rm CP}_{00/11}
 ={\rm vec}_{\mathcal P} (\sqrt{\rho}) = \frac{1}{\sqrt{\mathcal Z}} \sum_{\vec {\tilde m}} e^{-\frac{1}{2} \sum_r \varepsilon_r \tilde{m}_r} \ket{\vec{\tilde m}}\ket{\vec{\tilde m}}'.
 \label{eq:CPpair}
\end{equation}

We now extend this construction to general Gaussian states, including those with anomalous correlations. As discussed above, the entanglement modes are defined by diagonalizing the covariance matrix through a real orthogonal transformation $\tilde\Psi=O\Psi$, with $d_r=(\tilde x_r+i\tilde y_r)/2$. Using \eqref{eq:Pandc} and the antiunitarity of $ \mathcal P$, we obtain
\begin{align}
\mathcal P\Psi \mathcal P^{-1}=i\Pi_c' Q\Psi',
\qquad Q=\begin{pmatrix}0&I_N \\I_N &0\end{pmatrix}.
\end{align}
We therefore define the auxiliary entanglement modes by
\begin{align}
\tilde\Psi'=O'\Psi',\qquad O'=QOQ,\qquad
d'_r=(\tilde x'_r+i\tilde y'_r)/2,
\label{eq:PsiandO2}
\end{align}
which satisfy $\mathcal P d_r \mathcal P^{-1}= \Pi_c'  d'_r$. This works as entanglement-mode of auxiliary system. In fact, the reduced density matrix is diagonalized by $d_r$ as \eqref{eq:rdmforgengau}, therefore
\begin{align}
\rho_{\mathcal H'}=\mathcal P \rho \mathcal P^{-1} = \mathcal Z^{-1}\prod_{r=1}^{N} e^{-\varepsilon_r d_r^{\prime \dagger}d_r'}
\end{align}
Next, let us examine how $\mathcal P$ acts on the entanglement-mode basis. For the general Gaussian state,
\begin{align}
\mathcal{P} \ket{\vec{\tilde{m}}}_d &= \prod_{r=1}^N \left( d_r^{\prime \dagger} \Pi_c' \right)^{\tilde{m}_r} \mathcal{P} \ket{\Omega_d} = (-1)^{k(k-1)/2} \prod_{r=1}^N \left( d_r^{\prime \dagger} \right)^{\tilde{m}_r} \prod_{r=1}^N \left( \Pi_c'  \right)^{\tilde{m}_r} \ket{\Omega_d}'\notag \\
&= (-1)^{k(k-1)/2} \prod_{r=1}^N \left( d_r^{\prime \dagger} \right)^{\tilde{m}_r} \prod_{r=1}^N \left( \frac{1}{\det O'}\Pi_d' \right)^{\tilde{m}_r} \ket{\Omega_d}' = \prod_{r=N}^1 \left( d_r^{\prime \dagger} \right)^{\tilde{m}_r}\ket{\Omega_d}'
\label{eq:Ptom0011general}
\end{align}
Here $\ket{\Omega_d}'\equiv\mathcal P\ket{\Omega_d}$ is the auxiliary entanglement-mode vacuum, annihilated by all $d_r'$. 
We define the corresponding parity operator by $\Pi_d'=(-1)^{N'_d}$, where $N'_d=\sum_{r=1}^N d_r^{\prime\dagger}d_r'$.
It satisfies
\begin{align}
\Pi_d' = (\det O') \Pi_c' = (\det O)\Pi_c'
\end{align}
Finally we take $\det O = +1$. Therefore, since the final state is simply an entanglement-mode basis of an appropriate auxiliary system that incorporates changes in the vacuum state, if we define the entanglement-mode basis of auxiliary system as $\ket{\vec{\tilde m}}'_d \equiv \prod_{r=N}^1 (d_r^{\prime \dagger})^{\tilde m_r} \ket{\Omega_d}'$ and this term with the coefficients in reverse order, then, in this definition, $\mathcal{P} \ket{\vec{\tilde{m}}} =\ket{\vec{\tilde{m}}}' $ holds. 
Therefore, in this sense, the CP takes the form \eqref{eq:CPpair} even in both cases.

The state in \eqref{eq:CPpair} does not conserve the total particle number of the doubled system, so it is convenient to use the covariance matrix. In computing the covariance matrix, we take the fermionic operators of the two copies to satisfy the joint canonical anticommutation relations, including $\{d_r,d'_s\}=\{d_r,d_s'{}^\dagger\}=0$. 
Since $\braket{d_r'd_s'}=\braket{d_r^{\prime \dagger}d_s^{\prime \dagger}}=0$ and $\braket{d_r^{\prime \dagger}d_s'}=p_r \delta_{rs}$ hold, the same-copy blocks reproduce the original diagonal covariance matrix \eqref{eq:tildegamma}. The nonzero mixed components are 
\begin{align}
 \tilde\Gamma_{\tilde x_r\tilde y'_s}
 &=\tilde\Gamma_{\tilde y_r\tilde x'_s}= -2\sqrt{p_r(1-p_r)}\,\delta_{rs}
 =-\sqrt{1-\lambda_r^2}\,\delta_{rs}.
 \label{eq:CPcomp}
\end{align}
from $\braket{d_r^\dagger d_s'}=\braket{d_r^{\prime \dagger} d_s}=0$ and $\braket{d_r d_s'}=-\sqrt{p_r(1-p_r)}\delta_{rs}$. The $\tilde x\tilde x'$ and $\tilde y\tilde y'$ components vanish, and the remaining entries follow by antisymmetry. With the ordering $(\tilde x,\tilde y,\tilde x',\tilde y')^T$, covariance matrix becomes as follows in entanglement-mode basis
\begin{align}
 \tilde\Gamma_{\rm tot}=
 \begin{pmatrix}
 0&\Lambda&0&-\mathcal K\\
 -\Lambda&0&-\mathcal K&0\\
 0&\mathcal K&0&\Lambda\\
 \mathcal K&0&-\Lambda&0
 \end{pmatrix}
\end{align}
where $\mathcal K_{rs}=\sqrt{1-\lambda_r^2}\ \delta_{rs}$ and it's easy to show $ \mathcal K=\sqrt{I-\Lambda^2}$. Each component of $ \tilde\Gamma_{\rm tot}$ is a square matrix of size $N$. In other words, $ \tilde\Gamma_{\rm tot}$ is a square matrix of size $4N$. Defining
\begin{align}
 \tilde K=\begin{pmatrix}\mathcal K&0\\0&\mathcal K\end{pmatrix}
 =\sqrt{I+\tilde\Gamma^2},\qquad
  Q&=\begin{pmatrix}0&I_N\\I_N&0\end{pmatrix},
\end{align}
we can write
\begin{align}
 \tilde\Gamma_{\rm tot}
 =\begin{pmatrix}
 \tilde\Gamma&-\tilde KQ\\
 Q\tilde K&\tilde\Gamma
 \end{pmatrix}.
\end{align}
Here, $\tilde{K}$ and $Q$ commute, but for convenience, we have rewritten it as shown above. 

When the sequence of $c_i^\dagger$ is taken in ascending order in the definition of the auxiliary site basis, \eqref{eq:CPpair} holds if the entanglement-mode basis is defined in the same ascending order. However, a serious inconvenience arises in \eqref{eq:CPcomp}. With ascending auxiliary order, the mixed covariance components acquire the additional occupation-dependent factor shown below.
\begin{align}
 \tilde\Gamma_{\tilde x_r\tilde y'_s}
 &=\tilde\Gamma_{\tilde y_r\tilde x'_s}= -2\sqrt{p_r(1-p_r)}\prod_{q\neq r} (1-2p_q)\ \delta_{rs}\ \qquad ({\rm Ascending\ order}).
\end{align}
The resulting state is not generally Gaussian with respect to these fermionic operators. We therefore use descending auxiliary order for the Gaussian covariance-matrix calculation.
To eliminate this, it is preferable to choose the basis of the auxiliary system in descending order. Please note that in either case, there is no physical change. Specifically, the component of $\rho_{AA'} = {\rm Tr}_{BB'} \ket{{\rm CP}} \bra{{\rm CP}}$ has the same value in both cases: 
\begin{align}
(\bra{a}_A\otimes \bra{\alpha}'_{A'} )\rho_{AA'} (\ket{\tilde a}_A\otimes \ket{\tilde \alpha}') = \sum_{b,\beta} X_{ab,\alpha\beta} X^\ast_{\tilde a b,\tilde\alpha \beta},
\end{align}
where $X_{ab,\alpha\beta}\equiv \bra{a,b}\sqrt{\rho} \ket{\alpha,\beta}$. From the definition of entanglement-mode basis,
\begin{equation}
\ket{\vec{\tilde m}}\ket{\vec{\tilde m}}' = \prod_{r=1}^N (d_r^\dagger)^{\tilde{m}_r} \ket{\Omega_d}\prod_{r=N}^1 (d_r^{\prime \dagger})^{\tilde{m}_r} \ket{\Omega_d}' = \prod_{r=1}^N (d_r^\dagger d_r^{\prime \dagger})^{\tilde{m}_r} \ket{\Omega_d}\ket{\Omega_d}'.
\label{eq:CPpair2}
\end{equation}
Then, CP can be written as the product of operators decomposed into modes, acting on the vacuum state, as follows:
\begin{equation}
 \ket{\rm CP}_{00/11}
 =\frac{1}{\sqrt{\mathcal Z}} \prod_{r=1}^N (1+ e^{-\varepsilon_r/2} d_r^\dagger d_r^{\prime \dagger}) \ket{\Omega_d}\ket{\Omega_d}'
\end{equation}
In other words, for each entanglement mode, a linear combination of states where both the original system and the auxiliary system are in the vacuum (00) state or both are in the excited (11) state is realized. In this sense, we will refer to this canonical purification as the {\it 00/11 type CP}. For $\rho_{AB}^{(2)}$, replace $\varepsilon_r$ by $2\varepsilon_r$ throughout, including inside the mode occupations.

To express the covariance matrix of the canonical purification
in the site basis, we use the relations \eqref{eq:PsiandO1} and \eqref{eq:PsiandO2}
\begin{align}
 \tilde\Psi=O\Psi,\qquad
 \tilde\Psi'=O'\Psi',\qquad 
 \begin{pmatrix}\tilde\Psi\\\tilde\Psi'\end{pmatrix}
 =\begin{pmatrix}O&0\\0&O'\end{pmatrix}
 \begin{pmatrix}\Psi\\\Psi'\end{pmatrix}.
\end{align}
Using $O'=QOQ$ and $Q^2=I$, we have $QO'=OQ$ and $O^TQO'=Q$. Furthermore, the canonical form of $\tilde\Gamma$ implies $Q\tilde\Gamma Q=-\tilde\Gamma$. Since $\tilde K=\sqrt{I+\tilde\Gamma^2}$, we obtain
\begin{align}
O^T(-\tilde KQ)O'&=-\sqrt{I+\Gamma^2}\,Q,\\
O'^T(Q\tilde K)O&=Q\sqrt{I+\Gamma^2},\\
O'^T\tilde\Gamma O'&=-Q\Gamma Q.
\end{align}
Consequently,
\begin{align}
 \Gamma_{\rm tot} &=\begin{pmatrix}
 O^T&0\\
 0&O^{\prime T}
 \end{pmatrix}
 \begin{pmatrix}
 \tilde\Gamma&-\tilde KQ\\
 Q\tilde K&\tilde\Gamma
 \end{pmatrix}
 \begin{pmatrix}
 O&0\\
 0&O'
 \end{pmatrix} \notag \\
 &=\begin{pmatrix}
 \Gamma&-\sqrt{I+\Gamma^2}\,Q\\
 Q\sqrt{I+\Gamma^2}&-Q\Gamma Q
 \end{pmatrix}.
 \label{eq:CPGammacomplex}
\end{align}
The lower-right block reflects the conjugate auxiliary transformation. As a consistency check, let us consider the number-conserving case, where anomalous correlation vanishes $D=0$. In this case, the entanglement Hamiltonian of the auxiliary system is obtained by $h\mapsto h^T$. Since this implies $C = (I+e^{h^\ast})^{-1} \mapsto C^T =C^*$, \eqref{eq:GammaC} gives
\begin{align}
 -Q\Gamma(C)Q =\begin{pmatrix}
 2\Im C&-I+2\Re C\\
 I-2(\Re C)^T&2\Im C
 \end{pmatrix} =\Gamma(C^*).
\end{align}
where $\Gamma(C)$ denotes the covariance matrix constructed from the correlation matrix $C$ using \eqref{eq:GammaC} with $D_A=0$. For $\rho_{AB}^{(2)}$, use $C^{(2)}$ and $\Gamma^{(2)}$ in place of $C$ and $\Gamma$. 

\subsubsection*{Canonical purification: the 01/10 representation}
For a number-conserving Gaussian state, a number-conserving representation of its canonical purification can be obtained by applying a particle-hole transformation to the auxiliary system.
\begin{align}
 X\ket{\vec n}'=\ket{1-\vec n}',\qquad
 D_{\rm loc}=\prod_{i=1}^{N}(-1)^{(N-i)\hat n_i'},\qquad
 W_{\rm PH}=D_{\rm loc}X.
\end{align}
Here $\hat n_i'=c_i'{}^\dagger c_i'$, and $X$ flips every occupation bit.
The local phase factors compensate for the signs from the fixed fermionic
ordering. In particular,
\begin{equation}
 W_{\rm PH}c_i'W_{\rm PH}^\dagger=c_i'{}^\dagger,\ \qquad  W_{\rm PH}c_i^{\prime \dagger}W_{\rm PH}^\dagger=c_i'
 \label{eq:PHoperator}
\end{equation}
The corresponding ket-space identification, $\mathcal P_{\rm PH}=W_{\rm PH}\mathcal P$, is still antiunitary, whereas the induced vectorization remains linear. The purified state is
\begin{align}
 \ket{\rm CP}_{01/10}
 &={\rm vec}_{\mathcal P_{\rm PH}}(\sqrt\rho)
=\sum_{n,m}(\sqrt\rho)_{nm}\ket n\otimes D_{\rm loc}\ket{1-m}'.
 \label{eq:CPPH}
\end{align}
In the site basis, $W_{\rm PH}$ is a product of on-site unitaries. It therefore does not change entropies across
the site bipartitions of interest. 
In particular, it preserves the reflected entropies obtained from the $AA':BB'$ partition, provided the same fermionic subsystem and ordering convention is used in both calculations.

For completeness, \eqref{eq:PHoperator} follows from
\begin{align}
c_i'\ket{\vec n}'=(-1)^{\sum_{j > i}n_j}n_i\ket{n_1,\ldots,0,\ldots,n_N}'.
\end{align}
Acting with $X$ on both sides replaces the string $\sum_{j>i}n_j$ by $(N-i)-\sum_{j>i}n_j$, $Xc_i'X^\dagger \ket{\vec{n}}'=(-1)^{N-i}c_i'{}^\dagger \ket{\vec{n}}'$ holds for all states of the site basis. Since
$D_{\rm loc}c_i'{}^\dagger D_{\rm loc}^\dagger
=(-1)^{N-i}c_i'{}^\dagger$, the two signs cancel.

The original marginal is unchanged ${\rm Tr}_{\mathcal H'}\ket{\rm CP}_{01/10}\bra{\rm CP}_{01/10}=\rho$. The auxiliary marginal is instead $\rho_{\mathcal H'}^{\rm PH}\equiv {\rm Tr}_{\mathcal H}\ket{\rm CP}_{01/10}\bra{\rm CP}_{01/10} =W_{\rm PH}\rho_{\mathcal H'} W_{\rm PH}^\dagger$.
For a number-conserving Gaussian density matrix,~\eqref{eq:rhoandrhoprime} and~\eqref{eq:PHoperator} give
\begin{align}
 W_{\rm PH}(c'{}^\dagger h^Tc')W_{\rm PH}^\dagger
 =\sum_{ij}c_i'h^T_{ij}c_j'{}^\dagger ={\rm Tr}\,h-\sum_{ij}c_i'{}^\dagger h_{ij}c_j'.
\end{align}
The trace term is absorbed into the normalization. Thus the effective entanglement Hamiltonian of the auxiliary state is $-h$, and the auxiliary modes can now be chosen as 
\begin{align}
d=Uc,\qquad d'=Uc',
\label{eq:creopin01}
\end{align} 
with the \emph{same} $U$ as on the original system. Note that the entanglement energies of auxiliary system change sign, $\varepsilon_r\mapsto-\varepsilon_r$. With the definitions above, we can find
\begin{equation}
 \mathcal P_{\rm PH}\ket{\vec{\tilde m}}
 =(\det U)(-1)^{\sum_{r=1}^N(N-r)(1- \tilde m_r)} \ket{1-\vec{\tilde m}}'.
 \label{eq:PHchanges}
\end{equation}

Since this expression is quite complex, We will provide a concrete example. Consider the entanglement-mode basis $\ket{\tilde{m}} = \ket{\tilde{1}\tilde{0}\tilde{1}}$ for $N=3$. 
Mapping this with $\mathcal P$ yields $\mathcal P\ket{\vec{\tilde{m}}} = \ket{\vec{\tilde{m}}}'$; from \eqref{eq:Ptom0011}, this becomes 
$\mathcal{P} \ket{\tilde{1}\tilde{0}\tilde{1}}=\sum_{ij} U_{3i}U_{1j} c_i^{\prime \dagger}c_j^{\prime \dagger}\ket{\Omega}'$. Applying $W_{PH}$ to this, we obtain, from \eqref{eq:PHoperator},
\begin{align}
\mathcal{P}_{PH} \ket{\tilde{1}\tilde{0}\tilde{1}}=-\sum_{ij} U_{3i}U_{1j} c_i^{\prime }c_j^{\prime }\ket{111}'=-(\det U) d_2^{\prime \dagger}\ket{\Omega}' = -(\det U)\ket{\tilde{0}\tilde{1}\tilde{0}}',
\end{align}
where we used the creation operator in 01/10 type $d^{\prime \dagger} = U^\ast c^{\prime \dagger}$ from \eqref{eq:creopin01} and the formula between inverse of $U$ and cofactors $(\det U) U_{ji}^{-1}=(-1)^{i+j}\Delta_{ij}$. In other words, $\mathcal P_{PH}$ simply induces a particle-hole transformation with respect to the entanglement-mode basis, except for an appropriate sign and a factor of $\det U$. 
\eqref{eq:PHchanges} is the general form of this.

With the fermionic ordering phases understood in the mode-pair notation,
the number-conserving Gaussian representation is
\begin{equation}
 \ket{\rm CP}_{01/10}
 =\frac{\det U}{\sqrt{\mathcal Z}} \prod_{r=1}^N (d_r^{\prime \dagger} + e^{-\varepsilon_r/2} d_r^\dagger)\ket{\Omega}\ket{\Omega}'.
 \label{eq:CP0110modes}
\end{equation}
Since $\det U$ is simply an overall factor here, we can disregard it in our analysis. In this case, for each entanglement mode, either the original system or the auxiliary system is excited. In this sense, we will refer to this canonical purification as the {\it 01/10 type CP}. 

Furthermore, since $d_r^\dagger,d_r^{\prime \dagger}$ is a linear combination of $c_i^\dagger,c_i^{\prime \dagger}$, this state is a superposition of states with the same number of occupied sites.
\eqref{eq:CP0110modes} is a product of $N$ mutually orthogonal one-particle creation operators acting on the vacuum. It is therefore a Slater determinant, and its entanglement entropies can be computed using the normal correlation matrix. This is the greatest benefit of this formulation. 

If we consider the entire system as a whole, the collective annihilation operator is $\Phi = (d_1,\cdots, d_N,d_1',\cdots, d_N')$. Therefore, the total correlation matrix can be expressed as $\tilde{C}^{\rm tot}_{ab} = \langle \Phi_a^\dagger \Phi_b \rangle$, where $\Phi_a$ is $a$-th component of $\Phi$. The tilde indicates that the components are expressed in entanglement mode. The mode correlators are
\begin{align}
 \langle d_r^\dagger d_s\rangle&=p_r\delta_{rs},\ \quad \langle d_r'{}^\dagger d_s'\rangle=(1-p_r)\delta_{rs},\ \quad
 \langle d_r^\dagger d_s'\rangle = \langle d_r'{}^\dagger d_s\rangle
 =\sqrt{p_r(1-p_r)}\,\delta_{rs}.
\end{align}
Thus in the entanglement-mode basis, correlation matrix $C^{\rm tot}$ is
\begin{align}
\tilde{C}^{\rm tot}
 =\begin{pmatrix}
 \tilde C&\sqrt{\tilde C(I-\tilde C)}\\
 \sqrt{\tilde C(I-\tilde C)}&I-\tilde C
 \end{pmatrix},\qquad \tilde C={\rm diag}(p_r).
\end{align}
Transforming both copies back to the site basis using $d=Uc$ and $d'=Uc'$, we obtain
\begin{equation}
C^{\rm tot} =\begin{pmatrix}
 C&\sqrt{C(I-C)}\\
 \sqrt{C(I-C)}&I-C
 \end{pmatrix}.
 \label{eq:CPcorrelation}
\end{equation}
The lower-right block is also consistent with $C=(I+e^{h^*})^{-1} \longmapsto (I+e^{-h^*})^{-1}=I-C$.

\begin{figure}[htbp]
 \centering
    \begin{minipage}[h]{0.45\hsize}
        \centering
        \includegraphics[width=1\columnwidth]{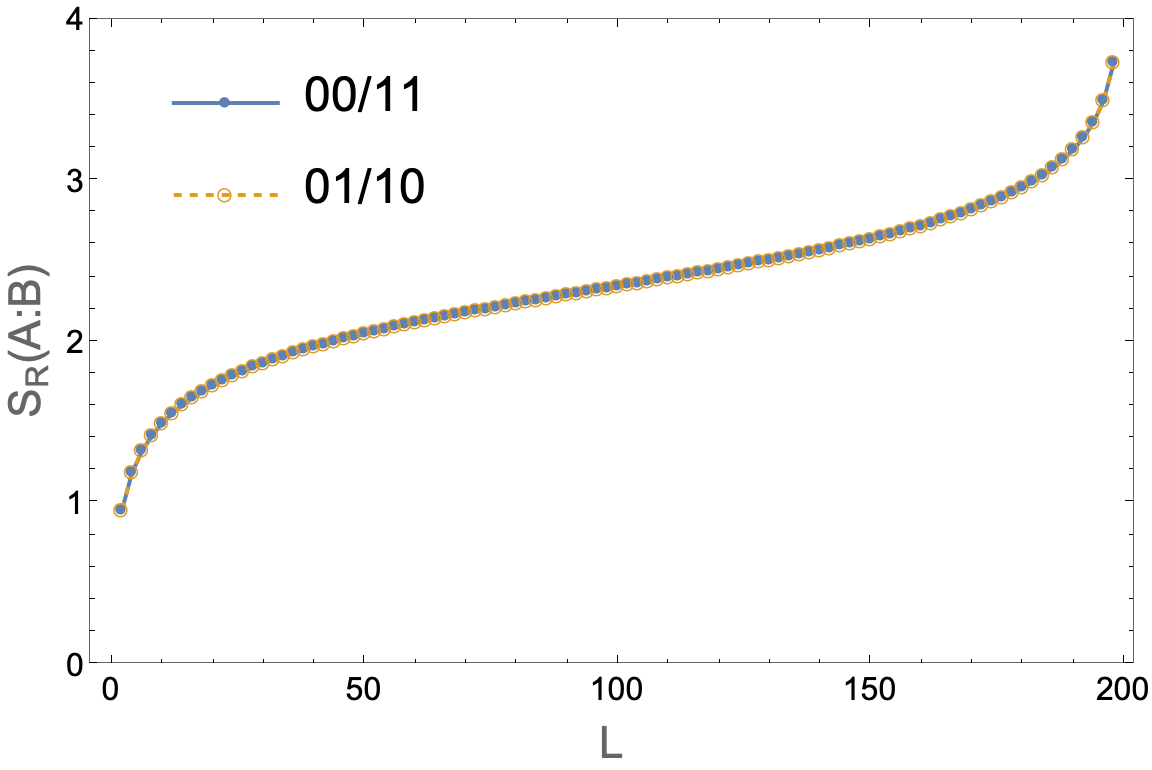}
    \end{minipage}
    \hspace{5mm}
    \begin{minipage}[h]{0.45\hsize}
        \centering
        \includegraphics[width=1\columnwidth]{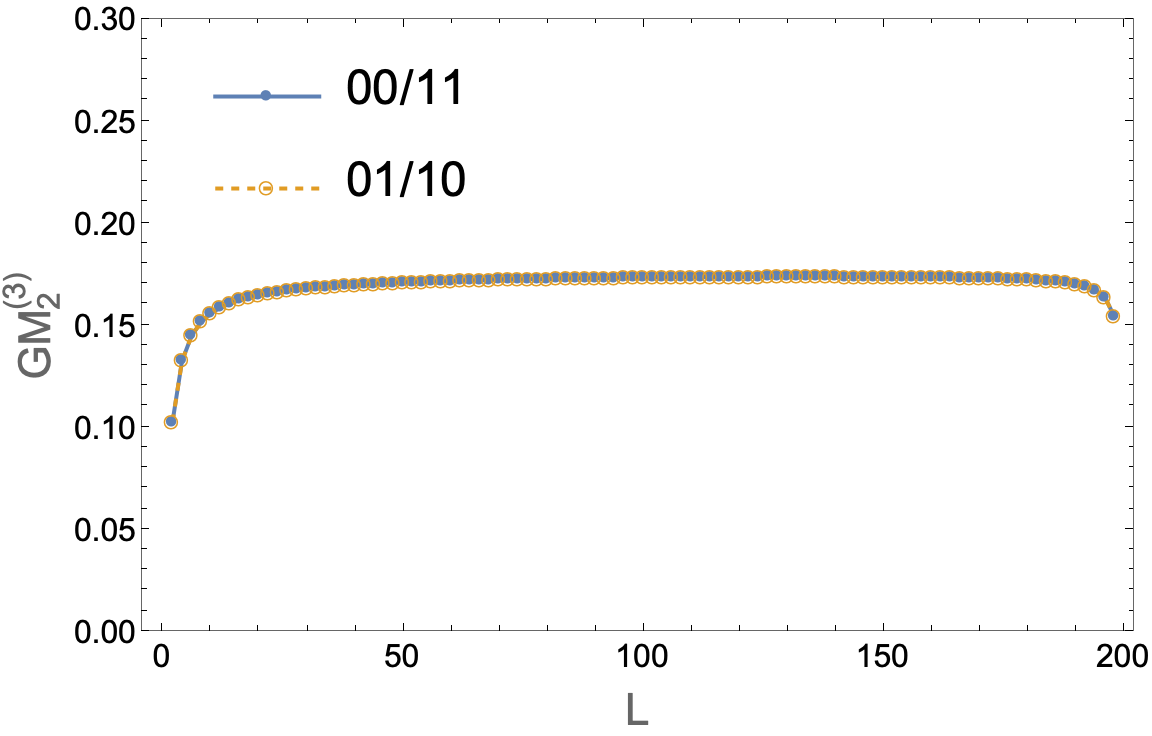}
    \end{minipage}
 \caption{Subsystem-size dependence of $S_R(A:B)$ and $\text{GM}_2^{(3)}$ for the periodic one-dimensional hopping model, comparing the $01/10$ and $00/11$ purification representations. The parameters are $J=0.50$ and $N=400$. 
 The chain is partitioned into consecutive regions $A$, $B$, and $C$, with $|A|=|B|=L$ and $C$ containing the remaining sites. 
 The state is the Slater determinant obtained by filling all negative-energy levels. The maximum absolute differences are $6.3\times10^{-8}$ for $S_R(A:B)$ and $2.0\times10^{-7}$ for $\mathrm{GM}_2^{(3)}$.}
 \label{fig:check1}
\end{figure}

\begin{quote}
\emph{Summary so far}: the $00/11$ form uses the antiunitary copy map $\mathcal P$ and a covariance matrix, whereas the $01/10$ form uses $\mathcal P_{\rm PH}=W_{\rm PH}\mathcal P$ and the ordinary correlation matrix. 
The two are related by the specified auxiliary particle--hole unitary, with the fermionic ordering conventions kept consistent. 
The latter representation is often computationally simpler.
The comparison of $S_R(A:B)$ and $\text{GM}_2^{(3)}$ in Figure~\ref{fig:check1} provides a numerical check of their equivalence in the setup considered here.
\end{quote}

\subsection{The correlator method for TFD states}
\subsubsection*{TFD states as canonical purification}
From here on, we will construct the TFD state and prepare to calculate $S_R^{(2,2)}$ and, by extension, $\text{GM}_2^{(3)}$. 
As we will see below, the TFD state can be understood as a CP transformation from the left system (the original system) to the right system (the auxiliary system). 
First, we denote the left system with the subscript $L$, as shown below. For now, this can be diagonalized into an energy eigenstate. Using \eqref{eq:1dhopH}, \eqref{eq:1dhoppsi}, and \eqref{eq:1dhopdiag}, we write
\begin{equation}
 \mathbf H_L=c_{L}^\dagger H_L c_L,\qquad
 S^\dagger H_L S =\operatorname{diag}(E_1,\ldots,E_N).
 \label{eq:tfd-Hamiltonian}
\end{equation}
where $H_L$ is the $N\times N$ single-particle Hamiltonian matrix acting on the left system, identical to $H$ defined in \eqref{eq:1dhopH}, while $\mathbf H_L$ denotes the corresponding many-body Hamiltonian. Here, $S$ is a unitary matrix, and $E_m$ denotes the energy eigenvalue corresponding to the momentum $k=2\pi m/N$. 
Defining $F_{L,k}=\sum_i S^\dagger_{ki} c_{L,i}$, $F_{L,k}, F_{L,k}^\dagger$ is energy annihilation/creation operators. The energy eigenstate is defined by
\begin{align}
\ket{\vec \nu}_L =\prod_k (F_{L,k}^\dagger)^{\nu_k}\ket{\Omega}_L.
\end{align}
The thermal state is
\begin{equation}
 \rho_\beta=\frac{e^{-\beta \mathbf H_L}}{Z_\beta},\ \qquad Z_\beta = \prod_k (1+e^{-\beta E_k}),\ \qquad
 f_k=\frac{1}{e^{\beta E_k}+1}.
\end{equation}
We use the antiunitary identification $\mathcal P$ introduced in the preceding section, defined in the site occupation basis as
\begin{equation}
 \mathcal P:\mathcal H_L\longrightarrow\mathcal H_R,
 \qquad
 \mathcal P\left(\sum_{\vec n}a_{\vec n}\ket{\vec n}_L\right)
 =\sum_{\vec n}a_{\vec n}^*\ket{\vec n}_R.
 \label{eq:tfd-P}
\end{equation}
where the right system is the conjugate copy of the left system.
The induced vectorization map is linear:
 $\operatorname{vec}_{\mathcal P}(\ket u\bra v)
 =\ket u\otimes\mathcal P\ket v$. Thus the TFD state at $t=0$ is
\begin{equation}
 \ket{\mathrm{TFD}(0)}_{00/11}
 =\operatorname{vec}_{\mathcal P}(\sqrt{\rho_\beta})
 =\sum_{\vec \nu}
 \left[
 \prod_k
 (1-f_k)^{(1-\nu_k)/2}f_k^{\nu_k/2}
 \right]
 \ket{\vec \nu}_L\otimes\mathcal P\ket{\vec \nu}_L,
 \label{eq:tfd-spectral}
\end{equation}
From the discussion in the previous section, we saw that when the site basis is mapped by the antiunitary operator $\mathcal P$, the entanglement Hamiltonian $h$ in the quadratic form $c^\dagger h c$—which appears in the exponential part of the reduced density matrix expressed in terms of the site basis—becomes the transpose $h^T$ in the auxiliary system. Furthermore, recall that as a result, the operator $d_r$, defined in the original system as $d_r = \sum_i U_{ri}c_i$, is defined in the auxiliary system as $d_r' = \sum_i U_{ri}^\ast c_i'$, where $U$ is replaced by $U^\ast$. And preparing such a proper creation operator in entanglement-mode basis, $\mathcal{P} \ket{\vec{\tilde m}} = \ket{\vec{\tilde m}}'$ holds.

In this TFD, we transform the energy basis using $\mathcal P$, and similarly, the $H_L$ in the quadratic form $-\beta c^\dagger H_L c$ which appears in the exponent of the reduced density matrix $\rho_{\beta}$ written in the site basis is also transposed in the right(auxiliary) system and $F_R=S^T c_R$ works as energy basis of auxiliary system.
Under this definition, $\mathcal{P} \ket{\vec \nu}_L = \ket{\vec \nu}_R$ holds. In mode-pair notation, the state takes the familiar form
\begin{equation}
 \ket{\mathrm{TFD}(0)}_{00/11}=
 \prod_k \left( \sqrt{1-f_k} +\sqrt{f_k} F_{L,k}^\dagger F_{R,k}^\dagger \right)\ket{\Omega}_L\ket{\Omega}_R.
 \label{eq:tfd-0011}
\end{equation}
As in the previous section, the order of the indices of the creation operator $F_{R,k}^\dagger$, which defines the state ket of the system on the right, is taken in descending order from left to right.

Viewed in this way, the preparation of the TFD state can also be understood as a pure 00/11-type CP.
Therefore, as discussed in the previous subsection, by considering an appropriate site-local transformation $W_{PH}$ while preserving the physics, we can transition to a 01/10-type CP. In other words, the following states are also equivalent.
\begin{equation}
 \ket{\mathrm{TFD}(0)}_{01/10}
 = \prod_k \left( \sqrt{1-f_k}F_{R,k}^\dagger +\sqrt{f_k}F_{L,k}^\dagger \right)\ket{\Omega}_L\ket{\Omega}_R.
 \label{eq:tfd-0110}
\end{equation}
Since the relationship between $d_r$ and $c_i$ in the auxiliary system after applying $W_{PH}$ was the same as that in the original system, the relationship between $F_k$ and $c_i$ is also preserved in the auxiliary system. 
In other words, $F_k$ is defined as $F_R=S^\dagger c_R$ here.

We refer to \eqref{eq:tfd-0011} and \eqref{eq:tfd-0110} as the $00/11$-type and $01/10$-type of the TFD state, respectively.
They give the same entanglement quantities for the spatial partitions considered here. 
However, since the 00/11-type corresponds to a standard TFD, we will proceed with the discussion based on this.

\subsubsection*{Time evolution}
We evolve the TFD state with
\begin{equation}
 \mathbf H_{\rm tot}= \mathbf H_L+\mathbf H_R
 =\sum_k E_k \left( F_{L,k}^\dagger F_{L,k} +F_{R,k}^{\dagger}F_{R,k} \right).
\end{equation}
Performing $U(t) = e^{-i t \mathbf H_{\rm tot}}$ to TFD state,
\begin{equation}
 \ket{{\rm TFD}(t)}_{00/11} =
 \prod_k \left( \sqrt{1-f_k} +e^{-2i E_k t}\sqrt{f_k} F_{L,k}^\dagger F_{R,k}^\dagger \right)\ket{\Omega}_L\ket{\Omega}_R.
  \label{eq:tfd-time}
\end{equation}
On the other hand, even if we apply the same time evolution $U(t)$ to the 01/10-type $\ket{{\rm TFD}}_{01/10}$ which is equivalent to the 00/11-type TFD at $t=0$, then \eqref{eq:tfd-time} does not appear, and it is immediately clear that $\ket{{\rm TFD}(0)}_{01/10}$ is invariant under time evolution (both terms in each mode pair acquire the same phase, and the state changes only by an overall phase.). 
Therefore, to construct the 01/10 type so that it is consistent with the time evolution of original TFD state, we must consider a 01/10 type state that is equivalent not simply to $U(t)\ket{{\rm TFD}(0)}_{01/10}$, but to $\ket{{\rm TFD}(t)}_{00/11}$ itself, as follows:
\begin{equation}
 \ket{\mathrm{TFD}(t)}_{01/10} =
 \prod_k \left( \sqrt{1-f_k} F_{R,k}^\dagger  +e^{-2i E_k t}\sqrt{f_k} F_{L,k}^\dagger \right)\ket{\Omega}_L\ket{\Omega}_R \neq U(t)\ket{{\rm TFD}(0)}_{01/10}.
 \label{eq:tfd-time01}
\end{equation}

\subsubsection*{Correlation matrix in the $01/10$ representation.}
The state in \eqref{eq:tfd-time01} is a Slater determinant, so its entanglement entropies are determined by the normal correlation matrix.
It is therefore sufficient to construct the normal correlation matrix for $(c_{L,1},\ldots,c_{L,N},c_{R,1},\ldots,c_{R,N})$.
However, since the TFD state is described in the energy basis, it is best to perform the calculations using this as a reference. The nonzero mode correlators are
\begin{align}
 \langle F_{L,k}^\dagger F_{L,k'}\rangle &=f_k\delta_{kk'}, & \langle F_{R,k}^\dagger F_{R,k'}\rangle &=(1-f_k)\delta_{kk'}, \notag\\
 \langle F_{L,k}^\dagger F_{R,k'}\rangle &=e^{2iE_k t}\sqrt{f_k(1-f_k)}\,\delta_{kk'}, & \langle F_{R,k}^\dagger F_{L,k'}\rangle &=e^{-2iE_kt}\sqrt{f_k(1-f_k)}\,\delta_{kk'}.
\end{align}
Here, all negative signs that appear during the calculation cancel each other out. From $F_L = S^\dagger c_L$ in $01/10$-type representation, the left correlation matrix is
\begin{equation}
 C_{ij} =\langle c_{L,i}^\dagger c_{L,j}\rangle = \sum_{k,k'} S_{ik}^\ast \langle F_{L,k}^\dagger F_{L,k'}\rangle S_{jk'} =\sum_k S_{ik}^\ast f_k S_{jk},
 \quad C=S^\ast \operatorname{diag}(f_1,\ldots,f_N)S^T.
 \label{eq:tfd-thermal-C}
\end{equation}
We can compute the other blocks; $\langle c_{R,i}^\dagger c_{R,j}\rangle =\delta_{ij}-C_{ij}$, $\langle c_{L,i}^\dagger c_{R,j}\rangle =\left[ e^{2iH_L^\ast t}\sqrt{C(I_N-C)} \right]_{ij}$.
Hence the full correlation matrix whose size is $2N$, is
\begin{equation}
C(t) = \begin{pmatrix}
 C & B(t)\\
 B(t)^\dagger & I_N-C
 \end{pmatrix},
 \qquad
 B(t)=e^{2iH_L^\ast t}\sqrt{C(I_N-C)}.
 \label{eq:tfd-0110-site-C}
\end{equation}

\subsubsection*{Covariance matrix in the $00/11$ representation.}
Since the $00/11$-type TFD state does not have a definite total particle number, we use the covariance-matrix formalism. So we use Majorana operators,
\begin{equation}
x_i^\alpha=c_{\alpha,i}+c_{\alpha,i}^\dagger,\qquad
y_i^\alpha=-i(c_{\alpha,i}-c_{\alpha,i}^\dagger),\qquad  \alpha=L,R.
\end{equation}
We order the $4N$ Majorana operators as
\begin{equation}
 \Psi= \left(
 x_1^L,\ldots,x_N^L, x_1^R,\ldots,x_N^R,
 y_1^L,\ldots,y_N^L, y_1^R,\ldots,y_N^R
 \right)^T.
\end{equation}
They satisfy $\{\Psi_a,\Psi_b\}=2\delta_{ab}$. 
The covariance matrix is defined with the same sign convention as in the preceding section:  $\Gamma=i\left(\langle\Psi\Psi^T\rangle-I_{4N}\right)$. 

As a strategy, we first evaluate the correlator in the energy basis and then convert it back to the site basis to construct the matrices $\mathcal C$ (correlator within the same system) and $\mathcal D$ (correlator between left and right) shown below. We then use these to evaluate the covariance matrix. First, let us evaluate correlator in energy basis,
\begin{align}
 &\langle F_{L,k}^\dagger F_{L,k'}\rangle =f_k \delta_{kk'}, \qquad  \langle F_{R,k}^\dagger F_{R,k'}\rangle =f_k\delta_{kk'}, \notag\\
 &\langle F_{L,k}F_{R,k'}\rangle =-e^{-2iE_kt}\sqrt{f_k(1-f_k)}\,\delta_{kk'}.
\end{align}
The minus sign in $\langle F_{L,k}F_{R,k'}\rangle$ follows from fermionic anticommutation. The mixed normal correlators vanish: $\langle F_{L,k}^\dagger F_{R,k'}\rangle=0$. Define the site-basis left (original) normal correlation matrix and anomalous correlation matrix by
\begin{equation}
C_{ij}=\langle c_{L,i}^\dagger c_{L,j}\rangle,\qquad D_{ij}(t)=\langle c_{L,i}c_{R,j}\rangle.
\end{equation}
Using $c_L=SF_L,\ c_R=S^*F_R$ in 00/11-type TFD state and choosing plane-wave basis \eqref{eq:1dhoppsi} gives
\begin{align}
 C_{ij} =\frac{1}{N}\sum_k f_k e^{-ik(i-j)},
\ \qquad D_{ij}(t) =-\frac{1}{N}\sum_k e^{-2iE_kt}\sqrt{f_k(1-f_k)}\,e^{ik(i-j)}.
 \label{eq:tfd-Fourier-CF}
\end{align}
And it's easy to show the left and right correlation matrices are $C$ and $C^*$, respectively. For the periodic real hopping chain, $E_k=-2J\cos k$ and $f_k=f(E_k)$ are even in $k$.
So $C$ is real in this case then the normal correlation matrices on the two sides coincide.

By using this, we can evaluate the components of covariance matrix directly. For example,
\begin{align}
 \langle x_i^Lx_j^L\rangle &=\delta_{ij}+2i(\operatorname{Im}C)_{ij},\qquad
 &\langle x_i^Ly_j^L\rangle &=i\delta_{ij}-2i(\operatorname{Re}C)_{ij},
 \\
 \langle x_i^Lx_j^R\rangle & =2i(\operatorname{Im}D)_{ij},\qquad 
 &\langle x_i^Ly_j^R\rangle &= - \langle y_j^R x_i^L\rangle =-2i (\Re D)_{ij}
\end{align}
Since the remaining components can be evaluated in the same way, $\langle \Psi \Psi^T \rangle$ is ultimately
\begin{align}
\langle \Psi \Psi^T \rangle =
 \begin{pmatrix}
 I_N + 2i \Im C & 2i \Im D & i I_N-2i \Re C & -2i \Re D\\
 -2i \Im D^T & I_N - 2i \Im C & 2i \Re D^T & iI_N-2i\Re C\\
 -iI_N + 2i \Re C^T & -2i \Re D & I_N+2i \Im C & -2i \Im D\\
 2i \Re D^T & -iI_N + 2i \Re C^T & 2i \Im D^T & I_N-2i\Im C
 \end{pmatrix}.
\end{align}
From $\Gamma = i (\langle \Psi \Psi^T \rangle-I_{4N})$, then
\begin{align}
\Gamma =
 \begin{pmatrix}
  -2 \Im(\mathcal C + \mathcal D) & -I_{2N} +2 \Re (\mathcal C + \mathcal D)\\
  I_{2N} -2 \Re (\mathcal C^T - \mathcal D) & -2 \Im(\mathcal C - \mathcal D)
 \end{pmatrix}.
   \label{eq:tfd-Gamma-from-CF}
\end{align}
where $\mathcal C$ and $\mathcal D$ are $2N\times2N$ matrices defined by
\begin{equation}
 \mathcal C =
 \begin{pmatrix}
 C&0\\
 0&C^*
 \end{pmatrix},
 \qquad
 \mathcal D =
 \begin{pmatrix}
 0&D\\
 -D^T&0
 \end{pmatrix}.
 \label{eq:tfd-normal-anomalous-blocks}
\end{equation}

\begin{figure}[htbp]
 \centering
 \begin{minipage}{0.46\linewidth}
  \centering
  \includegraphics[width=\linewidth]{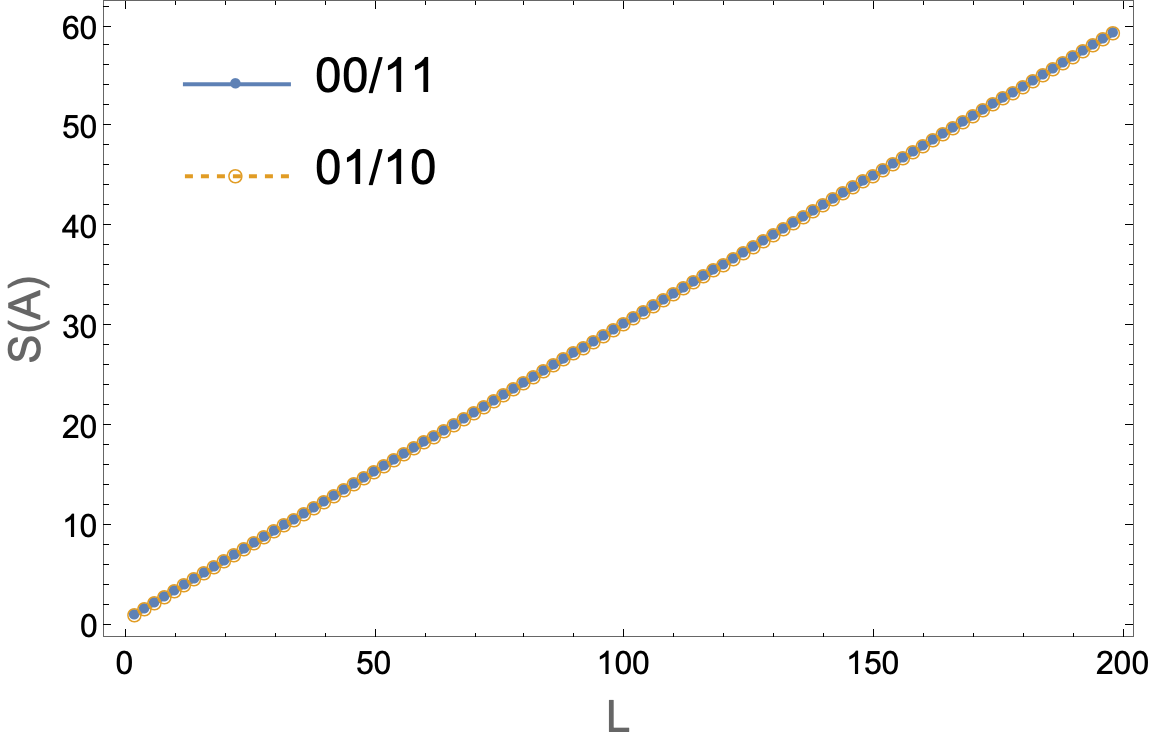}
 \end{minipage}
 \hfill
 \begin{minipage}{0.46\linewidth}
  \centering
  \includegraphics[width=\linewidth]{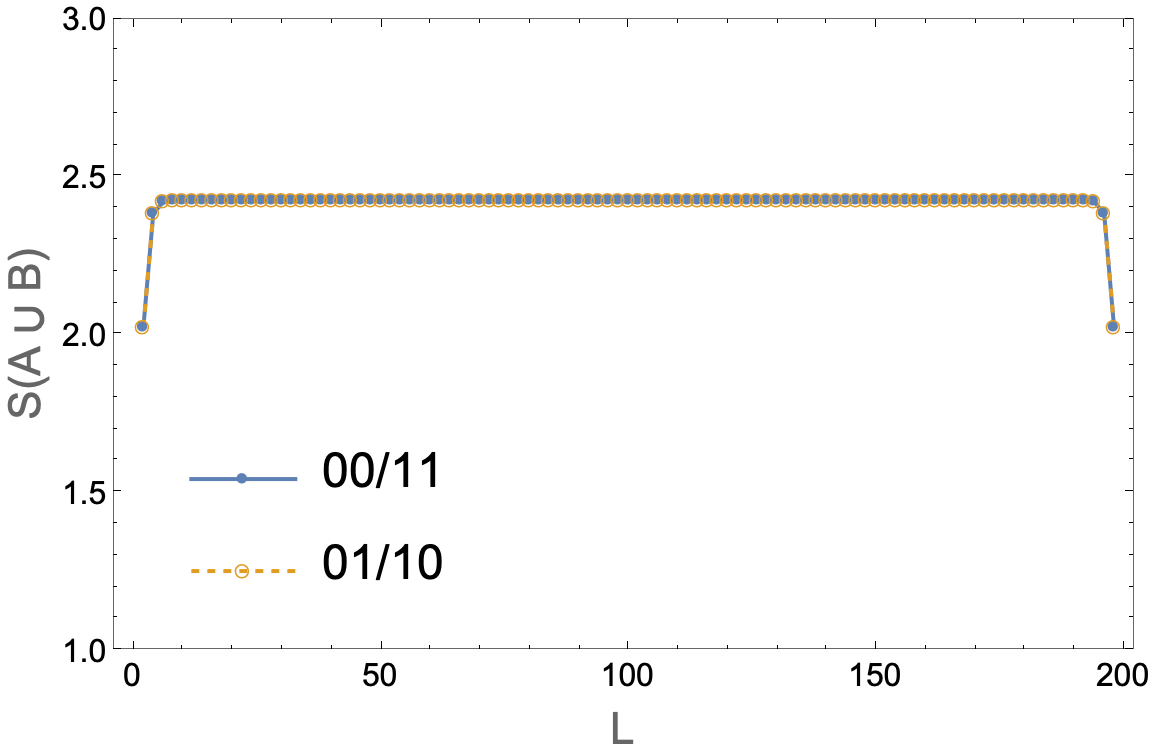}
 \end{minipage}
 \caption{
 Subsystem-size dependence of the entropies of $A$ and $A\cup B$
 in the periodic one-dimensional hopping model, comparing the
 $01/10$ and $00/11$ representations of the TFD state.
The parameters are $J=0.50$, $N=200$ sites on
each copy, and $\beta/N=1/50$.
 We take $A=[1,L]_L$, $B=[1,L]_R$, and $C$ to be the complement.
 The evolution time is $t=\sqrt{2}$, so that the comparison includes
 complex time-dependent correlations.
The maximum absolute differences are $9.24 \times 10^{-14}$ for $S(A)$ and $5.22 \times 10^{-13}$ for $S(A\cup B)$.}
 \label{fig:check2}
\end{figure}

Once the covariance matrix $\Gamma$ is constructed,
the von Neumann entropy of a subsystem can be
evaluated from the eigenvalues of its restricted
covariance matrix, as discussed above.
Figure~\ref{fig:check2} compares $S(A)$ and
$S(A\cup B)$ calculated using the $00/11$
and $01/10$ representations.

\subsubsection*{Canonical purification of reduced TFD states}
Now, to calculate the $\text{GM}_2^{(3)}(A:B:C)$ of a TFD state, we need to consider the canonical purification.
We apply the canonical purification formulas derived in the previous subsection to the reduced density matrix of the TFD state. 

We consider two combinations of TFD and CP representations. The $01/10$-type TFD is itself a Slater determinant. Consequently, its reduced density matrix is a number-conserving Gaussian state, and its $01/10$-type CP is also a Slater determinant, as shown in the previous subsection. Thus, the calculation can be performed entirely using normal correlation matrices.

On the other hand, the $00/11$-type TFD is a Gaussian state, as its BCS-like form is generated by fermion-pair creation operators. 
Its reduced density matrix remains Gaussian, and the corresponding $00/11$-type CP is also Gaussian, as established in the previous subsection. 
Since anomalous correlations are generally present, we use the covariance-matrix formalism. We compare these two approaches below.

\paragraph{\it The 01/10-type TFD $+$ the 01/10 CP.}
Let $C_{AB}$ denote the restriction of $C(t)$ \eqref{eq:tfd-0110-site-C} to site in $AB$. For the 01/10 CP, all we need to do is just replace $C$ with $C_{AB}$ in \eqref{eq:CPcorrelation}. Then, total correlation matrix 
\begin{equation}
C_{\rm tot} =
 \begin{pmatrix}
 C_{AB}&\sqrt{C_{AB}(I_{N_{AB}}-C_{AB})}\\
 \sqrt{C_{AB}(I_{N_{AB}}-C_{AB})}&I_{N_{AB}}-C_{AB}
 \end{pmatrix}.
 \label{eq:tfd-CP-C}
\end{equation}
To compute $S_R^{(2,2)}(A:B)$, we instead construct the canonical purification of $\rho_{AB}^{(2)}$ by replacing $C_{AB}$ with $C_{AB}^{(2)}=C_{AB}^2[C_{AB}^2+(I_{N_{AB}}-C_{AB})^2]^{-1}$ in the above expression. The resulting correlation matrix is then restricted to $AA'$ to evaluate the second R\'enyi entropy.

\paragraph{\it The 00/11-type TFD $+$ the 00/11 CP.} 
For the $00/11$-type TFD, the anomalous correlation matrix $D(t)$ is nonzero and generally complex. Therefore, we use the general covariance-matrix formula for CP derived in \eqref{eq:CPGammacomplex}. Restricting the covariance matrix $\Gamma$ in \eqref{eq:tfd-Gamma-from-CF} to the subsystem $AB$ and substituting the resulting $\Gamma_{AB}$ into \eqref{eq:CPGammacomplex}, we obtain
\begin{equation}
 \Gamma_{\rm tot} =
 \begin{pmatrix}
 \Gamma_{AB} &-\sqrt{I_{2N_{AB}}+\Gamma_{AB}^2}\,Q_{AB}\\
 Q_{AB}\sqrt{I_{2N_{AB}}+\Gamma_{AB}^2}&-Q_{AB}\Gamma_{AB}Q_{AB}
 \end{pmatrix},
 \qquad Q_{AB}=
 \begin{pmatrix}
 0&I_{N_{AB}}\\
 I_{N_{AB}}&0
 \end{pmatrix}.
 \label{eq:tfd-CP-Gamma}
\end{equation}
To compute $S_R^{(2,2)}(A:B)$, we replace $\Gamma_{AB}$ with $\Gamma_{AB}^{(2)}=2\Gamma_{AB}(I_{2N_{AB}}-\Gamma_{AB}^2)^{-1}$ in \eqref{eq:tfd-CP-Gamma}. We denote the resulting covariance matrix by $\Gamma_{\rm tot}^{(2)}$. Restricting this matrix to $AA'$, we obtain
\begin{equation}
S_R^{(2,2)}(A:B) =-\frac{1}{2}\log\det\left[ \frac{I_{4N_A}-(\Gamma_{\rm tot}^{(2)}|_{AA'})^2}{2} \right].
\label{eq:tfd-SR-Gamma}
\end{equation}

\begin{figure}[htbp]
\centering
\begin{minipage}{0.48\linewidth}
 \centering
\includegraphics[width=\linewidth]{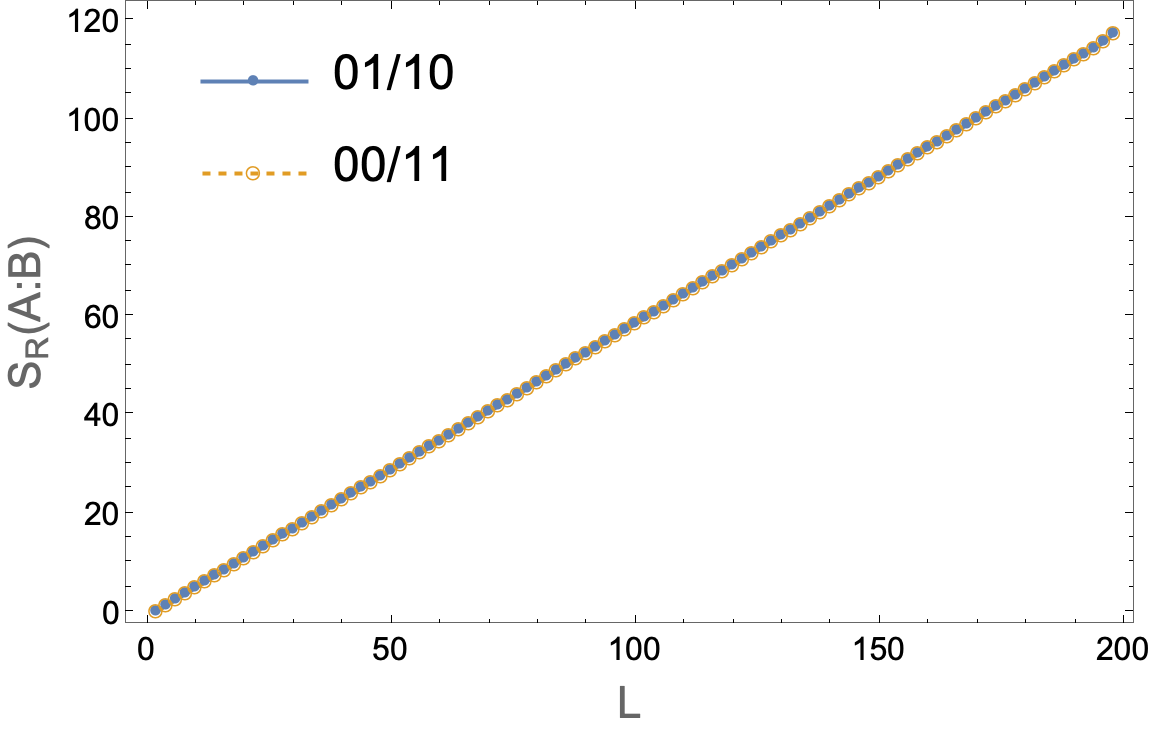}
\end{minipage}
\hfill
\begin{minipage}{0.48\linewidth}
 \centering
\includegraphics[width=\linewidth]{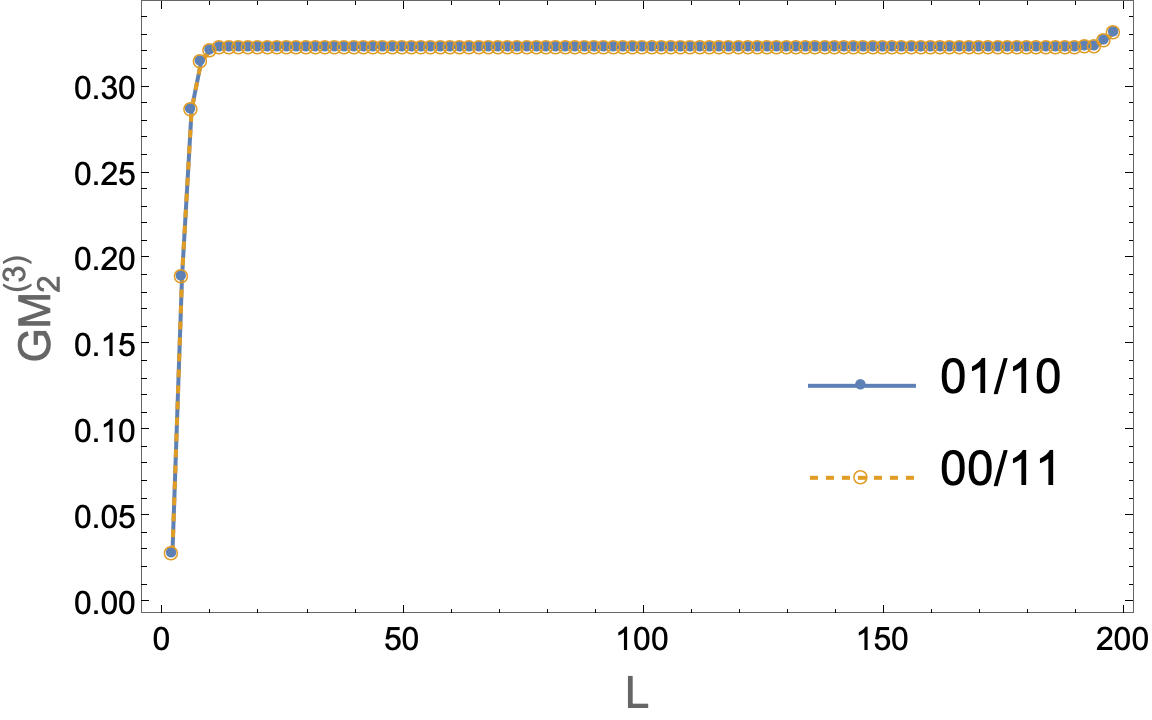}
\end{minipage}
 \caption{
 Subsystem-size dependence of the reflected entropy and $\mathrm{GM}_2^{(3)}$ in the periodic one-dimensional hopping model. We compare the $01/10$ TFD with the $01/10$ purification against the $00/11$ TFD with the $00/11$ purification.
 The parameters and subsystem choices are the same as in Figure~\ref{fig:check2}, with $J=0.50$, $N=200$, and $t=\sqrt{2}$. 
 The maximum absolute differences are $1.36 \times 10^{-6}$ for $S_R(A:B)$ and $6.63 \times 10^{-7}$ for $\text{GM}_2^{(3)}$.}
 \label{fig:check3}
\end{figure}

\begin{figure}[htbp]
 \centering
 \begin{minipage}{0.48\linewidth}
  \centering
  \includegraphics[width=\linewidth]{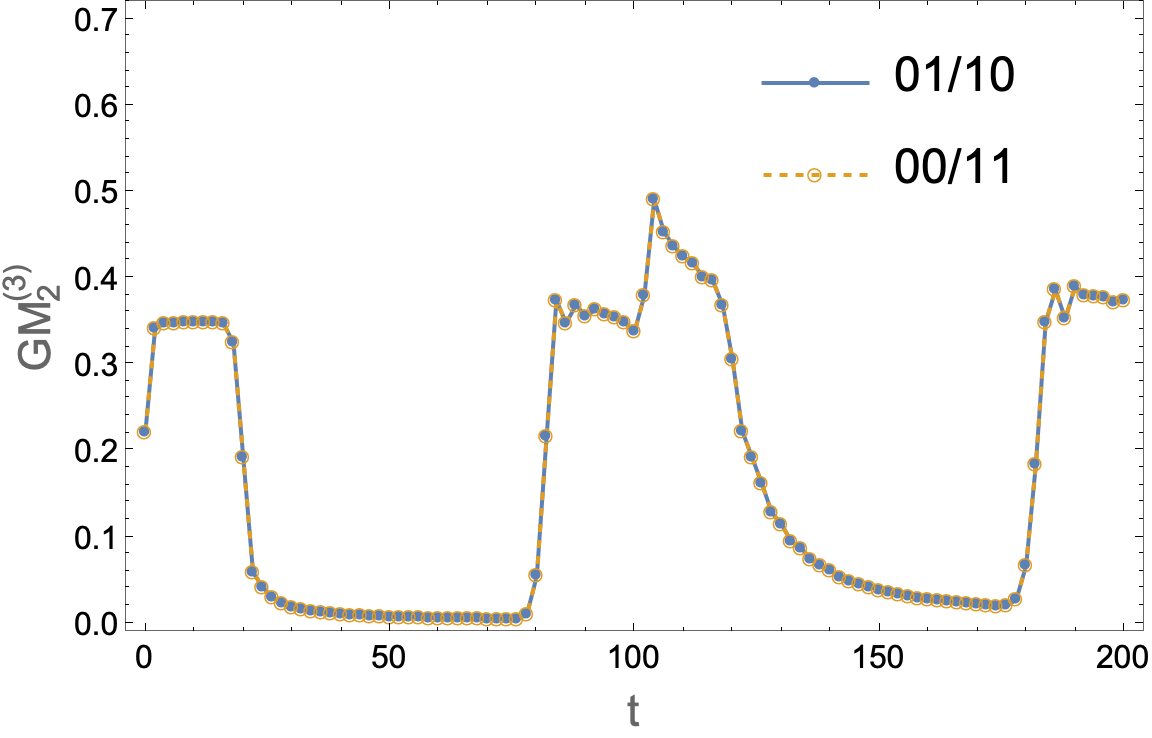}
 \end{minipage}
 \hfill
 \begin{minipage}{0.48\linewidth}
  \centering
 \includegraphics[width=\linewidth]{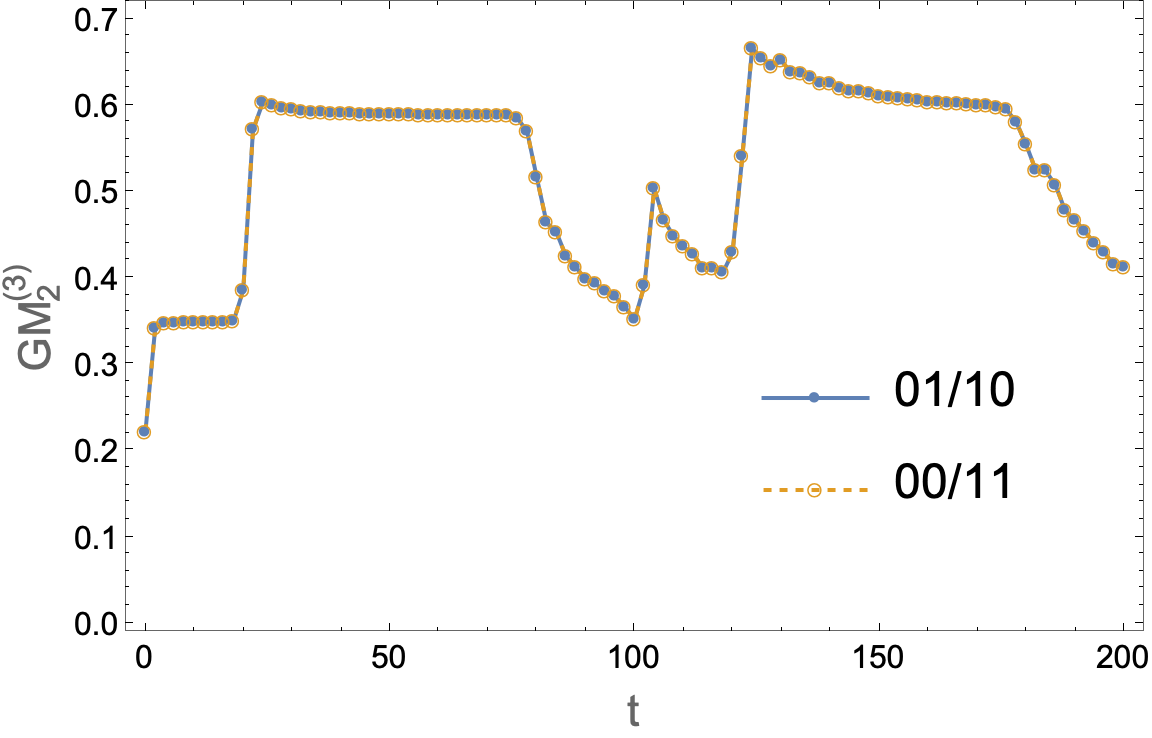}
 \end{minipage}
 \caption{
 Time evolution of $\mathrm{GM}_2^{(3)}$ for $L=40$ and $L=160$, comparing the two TFD and purification representations. The remaining parameters are the same as in Figure~\ref{fig:check2}.
The maximum absolute differences are $2.60 \times 10^{-7}$ for $L=40$ case and $4.48 \times 10^{-7}$ for $L=160$ case.}
 \label{fig:check4}
\end{figure}

 \begin{quote}
\emph{Summary so far}: We have constructed the $00/11$ and $01/10$ representations of the TFD state, which are related by a particle-hole transformation on the right system. The $01/10$-type TFD is a Slater determinant, and its combination with the $01/10$-type CP allows us to compute entanglement entropies using only normal correlation matrices. In contrast, the $00/11$-type TFD is a Gaussian state with anomalous correlations, and its combination with the $00/11$-type CP is treated using covariance matrices.

Figure~\ref{fig:check2} compares the subsystem entropies obtained from the two TFD representations. Figures~\ref{fig:check3} and \ref{fig:check4} further confirm the agreement of $S_R$ and $\mathrm{GM}_2^{(3)}$ as functions of subsystem size and time. These numerical results demonstrate the equivalence of the two formulations, while the $01/10$ representation offers a computationally simpler way.
\end{quote}

\newpage
\subsection{Time evolution of $\mathrm{GM}_2^{(3)}$ at large system size}
\begin{figure}[htbp]
 \centering
 \begin{minipage}{0.48\linewidth}
  \centering
  \includegraphics[width=\linewidth]{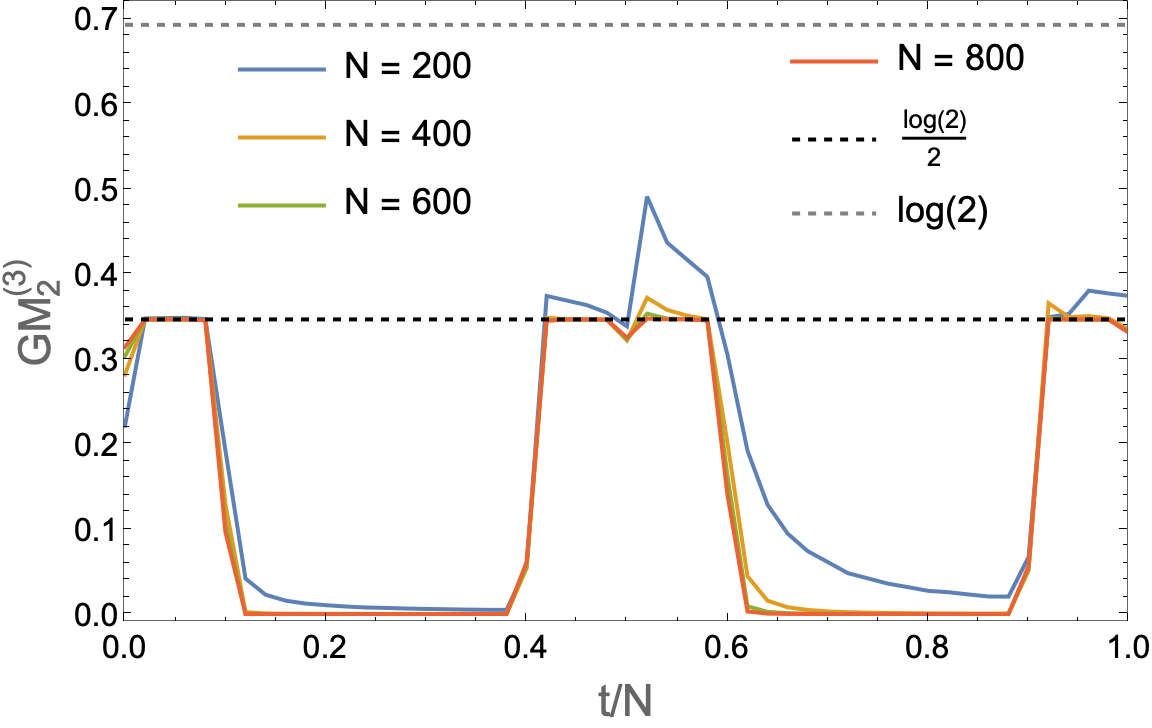}
 \end{minipage}
 \hfill
 \begin{minipage}{0.48\linewidth}
  \centering
  \includegraphics[width=\linewidth]{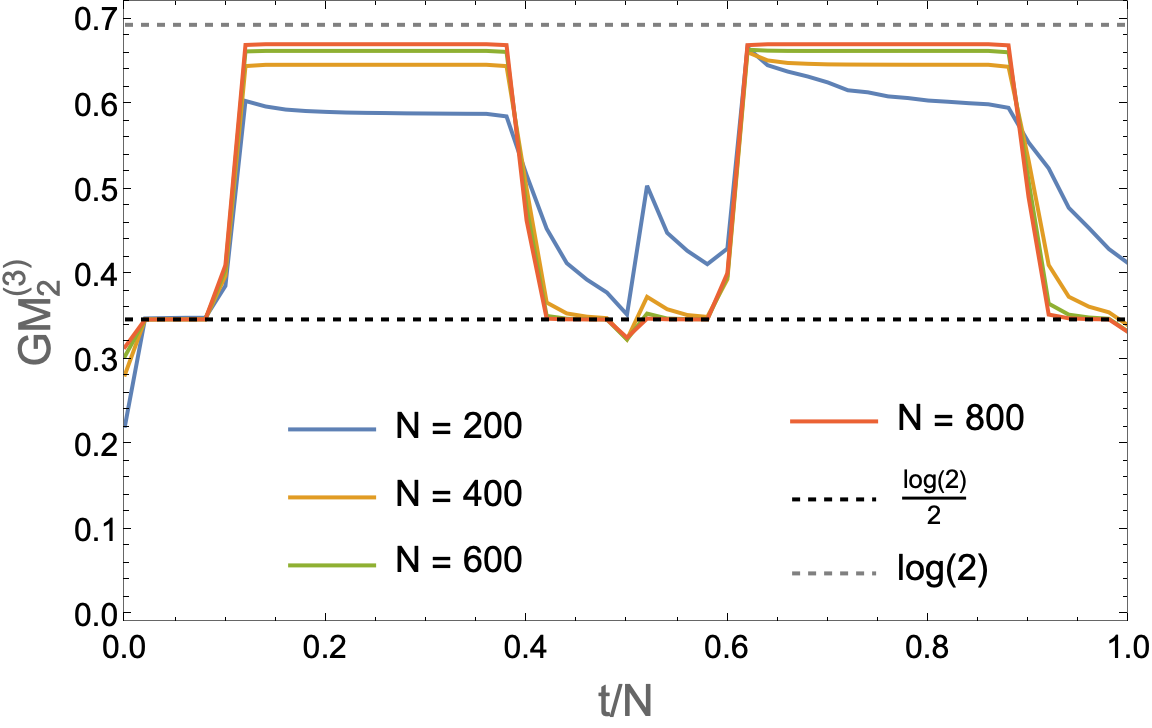}
 \end{minipage}
 \caption{
 Time evolution of $\mathrm{GM}_2^{(3)}$ in the periodic one-dimensional hopping model, using the $01/10$-type TFD state and the $01/10$-type CP, with $J=0.50$.
 Left: $L/N=0.20$ and $\beta/N=1/50$.
 A plateau near $\frac12\log2$ is followed by a region where the value is close to zero.
 As $N$ increases, the values at early times also approach the $\frac12\log2$ plateau.
 Right: $L/N=0.80$ and $\beta/N=1/50$. The plateau rises at intermediate times, and its height approaches $\log2$ as $N$ increases. For more details, see Table~\ref{tab:plateau}.
 }
 \label{fig:largeNGM22}
\end{figure}

We use the $01/10$-type TFD state and its $01/10$-type canonical purification (CP), for which the calculation requires only normal correlation matrices.
To study the large-system limit, we increase $N$ while keeping $L/N$ and $\beta/N$ fixed, and plot the time dependence against $t/N$.
Thus, both $L$ and $\beta$ scale with $N$. The results are shown in Figure~\ref{fig:largeNGM22}.

\begin{figure}[t]
 \centering
 \includegraphics[width=.6\linewidth]{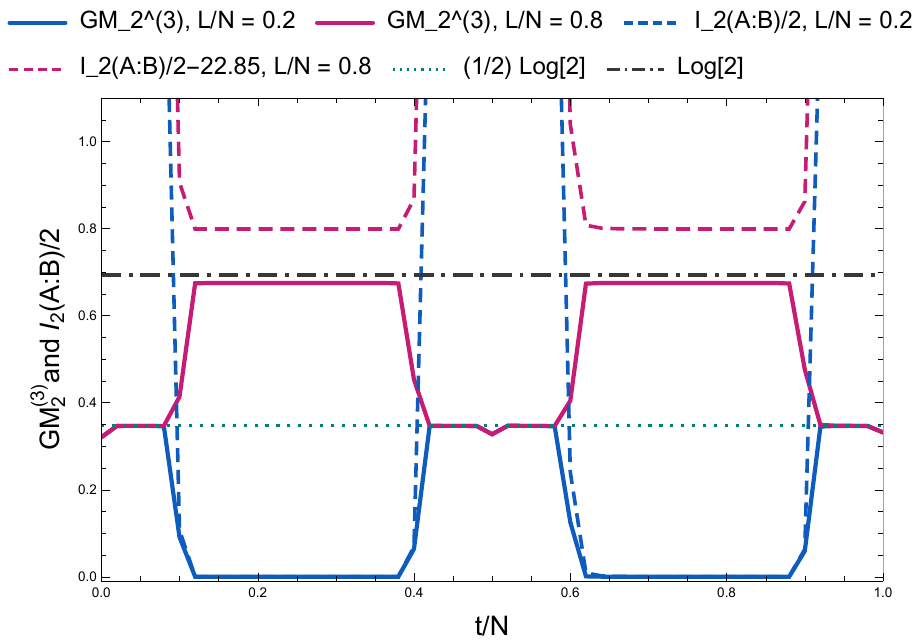}
\caption{Time evolution of $\textrm{GM}_2^{(3)}$ and $I_2(A:B)/2$ in the TFD state of 1D hopping model($J = 0.5, N = 1000$, and $\beta = N/50$). The plots show the results for $L/N = 0.2$ and $0.8$, respectively. For visual comparison, the $I_2(A:B)/2$ curve for $L/N=0.8$ is shifted downward by $22.85$.}
 \label{fig:GMandI2}
\end{figure}

Figure~\ref{fig:GMandI2} compares the time evolution of $\mathrm{GM}_2^{(3)}$ and $I_2(A:B)/2$. As shown in \eqref{eq:shortGM} and \eqref{eq:longGM}, the high-temperature free Dirac fermion CFT predicts that both quantities vanish when the overlap between the intervals disappears. This behavior is also observed in the hopping model for $L/N=0.2$, where $\mathrm{GM}_2^{(3)}$ approaches zero as $I_2(A:B)$ becomes small.

On the other hand, for $L/N=0.8$, the intervals always overlap, and the mutual information remains nonzero, while $\mathrm{GM}_2^{(3)}$ exhibits an enhanced intermediate-time plateau. More generally, the mutual information depends on the total overlap length, whereas the genuine multi-entropy depends on the number of connected overlaps in the high-temperature CFT. The numerical results are consistent with these predictions.

\begin{table}[tb]
\centering
\begin{tabular}{@{}rrrrr@{}}
\toprule
$N$  & $L/N=0.6$ case & $L/N=0.7$ case & $L/N=0.8$ case & $L/N=0.9$ case\\
\midrule
400 & 0.646188 & 0.64612 & 0.64614 & 0.646152 \\
\midrule
500 & 0.655982 & 0.656044 & 0.656053 & 0.656056 \\
\midrule
600 & 0.662407 & 0.66247 & 0.662473 & 0.662473 \\
\midrule
700 & 0.666923 & 0.666984 & 0.666984 & 0.666984 \\
\midrule
800 & 0.670273 & 0.670333 & 0.670333 & 0.670333\\
\midrule
900 & 0.672867 & 0.672918 & 0.672918 & 0.672918\\
\midrule
1000 & 0.674928 & 0.674975 & 0.674975 & 0.674975\\
\midrule
2000 & 0.684078 & 0.684127 & 0.684127 & 0.684127\\
\midrule
$N \to \infty$ & 0.693862 & 0.693963 & 0.693953 & 0.693947\\
\bottomrule
\end{tabular}
\caption{
Height of the intermediate plateau of $\mathrm{GM}_2^{(3)}$ for various values of $N$ and $L/N$ in the periodic one-dimensional hopping model.
The last row is obtained by fitting the
listed data linearly in $1/N$ and extrapolating
to $1/N=0$.
For all four values of $L/N$, the extrapolated heights are close to $\log 2\simeq 0.693147$.
}
\label{tab:plateau}
\end{table}

The transition times in these results can be understood from a quasi-particle picture.
Although the numerical calculations use the $01/10$ representation, it is convenient to discuss the propagation of correlations using the equivalent $00/11$ representation.
From \eqref{eq:tfd-Fourier-CF}, the anomalous left--right
correlator is
\begin{equation}
D_{ij}(t) \equiv \langle c_{L,i}c_{R,j}\rangle_{00/11}
 =-\frac{1}{N}\sum_k e^{-2iE_kt}\sqrt{f_k(1-f_k)}\,e^{ik(i-j)}.
 \label{eq:tfd-front-kernel}
\end{equation}
Here,
\begin{equation}
 \sqrt{f_k(1-f_k)}
 =\frac{1}{2\cosh(\beta E_k/2)}.
\end{equation}
Modes with $\beta|E_k|\gg1$ are exponentially suppressed, so the dominant contributions come from the vicinity of $E_k=0$.
For the dispersion $E_k=-2J\cos k$, the Fermi points are $k=\pm k_F$, with $k_F=\pi/2$.
Writing $k=\sigma k_F+q$, where $\sigma=\pm1$, we obtain
\begin{equation}
 E_k\simeq\sigma v_Fq,
 \qquad v_F=2J.
\end{equation}
This linear approximation is controlled when the relevant momenta lie sufficiently close to the Fermi points, as occurs for $\beta J\gg1$.

On the infinite line, replacing the momentum sum by an integral gives
\begin{align}
 D(x,t) &\simeq - \sum_{\sigma=\pm1}e^{i\sigma k_Fx} \int_{-\infty}^{\infty}\frac{dq}{2\pi} \frac{e^{iq(x-2\sigma v_Ft)}}{2\cosh(\beta v_Fq/2)} \notag\\
 &= -\frac{1}{2\beta v_F} \sum_{\sigma=\pm1}e^{i\sigma k_Fx} \operatorname{sech}
 \left[ \frac{\pi(x-2\sigma v_Ft)}{\beta v_F} \right], \qquad x=i-j.
 \label{eq:tfd-front-sech}
\end{align}
Here we used the Fourier-transform identity
\begin{equation}
 \int_{-\infty}^{\infty}\frac{dq}{2\pi} \frac{e^{iqy}}{2\cosh(aq/2)} =
 \frac{1}{2a} \operatorname{sech}\left(\frac{\pi y}{a}\right), \qquad a>0.
\end{equation}
Since $\operatorname{sech}u$ is maximal at $u=0$ and decays exponentially for $|u|\gg1$, the envelope of each term is concentrated near $x-2\sigma v_Ft=0$.
The characteristic spatial width is $\beta v_F/\pi$, or of order $\beta v_F$.
Thus, the left--right correlations, initially concentrated near the same positions on the two copies, propagate toward
\begin{equation}
 i-j\simeq\pm2v_Ft.
\end{equation}
This can be interpreted as entangled quasi-particles on the left and right separating with relative speed $2v_F$.
The factor of two comes from the time-dependent phase $e^{-2iE_kt}$ in the correlation function.
On a circle of circumference $N$, these correlations wrap around the system, so the positions $i-j\simeq\pm2v_Ft$ are understood modulo $N$.

It follows that the regions on the right strongly correlated with the interval $A=[0,L]_L$ are approximately
\begin{equation}
 A_\pm(t)=[\pm s,L\pm s]_R,
 \qquad s=2v_Ft,
 \label{eq:tfd-front-intervals}
\end{equation}
where we neglect the finite width of the fronts and understand all positions modulo $N$.
If these regions overlap with $B=[0,L]_R$, the quasi-particle picture contains entangled pairs connecting $A$ and $B$, which are expected to contribute to $S_R^{(2,2)}(A:B)$.
Changes in these overlaps therefore suggest the transition times in the entanglement dynamics, including those observed in $\mathrm{GM}_2^{(3)}$.

The high-temperature free Dirac fermion CFT results in \eqref{eq:shortGM}, \eqref{eq:longGM}, and \eqref{eq:dirac-displaced} show that each connected overlap for a given chirality contributes $\frac{1}{4}\log2$ to $\mathrm{GM}_2^{(3)}$.

Motivated by this result, we apply the same overlap-counting rule to the hopping chain in the low-energy regime, neglecting the finite width of the correlation fronts and corrections from the lattice dispersion.
We thus approximate the time dependence by piecewise constant values.

Let us first consider $L<N/2$. Initially, each of $A_+$ and $A_-$ overlaps with $B$ in one connected component, giving two contributions in total.
When $L<s<N-L$, neither region overlaps with $B$, so the proposed rule gives zero.
For $N-L<s<N$, both overlaps reappear because of periodicity. We therefore obtain
\begin{equation}
 \mathrm{GM}_2^{(3)}
 \simeq
 \frac{\log2}{4} \times
 \begin{cases}
 2,
 &0<t<\dfrac{L}{2v_F},
 \\[2mm]
 0,
 &\dfrac{L}{2v_F}<t<\dfrac{N-L}{2v_F},
 \\[2mm]
 2,
 &\dfrac{N-L}{2v_F}<t<\dfrac{N}{2v_F}.
 \end{cases}
 \label{eq:tfd-short-aligned}
\end{equation}
The intermediate-time value is thus zero. For $J=0.50$, we have $v_F=1$, and with $L/N=0.20$ the transitions occur at $t/N=0.10$ and $0.40$.

For $N/2 <L<N$, both $A_+$ and $A_-$ always overlap with $B$.
However, each overlap consists of two connected components when $N-L<s<L$, instead of one.
The total number of components is therefore two, four, and two in the successive time windows, giving
\begin{equation}
 \mathrm{GM}_2^{(3)}
 \simeq
 \frac{\log2}{4} \times
 \begin{cases}
 2,
 &0<t<\dfrac{N-L}{2v_F},
 \\[2mm]
 4,
 &\dfrac{N-L}{2v_F}<t<\dfrac{L}{2v_F},
 \\[2mm]
 2,
 &\dfrac{L}{2v_F}<t<\dfrac{N}{2v_F}.
 \end{cases}
 \label{eq:tfd-long-aligned}
\end{equation}
The intermediate plateau is then $\log2$.
For $J=0.50$ and $L/N=0.80$, the transitions again occur at
$t/N=0.10$ and $0.40$.

We can also use the same picture to predict the evolution when
the two intervals are shifted relative to each other.
We now take
\begin{equation}
 A=[0,L]_L,
 \qquad
 B=[d,d+L]_R,
\end{equation}
where $d>0$ is a spatial displacement.
As shown in \eqref{eq:dirac-displaced}, the free Dirac fermion CFT result for displaced intervals can be expressed in terms of the aligned-interval result. Restoring the Fermi velocity $v_F=2J$, the corresponding prediction for the hopping chain in the low-energy regime is
\begin{equation}
\mathrm{GM}_2^{(3)}(t,d)\simeq
\frac12\left[
\mathrm{GM}_2^{(3)}\left(t+\frac{d}{2v_F},0\right)
+\mathrm{GM}_2^{(3)}\left(t-\frac{d}{2v_F},0\right)
\right].
\end{equation}
Thus, the transition times of the two chiral contributions are shifted by $d/(2v_F)$ in opposite directions. This explains the additional plateaus at $\frac14\log2$ for $L<N/2$ and $\frac{3}{4}\log2$ for $L>N/2$. Below, we examine these transition times explicitly using the overlap-counting picture.
As before, we count the connected components of $A_+\cap B$ and $A_-\cap B$ and assign $\frac{1}{4}\log2$ to each.

For $L<N/2$, suppose
\begin{equation}
 0<d<\min\left\{L,\frac{N}{2}-L\right\}.
 \label{eq:tfd-short-shift-condition}
\end{equation}
This condition ensures that the four transition times below occur in the stated order.
The overlap between $A_-$ and $B$ disappears first, at $s=L-d$, while $A_+$ still overlaps with $B$.
The latter overlap disappears at $s=L+d$.
The two overlaps then reappear at $s=N-L-d$ and $s=N-L+d$, respectively.
The proposed rule therefore predicts
\begin{equation}
 \mathrm{GM}_2^{(3)} \simeq
 \frac{\log2}{4} \times
 \begin{cases}
 2,
 &0<t<\dfrac{L-d}{2v_F},
 \\[2mm]
 1,
 &\dfrac{L-d}{2v_F}<t<\dfrac{L+d}{2v_F},
 \\[2mm]
 0,
 &\dfrac{L+d}{2v_F}<t<\dfrac{N-L-d}{2v_F},
 \\[2mm]
 1,
 &\dfrac{N-L-d}{2v_F}<t<\dfrac{N-L+d}{2v_F},
 \\[2mm]
 2,
 &\dfrac{N-L+d}{2v_F}<t<\dfrac{N}{2v_F}.
 \end{cases}
 \label{eq:tfd-short-shifted}
\end{equation}
Thus, shifting the intervals introduces additional plateaus at $\frac14\log2$.

\begin{figure}[htbp]
 \centering
 \begin{minipage}{0.49\linewidth}
  \centering
  \includegraphics[width=\linewidth]{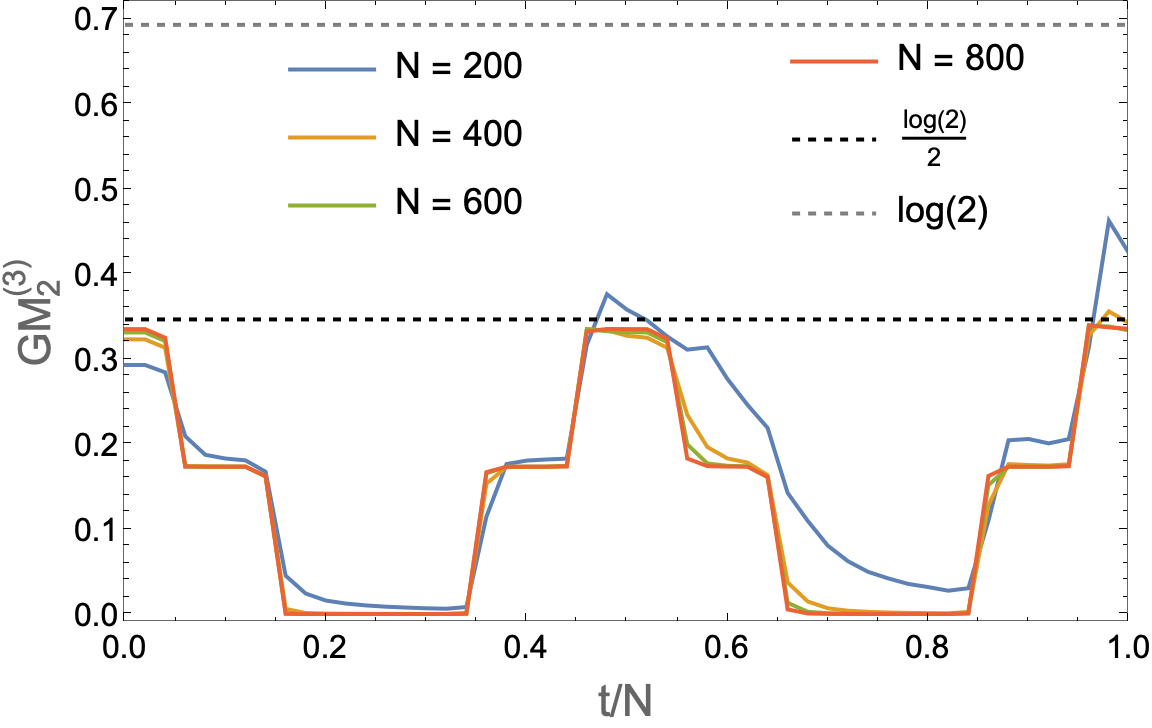}
 \end{minipage}
 \hfill
 \begin{minipage}{0.49\linewidth}
  \centering
  \includegraphics[width=\linewidth]{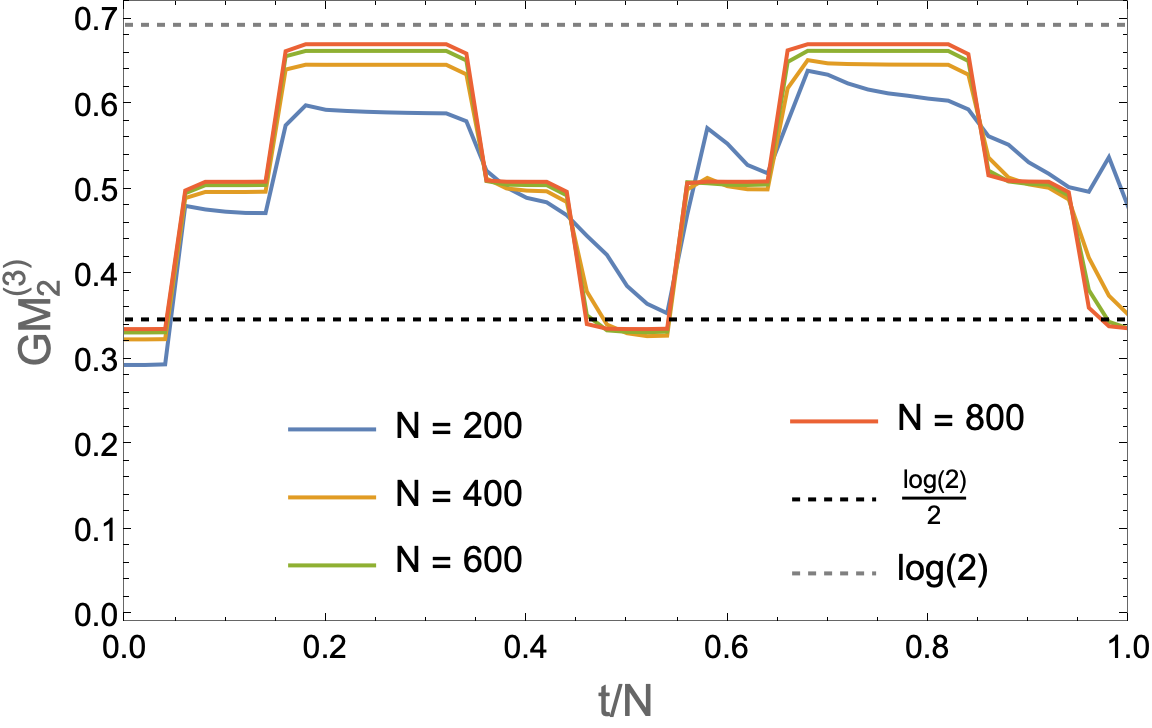}
 \end{minipage}
 \caption{
Time evolution of $\mathrm{GM}_2^{(3)}$ in the periodic one-dimensional hopping model, using the $01/10$-type TFD state and the $01/10$-type CP, with $J=0.50$ and a relative displacement $d/N=0.10$ between the intervals.
Left: $L/N=0.20$ and $\beta/N=1/50$.
Right: $L/N=0.80$ and $\beta/N=1/50$.}
 \label{fig:shiftedGM22}
\end{figure}

For $L>N/2$, suppose instead
\begin{equation}
 0<d<\min\left\{N-L,L-\frac{N}{2}\right\}.
 \label{eq:tfd-long-shift-condition}
\end{equation}
Again, this ensures the ordering of the four transition times.
Both overlaps remain nonempty, but the times at which they split into two connected components are now different.
The total component count changes as $2\to3\to4\to3\to2$, giving
\begin{equation}
 \mathrm{GM}_2^{(3)}
 \simeq
 \frac{\log2}{4} \times
 \begin{cases}
 2,
 &0<t<\dfrac{N-L-d}{2v_F},
 \\[2mm]
 3,
 &\dfrac{N-L-d}{2v_F}<t<\dfrac{N-L+d}{2v_F},
 \\[2mm]
 4,
 &\dfrac{N-L+d}{2v_F}<t<\dfrac{L-d}{2v_F},
 \\[2mm]
 3,
 &\dfrac{L-d}{2v_F}<t<\dfrac{L+d}{2v_F},
 \\[2mm]
 2,
 &\dfrac{L+d}{2v_F}<t<\dfrac{N}{2v_F}.
 \end{cases}
 \label{eq:tfd-long-shifted}
\end{equation}
In this case, the additional plateaus have height $\frac34\log2$.
For $J=0.50$ and $d/N=0.10$, both $L/N=0.20$ and $L/N=0.80$ satisfy the corresponding conditions above, and the predicted transitions occur at $t/N=0.05$, $0.15$, $0.35$, and $0.45$.
The numerical results for these parameters are shown in
Figure~\ref{fig:shiftedGM22}.

For other displacements, the ordering of the transitions can change, but the same overlap-counting rule can still be applied directly.
The rule is periodic in time with period $N/(2v_F)$.
This periodicity is a property of the linearized propagation picture; the exact lattice dispersion need not produce an exact revival with this period.

\subsection{Time evolution in interacting systems}
\label{subsec:interacting-TFD}
We next examine how interactions affect the time evolution of
$\mathrm{GM}_2^{(3)}$.
To distinguish the effects of interactions from those of integrability breaking, we compare three periodic one-dimensional fermion models:
\begin{align}
 \mathbf H_{\rm hop} &=-J\sum_{i=1}^{N} \left(c_i^\dagger c_{i+1}+c_{i+1}^\dagger c_i\right),
 \label{eq:interacting-hop}\\
 \mathbf H_{\rm integ} &= \mathbf H_{\rm hop} +V_1\sum_{i=1}^{N} \left(n_i-\frac12\right) \left(n_{i+1}-\frac12\right),
 \label{eq:interacting-int}\\
 \mathbf H_{\rm noninteg} &= \mathbf H_{\rm integ} +V_2\sum_{i=1}^{N} \left(n_i-\frac12\right) \left(n_{i+2}-\frac12\right),
 \label{eq:interacting-nonint}
\end{align}
where $n_i=c_i^\dagger c_i$ and site indices are understood
modulo $N$.
The hopping model is free, while $\mathbf H_{\rm integ}$ is the interacting integrable model corresponding to the XXZ chain.
The next-nearest-neighbor interaction in $\mathbf H_{\rm noninteg}$ generically breaks integrability.
This comparison allows us to examine whether a change in $\mathrm{GM}_2^{(3)}$ already occurs upon introducing interactions, or requires the additional breaking of integrability.

For each Hamiltonian, we construct the time-dependent TFD state from its many-body eigenstates,
\begin{equation}
 |\mathrm{TFD}(t)\rangle = \frac{1}{\sqrt{Z(\beta)}} \sum_\alpha e^{-\beta E_\alpha/2-2iE_\alpha t}
 |E_\alpha \rangle_L |E_\alpha^*\rangle_R,
 \qquad
 Z(\beta)=\sum_\alpha e^{-\beta E_\alpha}.
 \label{eq:interacting-TFD}
\end{equation}
Here $\alpha$ labels the many-body energy
eigenstates of $\mathbf H_L$ and the right state is the conjugate copy in the fixed occupation-number basis, and both copies evolve forward in time as in the preceding sections. We take aligned intervals
\begin{equation}
 A=\{1,\ldots,L\}_L,
 \qquad
 B=\{1,\ldots,L\}_R,
\end{equation}
and denote their complement in the doubled system by $C$.

For the interacting models, the state is generally non-Gaussian,
so its reduced density matrices are not determined by
two-point correlation functions alone.
We therefore diagonalize the many-body Hamiltonian and
construct
\begin{equation}
 \rho_{AB}(t)
 =
 \operatorname{Tr}_C
 |\mathrm{TFD}(t)\rangle\langle\mathrm{TFD}(t)|
\end{equation}
explicitly.
The second R\'enyi entropies are obtained from the purities $p_X=\operatorname{Tr}\rho_X^2$ as $S_2(X)=-\log p_X$.

To compute $S_R^{(2,2)}$, we use the canonical purification of $\rho_{AB}^{(2)}=\rho_{AB}^2/p_{AB}$.
Since $\rho_{AB}$ is positive, its purification coefficient matrix is simply $\rho_{AB}/\sqrt{p_{AB}}$.
Writing the matrix elements of $\rho_{AB}$ as $(\rho_{AB})_{ab,a'b'}$, we rearrange the indices into
\begin{equation}
 \mathcal R_{aa',bb'} = (\rho_{AB})_{ab,a'b'}.
\end{equation}
The reduced density matrix on $AA'$ in this purification is then
\begin{equation}
 \sigma_{AA'} = \frac{\mathcal R\mathcal R^\dagger}{p_{AB}},
 \qquad
 S_R^{(2,2)}(A:B) = -\log\operatorname{Tr}\sigma_{AA'}^2.
 \label{eq:interacting-reflected}
\end{equation}
Finally, we evaluate
\begin{equation}
 \mathrm{GM}_2^{(3)}(A:B:C)
 =
 \frac12
 \left[
 S_R^{(2,2)}(A:B)
 -S_2(A)-S_2(B)+S_2(AB)
 \right].
 \label{eq:interacting-GM}
\end{equation}
This procedure does not assume Gaussianity and can be applied to all three models, although the growth of the many-body Hilbert space restricts the accessible system sizes.

\begin{figure}[p]
\centering
\begin{minipage}{0.48\linewidth}
\centering
\includegraphics[width=\linewidth]{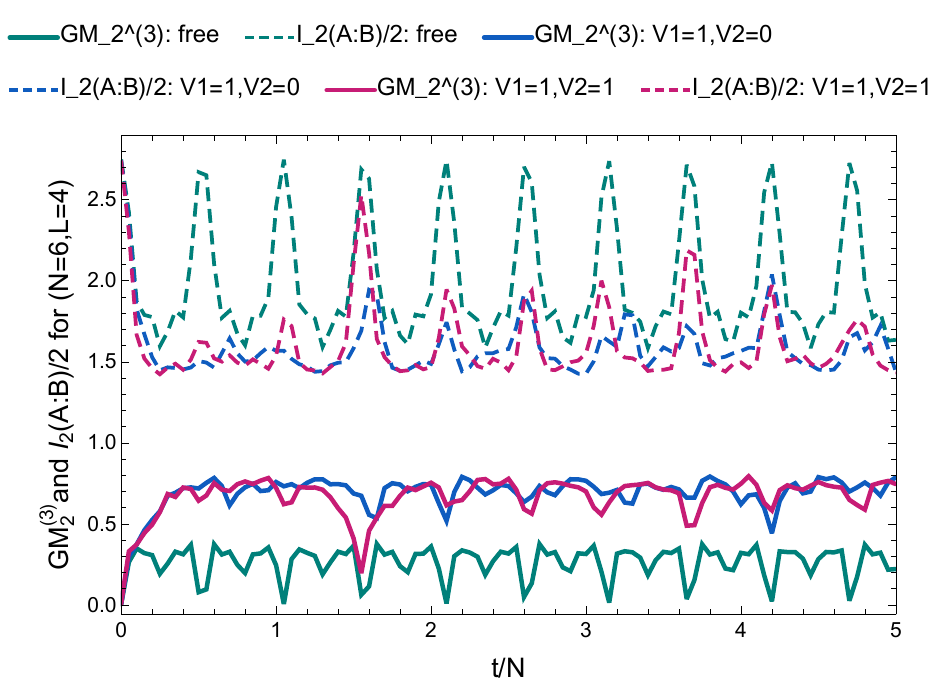}
\end{minipage}
\hfill
\begin{minipage}{0.48\linewidth}
\centering
\includegraphics[width=\linewidth]{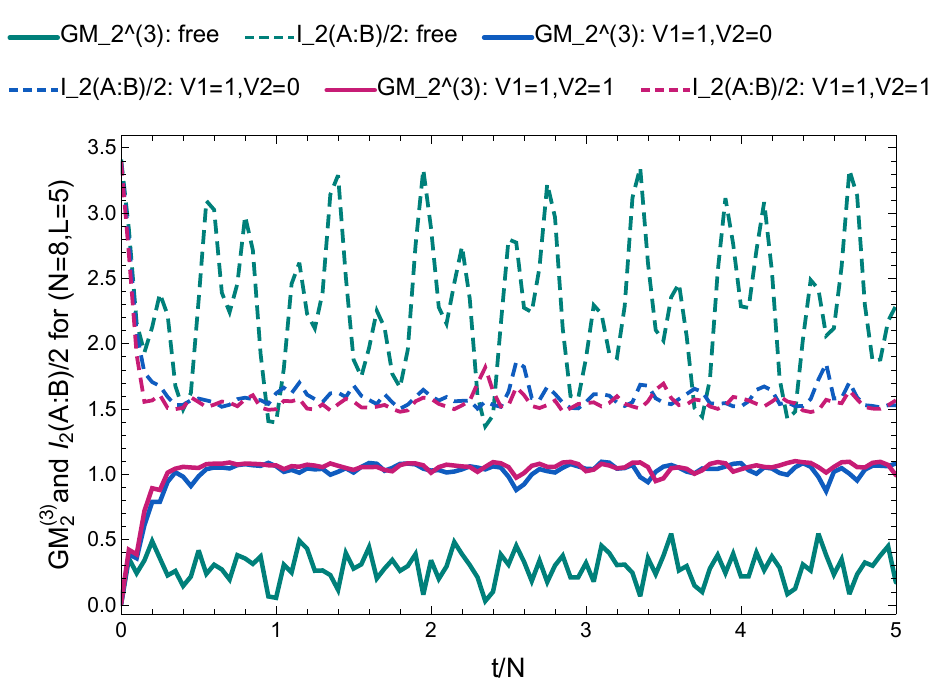}
\end{minipage}
\par\vspace{6mm}

\includegraphics[
width=0.85\linewidth,
height=0.42\textheight,
keepaspectratio
]{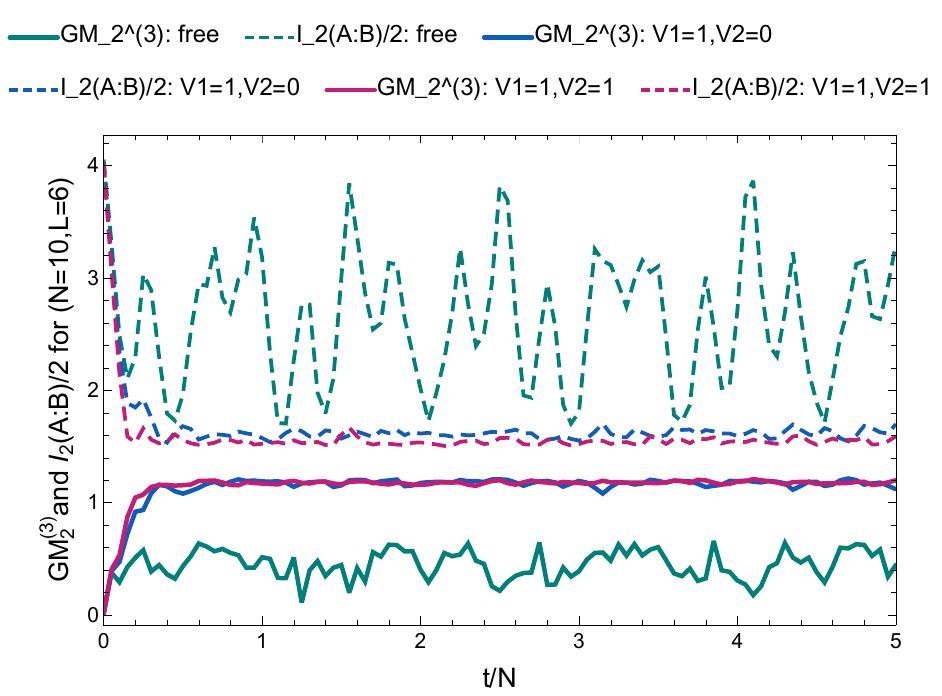}

\caption{
Time evolution of $\mathrm{GM}_2^{(3)}$ (solid curves) and $I_2(A:B)/2$ (dashed curves) in the free hopping, interacting integrable, and nonintegrable models. We set $J=1$ and $\beta/N=1/50$. The interaction parameters are $(V_1,V_2)=(0,0)$, $(1,0)$, and $(1,1)$, respectively. The panels show $(N,L)=(6,4)$ (top left), $(8,5)$ (top right), and $(10,6)$ (bottom). The horizontal axis is $t/N$.}
\label{fig:MutHopline}
\end{figure}

Figure~\ref{fig:MutHopline} shows the results for $(N,L)=(6,4)$, $(8,5)$, and $(10,6)$ at $\beta/N=1/50$.
In these examples, the free hopping model exhibits oscillations at relatively small values, whereas both interacting models show a substantial increase followed by a region with comparatively weak time dependence.
The interacting values in the latter part of the displayed time window are approximately $0.7$--$1.2$, depending on the system size and the model.
The two interacting curves are much closer to each other than either is to the free-model curve.

The enhancement is already present in the interacting integrable model.
Thus, in the parameter range and time window considered here, the pronounced growth of $\mathrm{GM}_2^{(3)}$ does not require integrability breaking.
The main distinction visible in these data is between the free and interacting models.
This does not imply that integrability has no effect on the dynamics, but it shows that the observed growth alone cannot serve as a diagnostic of quantum chaos.

The subsystem sizes also affect how clearly the models can be distinguished.
For the small intervals examined, the genuine multi-entropy is nearly time independent and close to zero.
When the intervals occupy most of each copy, the interacting values are smaller than in the examples of Figure~\ref{fig:MutHopline}, although differences in temporal oscillations remain.
A possible interpretation follows from the sizes of the three parties:
\begin{equation}
 |A|=|B|=L, \qquad |C|=2(N-L).
\end{equation}
Their Hilbert-space dimensions are equal when $L=2N/3$.
The examples in Figure~\ref{fig:MutHopline} lie near this balanced tripartition.
The enhanced contrast in this range may therefore partly reflect the availability of comparably large subsystems for correlations involving all three parties.
This is an interpretation of the observed size dependence, rather than a derivation of a preferred value of $L/N$.
In the limiting case $L=N$, the complement is absent and the state on $AB$ is pure, so $\mathrm{GM}_2^{(3)}$ vanishes.

These results concern small finite systems and a finite observation window.
The relatively flat interacting curves should therefore not yet be identified with a thermodynamic or universal late-time plateau.
Moreover, the three panels have slightly different values of $L/N$, so they do not constitute a finite-size scaling study at a fixed subsystem fraction.
Calculations at larger $N$, fixed $L/N$, and longer times would help determine which features persist and whether the interacting integrable and nonintegrable models develop clearer differences.

\section{SYK model}
\label{sec:syk}

In this section, we investigate the time evolution of the R\'enyi genuine multi-entropy $\mathrm{GM}^{(3)}_n$ in TFD states of the Sachdev--Ye--Kitaev (SYK) model.
The quadratic and quartic SYK models allow us to compare integrable and chaotic dynamics for the same tripartition.
We examine how the growth and late-time value of $\mathrm{GM}^{(3)}_n$ in each model change as we vary the subsystem sizes or shift $B$ relative to $A$.

\subsubsection*{Setup and conventions}

Let us begin by considering a single copy of the SYK model~\cite{Sachdev:1992fk,KitaevTalks,Maldacena:2016hyu} consisting of an even number $N$ of Majorana fermions.
For even $p$, the Hamiltonian describing $p$-body interactions is given by
\begin{equation}
 H_p=i^{p/2}\!\sum_{1\leq i_1<\cdots<i_p\leq N} J_{i_1\cdots i_p}\chi_{i_1}\cdots\chi_{i_p}, \qquad \{\chi_i,\chi_j\}=\delta_{ij},
 \label{eq:syk-long-hamiltonian}
\end{equation}
where the couplings are independently drawn from real Gaussian distributions with mean and variance
\begin{equation}
 \overline{J_{i_1\cdots i_p}}=0,\qquad \overline{J_{i_1\cdots i_p}^{\,2}}=\frac{(p-1)!J^2}{N^{p-1}}.
 \label{eq:syk-long-variance}
\end{equation}
Here, $J$ sets the energy scale, and the overline denotes the disorder average.
In what follows, we focus on the two cases $p=2$ and $p=4$.
For $p=2$, the Hamiltonian is quadratic in the fermions and can be diagonalized in terms of independent fermionic normal modes, making the model integrable.
For $p=4$, on the other hand, the interactions give rise to chaotic dynamics~\cite{Maldacena:2016hyu}.

Although the Hamiltonian is written in terms of Majorana fermions, it is convenient to work with complex fermion modes to specify our subsystems.
We pair adjacent Majorana fermions as
\begin{equation}
 c_j=\frac{1}{\sqrt{2}}\left(\chi_{2j-1}+i\chi_{2j}\right),\quad c_j^\dagger=\frac{1}{\sqrt{2}}\left(\chi_{2j-1}-i\chi_{2j}\right),\qquad j=1,\ldots,N/2.
\end{equation}
We order the modes by increasing $j$ and use the occupation-number basis throughout.
In this basis, the Hilbert space of a single copy is a tensor product of $N/2$ qubit Hilbert spaces and has dimension~$2^{N/2}$.

To construct the TFD state, we prepare two copies of the SYK model with the same disorder realization.
We take $H_L=H_p$ and $H_R=H_p^*$, where complex conjugation is defined in the occupation-number basis introduced above\footnote{This choice ensures that the total Hamiltonian is invariant under the antiunitary operation that exchanges the two copies and complex conjugates coefficients in the occupation-number basis.}.
With this choice, each energy eigenstate $|a\rangle_L$ of $H_L$ is paired in the TFD state with the corresponding eigenstate $|a^*\rangle_R$ of $H_R$ with the same energy $E_a$.
Then, evolving the two copies simultaneously with $H_L+H_R$, we obtain
\begin{equation}
 |\mathrm{TFD}(t)\rangle=\frac{1}{\sqrt{Z(\beta)}}\sum_a e^{-\beta E_a/2}e^{-2itE_a}|a\rangle_L|a^*\rangle_R,\qquad Z(\beta)=\sum_a e^{-\beta E_a}.
 \label{eq:syk-long-tfd}
\end{equation}

To study multi-partite entanglement in this state, we partition the two-sided system into three subsystems, $A$, $B$, and $C$.
Throughout this section, $A$ and $B$ consist of subsets of the complex fermion modes on the left and right copies, respectively, while $C$ contains all the remaining modes on both copies.
Since each complex fermion mode belongs entirely to one of the three subsystems, the subsystem sizes can be specified by even numbers of Majorana fermions.
We take operators on different copies to commute and define both partial traces and replica permutations with respect to the $N$ qubit factors of the two copies\footnote{With the mode ordering specified above, some of the shifted blocks considered in Section~\ref{subsec:syk-shift} are not contiguous. For such blocks, the partial trace over qubits in the Jordan--Wigner representation and the fermionic partial trace can give different reduced density matrices~\cite{igloi2010reduced}.}.

In the ``spatially partitioned SYK model'' of our companion paper~\cite{Anegawa:2026yee}, $A$ and $B$ consisted of matching blocks of sites in the Jordan--Wigner representation.
Here we use the same ordering of the fermion modes but allow the blocks to differ in size or in the mode labels they contain.
Although the SYK model has no intrinsic spatial geometry, the TFD construction naturally associates each mode on the left with the mode of the same label on the right.
Shifting the set of labels included in $B$ while holding $A$ fixed thus provides an analogue of the relative displacement studied in the preceding sections.
The effect is particularly clear at infinite temperature, where the initial TFD state is a product of Bell pairs between corresponding modes.
A shift can then change how many of these pairs are shared by $A$ and $B$ without changing the size of either block.

We first study symmetric partitions, varying the common size of two aligned blocks.
We then introduce an imbalance between $A$ and $B$ while keeping the size of $C$ fixed.
Finally, we return to blocks of equal size and shift $B$ relative to $A$ at fixed subsystem dimensions.

For each partition, we evaluate the R\'enyi genuine multi-entropy $\mathrm{GM}^{(3)}_n$ defined in \eqref{eq:intro-GM}.
To compare its time evolution with that of bipartite correlations between $A$ and $B$, we also consider half the R\'enyi mutual information,
\begin{equation}
 \frac{1}{2}I_n(A:B)=\frac12\bigl[S_n(A)+S_n(B)-S_n(AB)\bigr].
 \label{eq:syk-long-mutual-information}
\end{equation}
Since the full TFD state is pure, $S_n(AB)=S_n(C)$, so that the same three ordinary R\'enyi entropies enter both $\mathrm{GM}^{(3)}_n$ and $I_n(A:B)$.
As in the fermion chains discussed in Section~\ref{subsec:interacting-TFD}, the reduced state of each copy remains thermal throughout the evolution.
For any fixed partition, $S_n(A)$ and $S_n(B)$ are therefore time independent, and any time dependence of $I_n(A:B)/2$ comes entirely from $S_n(C)$.

We calculate both quantities at $n=2$ for all partitions and at $n=3$ for selected ones.
For each realization of the couplings, we construct the time-evolved TFD state in \eqref{eq:syk-long-tfd} by exact diagonalization.
The reduced density matrices of this state give the ordinary R\'enyi entropies, while the replica contraction in \eqref{eq:intro-multi-entropy} gives $S_n^{(3)}$.
For either quantity $O$, we first compute its value for each disorder realization and then take the quenched average,
\begin{equation}
 \overline{O(t)}=\frac{1}{R}\sum_{r=1}^R O_r(t),
\end{equation}
where $O_r(t)$ is its value for the $r$-th of $R$ disorder realizations.

To compare the late-time behavior of the two models for different partitions, we average $\overline{O(t)}$ over a common time window $W$.
In terms of the dimensionless time $\tau=tJ$, this gives
\begin{equation}
  \langle\overline{O}\rangle_W=\frac{1}{\tau_2-\tau_1}\int_{\tau_1}^{\tau_2}d\tau\,\overline{O(\tau/J)},\qquad W=[\tau_1,\tau_2].
 \label{eq:syk-long-window}
\end{equation}
Unless otherwise stated, we take $\beta J=1$ and $W=[10,40]$.

\subsection{Time evolution for symmetric partitions}
\label{subsec:syk-dynamics}

\begin{figure}[!thb]
 \centering
 \setlength{\parskip}{0pt}
 \begin{minipage}[t]{0.49\linewidth}
  \centering
  {\small \textbf{(a)}\enspace $p=4$\par}\vspace{2pt}
  \includegraphics[width=\linewidth]{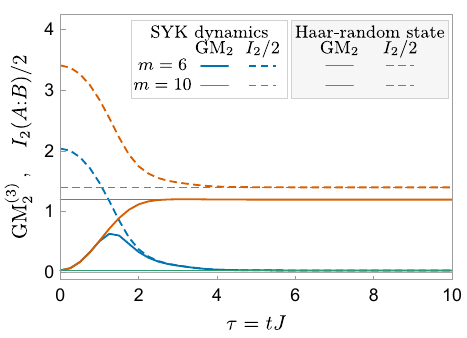}
 \end{minipage}\hfill
 \begin{minipage}[t]{0.49\linewidth}
  \centering
  {\small \textbf{(b)}\enspace $m=10$\par}\vspace{2pt}
  \includegraphics[width=\linewidth]{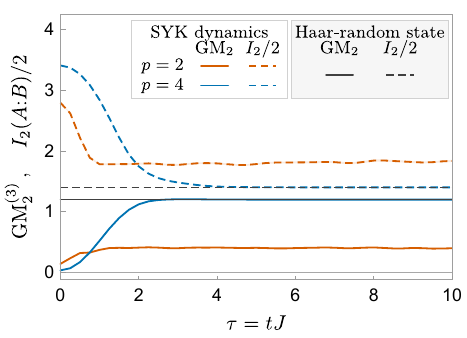}
 \end{minipage}
 \par\vspace{5pt}
 \begin{minipage}[t]{0.49\linewidth}
  \centering
  {\small \textbf{(c)}\enspace $m=6$\par}\vspace{2pt}
  \includegraphics[width=\linewidth]{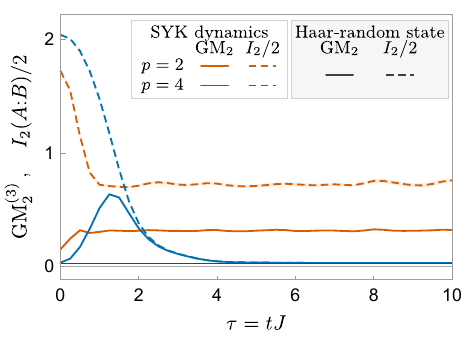}
 \end{minipage}
 \caption{Time evolution of $\mathrm{GM}^{(3)}_2$ (solid) and $I_2(A:B)/2$ (dashed) at $N=16$ and $\beta J=1$.
 Note the different vertical scale in (c).
 The SYK curves are averages over 64 disorder realizations per model. Shading indicates one standard error of the mean (SEM).
 Horizontal lines show averages over 256 Haar-random pure states per partition on the full complex Hilbert space.
 We plot $0\leq\tau\leq10$ and use $W=[10,40]$ for late-time averages.}
 \label{fig:syk-dynamics}
\end{figure}

We take the first $m/2$ complex fermion modes on the left to form $A$ and the corresponding modes on the right to form $B$.
Each block thus contains $m$ Majorana fermions, so that
\begingroup
\setlength{\abovedisplayskip}{6pt}
\setlength{\belowdisplayskip}{6pt}
\begin{equation}
 (d_A,d_B,d_C)=(2^{m/2},2^{m/2},2^{N-m}).
 \label{eq:syk-long-dimensions}
\end{equation}
\endgroup
For $N=16$, the three dimensions are comparable at $m=10$, whereas $d_C\gg d_A d_B$ at $m=6$.
Figure~\ref{fig:syk-dynamics} compares the time evolution for these two partitions.

Panels (a) and (b) of Figure~\ref{fig:syk-dynamics} show results previously reported in our companion paper~\cite{Anegawa:2026yee}.
In the quartic model ($p=4$), the two curves for $\mathrm{GM}^{(3)}_2$ in Figure~\ref{fig:syk-dynamics}(a) nearly coincide at early times despite the large difference in $d_C$.
They begin to separate as $\mathrm{GM}^{(3)}_2$ reaches a peak for $m=6$.
For this partition, it falls back close to its initial value, whereas for $m=10$ it continues to grow and eventually settles at a much higher plateau.

For both partitions, $\mathrm{GM}^{(3)}_2$ is already close to its late-time value by the time the mutual information saturates.
At this system size, we thus find no clear interval of sustained GM growth beyond that point.

We now compare the two models, starting with the nearly balanced partition ($m=10$) in Figure~\ref{fig:syk-dynamics}(b).
The GM grows significantly even in the quadratic model ($p=2$), in contrast to the oscillations in the free hopping chain for the nearly balanced partitions in Figure~\ref{fig:MutHopline}.
At early times, $\mathrm{GM}^{(3)}_2$ is in fact larger in the quadratic model than in the quartic one.
For $p=2$, however, it soon saturates, whereas for $p=4$ it continues to rise and eventually reaches a much higher late-time value.

For $m=6$, $\mathrm{GM}^{(3)}_2$ again saturates rapidly in the quadratic model (Figure~\ref{fig:syk-dynamics}(c)).
In the quartic model, it rises above the value for $p=2$ only briefly, around the peak seen in Figure~\ref{fig:syk-dynamics}(a), before falling to a much smaller value.
Thus, at late times, $\mathrm{GM}^{(3)}_2$ is larger in the quadratic model for $m=6$ and in the quartic model for $m=10$.
By contrast, the late-time value of $I_2(A:B)/2$ is larger in the quadratic model for both partitions.

\begin{figure}[!tbh]
 \centering
 \setlength{\parskip}{0pt}
 \begin{minipage}[t]{0.49\linewidth}
  \centering
  {\small \textbf{(a)}\enspace SYK models, $N=16$\par}\vspace{2pt}
  \includegraphics[width=\linewidth]{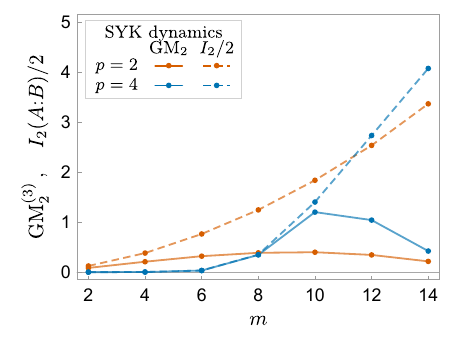}
 \end{minipage}\hfill
 \begin{minipage}[t]{0.49\linewidth}
  \centering
  {\small \textbf{(b)}\enspace Haar comparison, $N=16$\par}\vspace{2pt}
  \includegraphics[width=\linewidth]{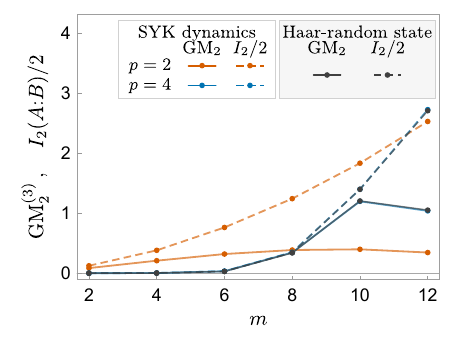}
 \end{minipage}
 \par\vspace{2pt}
 \begin{minipage}[t]{0.49\linewidth}
  \centering
  {\small \textbf{(c)}\enspace R\'enyi-index dependence, $N=12$\par}\vspace{2pt}
  \includegraphics[width=\linewidth]{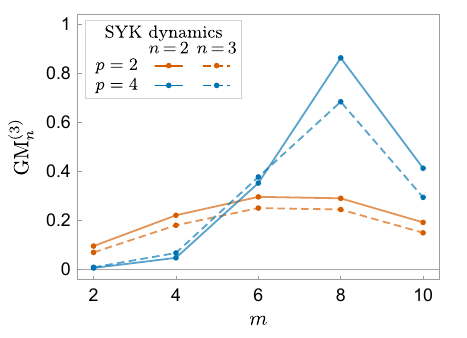}
 \end{minipage}
 \caption{Late-time averages for symmetric partitions at $\beta J=1$ over $W=[10,40]$.
 Orange and blue denote the quadratic ($p=2$) and quartic ($p=4$) models, respectively.
 Panels (a) and (b) show $\mathrm{GM}^{(3)}_2$ (solid) and $I_2(A:B)/2$ (dashed) averaged over 64 disorder realizations per model.
 Panel (b) also shows averages over 256 Haar-random pure states per partition for $m\leq12$.
 The corresponding gray curves almost completely cover the blue curves for $p=4$.
 Panel (c) compares $\mathrm{GM}^{(3)}_n$ for $n=2$ (solid) and $n=3$ (dashed).
 We use the same time grid and the same 16 disorder realizations per model for both indices.
 Error bars are smaller than the markers and show one SEM across disorder realizations (SYK) or states (Haar).
 Lines connecting the points are guides to the eye.}
 \label{fig:syk-size}
\end{figure}

To understand the reversal between $m=6$ and $m=10$, we plot the late-time averages of both quantities as functions of $m$ in Figure~\ref{fig:syk-size}(a).

For $m<8$, $\mathrm{GM}^{(3)}_2$ is nearly zero in the quartic model but takes a much larger value in the quadratic model.
The two values are close at $m=8$, but as $m$ increases from $8$ to $10$, the GM rises sharply in the quartic model and changes little in the quadratic model.
In both models, the GM reaches its maximum at $m=10$, where the three subsystem dimensions are closest to one another. The peak is much broader in the quadratic model.

For $m>10$, the late-time average of $\mathrm{GM}^{(3)}_2$ decreases in both models, while that of $I_2(A:B)/2$ continues to increase.
The contrast is clearest at $m=N$, outside the range shown in Figure~\ref{fig:syk-size}(a).
Since $A$ and $B$ then contain all the modes on the left and right copies, respectively, $I_2(A:B)/2$ equals the thermal R\'enyi entropy of one copy, while $\mathrm{GM}^{(3)}_2$ vanishes identically because $C$ is trivial.

The sharp rise and subsequent fall of the late-time GM in the quartic model are also seen for Haar-random pure states~\cite{Iizuka:2025ioc}. To understand the shape of the Haar curve, we examine how the terms in \eqref{eq:intro-GM} vary with the common dimension $d_A=d_B$ at fixed total dimension.
When $d_A d_B\ll d_C$, the ordinary R\'enyi entropies cancel the leading contribution from $S^{(3)}_2$, leaving the GM small. Around $d_A d_B=d_C$, however, $S_2(C)$ begins to decrease while $S^{(3)}_2$ continues to grow.
Beyond this point, the increase in $S_2(A)+S_2(B)$ compensates for the decrease in $S_2(C)$ to leading order in the large-dimension limit.
The GM therefore rises and falls with $S^{(3)}_2$, reaching its maximum near $d_A=d_B=d_C$.
In the black hole evaporation model of \cite{Iizuka:2024pzm}, these two scales correspond to the Page time and the multi-entropy time, respectively.

In our setup, \eqref{eq:syk-long-dimensions} gives $m=N/2$ for $d_A d_B=d_C$ and $m=2N/3$ for $d_A=d_B=d_C$.
For $N=16$, the Haar-averaged GM in Figure~\ref{fig:syk-dynamics} is still small at $m=6$ but already close to its maximum at $m=10$.
Figure~\ref{fig:syk-size}(b) shows that, in the quartic model, the late-time averages of both $\mathrm{GM}^{(3)}_2$ and $I_2(A:B)/2$ nearly coincide with their Haar averages over the full range of $m$ plotted.
In the quadratic model, by contrast, the GM lies above the Haar curve for small blocks and below it near the maximum.

We have so far examined how the late-time GM varies with block size at $n=2$.
To see how sensitive this behavior is to the choice of R\'enyi index, we compare $n=2$ and $n=3$ for each SYK model in Figure~\ref{fig:syk-size}(c).
We restrict this comparison to $N=12$ because the contraction in \eqref{eq:intro-multi-entropy} involves nine replicas at $n=3$.
In the quartic model, increasing $n$ lowers the peak at $m=8$, where $d_A=d_B=d_C$, but leaves the overall dependence on $m$ qualitatively unchanged.
For both $n=2$ and $n=3$, the late-time average of $\mathrm{GM}^{(3)}_n$ is larger in the quartic model for $m=6,8,10$ and in the quadratic model for $m=2,4$.

\subsection{Late-time behavior for asymmetric partitions}
\label{subsec:syk-imbalance}

For $N=16$, moving away from the peak at $m=10$ in Figure~\ref{fig:syk-size}(a) changes the size of $C$ along with those of $A$ and $B$.
How does the GM change if we instead make $A$ and $B$ unequal while keeping the size of $C$ fixed?

We fix $|A|+|B|=2m$ and take the first $l$ Majorana fermions on the left to form $A$ and the first $2m-l$ on the right to form $B$.
Varying $l=|A|$ changes the ratio $d_A/d_B$ at fixed $d_A d_B$ and $d_C$, with
\begin{equation}
 \begin{gathered}
 (d_A,d_B,d_C)=(2^{l/2},2^{m-l/2},2^{N-m}),\\
 \max(2,2m-N)\leq l\leq\min(N,2m-2),\qquad l\in2\mathbb{Z}.
 \end{gathered}
 \label{eq:syk-long-imbalance}
\end{equation}

\begin{figure}[!tbh]
 \centering
 \setlength{\parskip}{0pt}
 \includegraphics[width=0.72\linewidth]{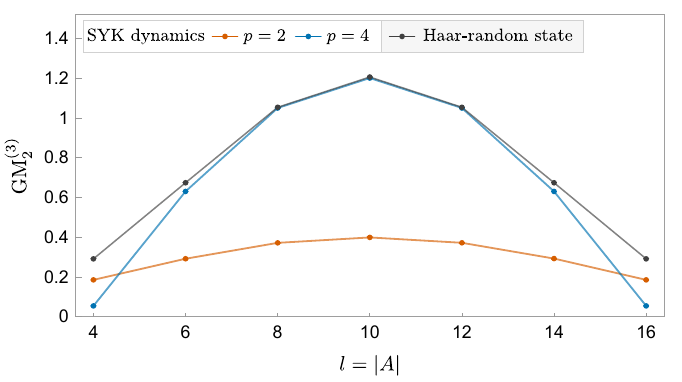}
 \caption{$\mathrm{GM}^{(3)}_2$ for asymmetric partitions at $N=16$ and $m=10$.
 The blocks $A$ and $B$ contain $l$ and $20-l$ Majorana fermions, respectively, so $d_C=64$ throughout.
 The orange ($p=2$) and blue ($p=4$) curves show the SYK results at $\beta J=1$, averaged over $W=[10,40]$ and 64 disorder realizations per model.
 The gray curve shows the average over 256 Haar-random pure states per partition.
 Error bars are smaller than the markers and show one SEM across disorder realizations (SYK) or states (Haar).
 Lines are guides to the eye.}
 \label{fig:syk-imbalance-late}
\end{figure}

Since the dimensions of $C$ and its complement are fixed, the Haar average of $S_2(C)$ is independent of $l$.
The Haar average of $\mathrm{GM}^{(3)}_2$, however, depends on how the complement is divided between $A$ and $B$~\cite{Iizuka:2024pzm,Iizuka:2025ioc}.
Figure~\ref{fig:syk-imbalance-late} compares this average with the late-time values in the two SYK models for $N=16$ and $m=10$.
Each of the three curves reaches its maximum at the symmetric partition $l=m$ and decreases as the blocks become more unequal.

For small imbalances, the late-time GM in the quartic model remains close to the Haar average, as in the symmetric case shown in Figure~\ref{fig:syk-size}(b).
As the imbalance grows, the GM for $p=4$ falls below the Haar curve, with the largest deviations at the endpoints $l=4$ and $l=16$.
In the quadratic model, the GM decreases more gradually and exceeds the value for $p=4$ only at these two points.

To see why these two points are special, note that $B$ contains all the modes on the right at $l=4$, while $A$ contains all the modes on the left at $l=16$.
Since the two states paired in each term of \eqref{eq:syk-long-tfd} have the same energy, we can evolve the TFD state by acting on either copy alone,
\begin{equation}
 |\mathrm{TFD}(t)\rangle=(e^{-2itH_L}\otimes\mathbf{1}_R)|\mathrm{TFD}(0)\rangle=(\mathbf{1}_L\otimes e^{-2itH_R})|\mathrm{TFD}(0)\rangle.
 \label{eq:syk-long-one-sided}
\end{equation}
In either case, the evolution can therefore be implemented by a unitary acting within a single subsystem, leaving both $\mathrm{GM}^{(3)}_2$ and $I_2(A:B)/2$ invariant for each disorder realization.
The deviation from the Haar average and the larger GM in the quadratic model at these endpoints are thus already present in the initial TFD state.

\subsection{Time evolution with a relative shift}
\label{subsec:syk-shift}

In the previous subsection, increasing the imbalance between $A$ and $B$ also reduced the number of mode labels they shared.
To vary this overlap while keeping all three subsystem dimensions fixed, we return to blocks of equal size and shift $B$ relative to $A$, as in the spin-chain configurations of Figure~\ref{fig:shiftedGM22}.

Let $K=N/2$ and $k=m/2$, and denote the complex fermion modes on the two copies by $L_j$ and $R_j$, with $j=1,\ldots,K$.
We take
\begin{equation}
 \begin{gathered}
 A=\{L_1,\ldots,L_k\},\qquad B_d=\{R_{1+[(j+d)\bmod K]}:j=0,\ldots,k-1\},\\
 C_d=(A\cup B_d)^c,\qquad d=0,\ldots,K-1.
 \end{gathered}
 \label{eq:syk-shift-partition}
\end{equation}
The subsystem dimensions in \eqref{eq:syk-long-dimensions} are independent of $d$.
Since the SYK couplings are all-to-all, this shift in mode labels has no interpretation as a spatial distance.

\begin{figure}[!tbh]
 \centering
 \setlength{\parskip}{0pt}
 \begin{minipage}[t]{0.49\linewidth}
  \centering
  \vspace{0pt}
  {\small \textbf{(a)}\enspace $m=6,\ p=2$\par}\vspace{2pt}
  \includegraphics[width=\linewidth]{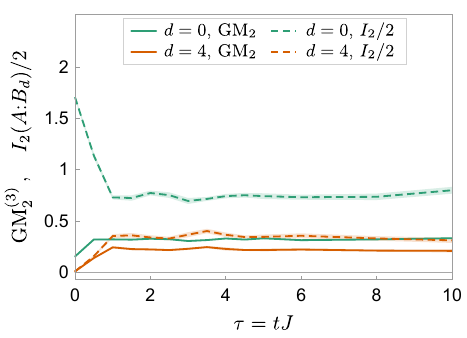}
 \end{minipage}\hfill
 \begin{minipage}[t]{0.49\linewidth}
  \centering
  \vspace{0pt}
  {\small \textbf{(b)}\enspace $m=6,\ p=4$\par}\vspace{2pt}
  \includegraphics[width=\linewidth]{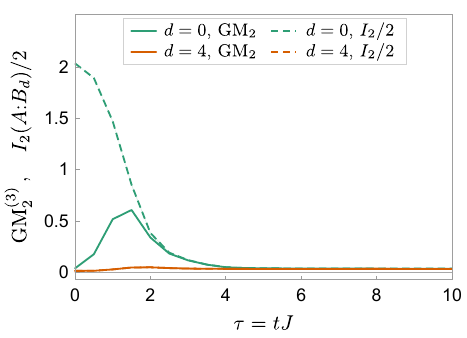}
 \end{minipage}
 \par\vspace{5pt}
 \begin{minipage}[t]{0.49\linewidth}
  \centering
  \vspace{0pt}
  {\small \textbf{(c)}\enspace $m=10,\ p=2$\par}\vspace{2pt}
  \includegraphics[width=\linewidth]{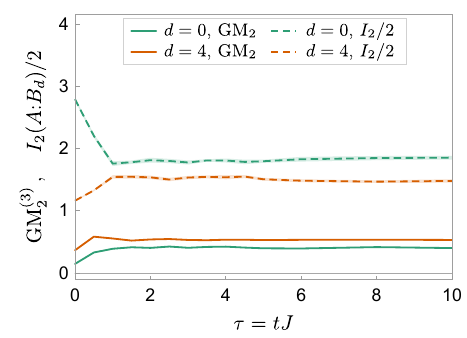}
 \end{minipage}\hfill
 \begin{minipage}[t]{0.49\linewidth}
  \centering
  \vspace{0pt}
  {\small \textbf{(d)}\enspace $m=10,\ p=4$\par}\vspace{2pt}
  \setlength{\unitlength}{\linewidth}
  \includegraphics[width=\linewidth]{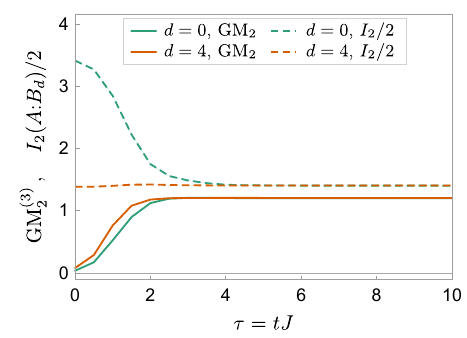}%
  \llap{\begin{picture}(1,0)
   \put(0.52,0.345){\includegraphics[width=0.44\linewidth]{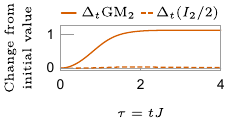}}
   \put(0.44,0.52){\makebox(0,0)[lb]{\footnotesize\textbf{(e)}}}
  \end{picture}}
 \end{minipage}
 \caption{Time evolution of $\mathrm{GM}^{(3)}_2$ (solid) and $I_2(A:B_d)/2$ (dashed) for aligned ($d=0$, green) and shifted ($d=4$, orange) blocks at $N=16$ and $\beta J=1$.
 Each block contains $m=6$ Majorana fermions in the upper row and $m=10$ in the lower row.
 The left and right columns show the quadratic and quartic models, respectively.
 Inset (e) shows the changes in both quantities from their initial values for the shifted blocks in panel (d), evaluated for each disorder realization at intervals of $\Delta\tau=0.05$.
 For each model, all panels use the same 16 disorder realizations.
 Curves show disorder averages, and the shaded bands indicate one SEM at each time.}
 \label{fig:syk-shift-dynamics}
\end{figure}

For the two block sizes $m=6$ and $m=10$ considered in Figure~\ref{fig:syk-dynamics}, we compare aligned blocks ($d=0$) with blocks shifted by four complex fermion modes ($d=4$) at $N=16$ and $\beta J=1$ (Figure~\ref{fig:syk-shift-dynamics}).
For both sizes, this shift minimizes the number of shared labels.
In the quadratic model, the effect of the shift on $\mathrm{GM}^{(3)}_2$ persists up to the latest times shown, with the shifted blocks giving a smaller GM for $m=6$ (Figure~\ref{fig:syk-shift-dynamics}(a)) and a larger one for $m=10$ (Figure~\ref{fig:syk-shift-dynamics}(c)).
In the quartic model, the shift mainly affects the early-time evolution of the GM.
It nearly eliminates the transient peak for $m=6$ (Figure~\ref{fig:syk-shift-dynamics}(b)), whereas for $m=10$ the GM grows to nearly the same value in both configurations (Figure~\ref{fig:syk-shift-dynamics}(d)).

\begingroup
\setlength{\parskip}{3pt plus 1pt minus 2pt}
\setlength{\abovedisplayskip}{5pt plus 2pt minus 3pt}
\setlength{\belowdisplayskip}{5pt plus 2pt minus 3pt}
The mutual information in Figure~\ref{fig:syk-shift-dynamics}(d) is much more sensitive to the shift.
For aligned blocks, the growth of $\mathrm{GM}^{(3)}_2$ is accompanied by a substantial decrease in $I_2/2$, as we saw in Section~\ref{subsec:syk-dynamics}.
For shifted blocks, the GM grows by nearly the same amount while $I_2/2$ changes very little.
This contrast is particularly clear in Figure~\ref{fig:syk-shift-dynamics}(e), which shows the changes in both quantities from their initial values.
Between $\tau=0$ and $\tau=2$, the GM increases by about $1.1$, whereas $I_2/2$ stays within $0.04$ of its initial value at every sampled time in this interval.

To see what this implies for the multi-entropy $S^{(3)}_n$, recall that $S_n(A)$ and $S_n(B_d)$ are time independent.
Using $S_n(AB_d)=S_n(C_d)$ for the pure TFD state, we then find from \eqref{eq:intro-GM} and~\eqref{eq:syk-long-mutual-information} that
\begin{equation}
 \Delta_t\mathrm{GM}^{(3)}_n=\Delta_t S^{(3)}_n+\Delta_t\!\left[\frac{I_n(A:B_d)}{2}\right],\qquad \Delta_t X=X(t)-X(0).
 \label{eq:syk-shift-change}
\end{equation}
This identity holds for each disorder realization at any temperature.
For the aligned blocks in Figure~\ref{fig:syk-shift-dynamics}(d), the decrease in $I_2/2$ compensates for much of the increase in $S^{(3)}_2$.
For the shifted blocks, $S^{(3)}_2$ grows considerably less over the same interval, yet the GM grows by nearly the same amount because $I_2/2$ remains almost constant.

To understand how the initial pattern of entanglement and the choice of partition can suppress the change in mutual information, let us consider the infinite-temperature limit, $\beta=0$.
The initial TFD state then factorizes into Bell pairs between modes with the same label on the two copies.
Each mode label shared by $A$ and $B_d$ thus contributes one Bell pair connecting the two blocks.
Recall that each block contains $k=m/2$ of the $K=N/2$ complex fermion modes on its respective copy.
Counting the shared labels in \eqref{eq:syk-shift-partition} gives
\begin{equation}
 r(d)=(k-d)_++(k+d-K)_+,\qquad (x)_+=\max(x,0).
 \label{eq:syk-shift-overlap}
\end{equation}
The first term counts the shared labels $d+1,\ldots,k$ when $d<k$.
The second arises when $d+k>K$, in which case the cyclic shift brings the labels $1,\ldots,d+k-K$ into $B_d$.

The remaining $k-r(d)$ modes in each block are paired with modes in $C_d$.
Altogether, $r(d)+2[k-r(d)]=2k-r(d)$ Bell pairs connect distinct subsystems, each contributing $\log2$ to the multi-entropy\footnote{Since the initial state is a product of Bell pairs, $\mathrm{GM}^{(3)}_n(0)=0$. By \eqref{eq:intro-GM}, $S_n^{(3)}(0)$ is therefore half the sum of the three ordinary R\'enyi entropies. Each Bell pair connecting two subsystems contributes $\log2$ to the entropy of each of them.}.
We thus obtain
\begin{equation}
 \frac{I_n(A:B_d;0)}{2}=r(d)\log2,\qquad S_n^{(3)}(0)=[2k-r(d)]\log2,\qquad \mathrm{GM}^{(3)}_n(0)=0.
 \label{eq:syk-shift-initial}
\end{equation}
\endgroup
\eqref{eq:syk-shift-overlap} gives a minimum overlap of $r_{\min}=\max(0,2k-K)$.
For the partitions in Figure~\ref{fig:syk-shift-dynamics}, this means that at $\beta=0$ the shift from $d=0$ to $d=4$ removes all three Bell pairs shared by the two blocks when $m=6$.
For $m=10$, however, the blocks are too large to have disjoint sets of labels, and two shared pairs remain even at minimum overlap.

Although the initial TFD state is no longer a product of Bell pairs at $\beta J=1$, the effect of the shift on the initial mutual information remains close to what this counting predicts in the quartic model.
For $m=10$, for instance, the initial values of $I_2/2$ in Figure~\ref{fig:syk-shift-dynamics}(d) are close to $5\log2$ and $2\log2$ for $d=0$ and $d=4$, respectively.

We now return to $\beta=0$ to examine how the GM develops from this initial Bell-pair state.
For the shifted blocks with $m=10$ and $d=4$, Figure~\ref{fig:syk-shift-mechanism}(a) and (b) show the two contributions to $\Delta_t\mathrm{GM}^{(3)}_2$ in \eqref{eq:syk-shift-change}.

\begingroup
\setlength{\intextsep}{8pt plus 2pt minus 2pt}
\begin{figure}[!thb]
 \centering
 \setlength{\parskip}{0pt}
 \begin{minipage}[t]{0.49\linewidth}
  \centering
  \vspace{0pt}
  {\small \textbf{(a)}\enspace $N=16,\ p=2$\par}
  \includegraphics[trim=0 3bp 0 5bp,clip,width=.89\linewidth]{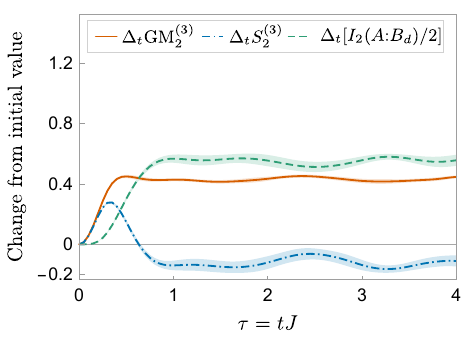}
 \end{minipage}\hfill
 \begin{minipage}[t]{0.49\linewidth}
  \centering
  \vspace{0pt}
  {\small \textbf{(b)}\enspace $N=16,\ p=4$\par}
  \includegraphics[trim=0 3bp 0 5bp,clip,width=.89\linewidth]{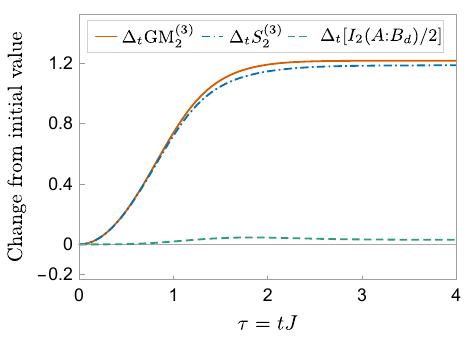}
 \end{minipage}
 \par\vspace{5pt}
 \begin{minipage}[t]{0.49\linewidth}
  \centering
  \vspace{0pt}
  {\small \textbf{(c)}\enspace $N=12,\ 0\leq\tau\leq4$\par}
  \includegraphics[trim=0 3bp 0 5bp,clip,width=.89\linewidth]{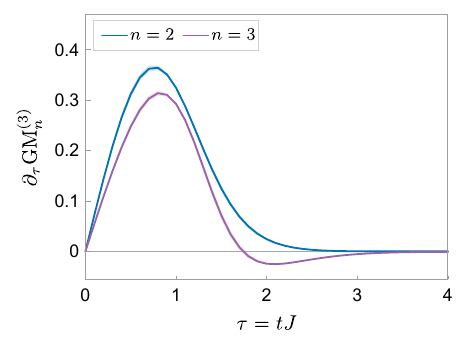}
 \end{minipage}\hfill
 \begin{minipage}[t]{0.49\linewidth}
  \centering
  \vspace{0pt}
  {\small \textbf{(d)}\enspace $N=12,\ 1.5\leq\tau\leq3$\par}
  \includegraphics[trim=0 3bp 0 5bp,clip,width=.89\linewidth]{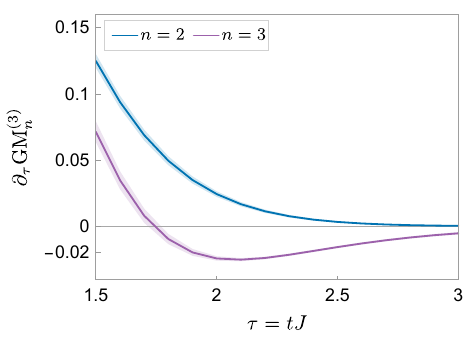}
 \end{minipage}
 \captionsetup{skip=5pt}
 \caption{Growth of the genuine multi-entropy and its dependence on the R\'enyi index for shifted blocks at infinite temperature ($\beta=0$).
 Panels (a) and (b) show the change in $\mathrm{GM}^{(3)}_2$ (orange solid) from its initial value and the contributions from $S^{(3)}_2$ (blue dash-dotted) and $I_2/2$ (green dashed) at $N=16$, $m=10$, and $d=4$.
 Panels (c) and (d) compare $\partial_\tau\mathrm{GM}^{(3)}_n$ for $n=2$ (blue) and $n=3$ (purple) at $N=12$, $p=4$, $m=10$, and $d=3$.
 Panel (d) enlarges the interval $1.5\leq\tau\leq3$ in panel (c), with the horizontal line marking zero.
 We compute the rates by centered differences using the GM at $\tau\pm0.0002$ and plot them at intervals of $0.1$ in $\tau$.
 We evaluate all changes and rates before averaging over 16 disorder realizations for each model and system size.
 Panels (c) and (d) use the same realizations for both indices.
 The shaded bands indicate one SEM at each time.}
 \label{fig:syk-shift-mechanism}
\end{figure}
\endgroup

In the quartic model, the increase in $S^{(3)}_2$ accounts for nearly all of the growth of the GM.
In the quadratic model, $S^{(3)}_2$ also rises at first but soon falls below its initial value.
The GM nevertheless remains positive because the increase in $I_2/2$ more than compensates for this decrease.

Near $\tau=0$, however, the curves for $\Delta_t\mathrm{GM}^{(3)}_2$ and $\Delta_t S^{(3)}_2$ nearly coincide in both models (Figure~\ref{fig:syk-shift-mechanism}(a) and (b)).
Thus, as the GM begins to grow, the change in $I_2/2$ is much smaller than that in $S^{(3)}_2$.

To understand this suppression, recall that the blocks in Figure~\ref{fig:syk-shift-mechanism}(a) and (b) each contain more than half of the modes on their respective copies ($m>N/2$).
The shift $d=4$ minimizes their overlap.
Only $K-k$ mode labels are absent from $A$.
At minimum overlap, $B_d$ contains all of these labels and shares the remaining $r_{\min}=k-(K-k)=2k-K$ labels with $A$.
Thus, for each mode label $j$, at least one of the two modes $L_j$ and $R_j$ belongs to $A\cup B_d$.
At $\beta=0$, every mode in $C_d$ is therefore initially paired with a mode in $A$ or $B_d$.
Tracing out $A$ and $B_d$ leaves the modes in $C_d$ in a product of maximally mixed states, so that $\rho_{C_d}(0)=\mathbf{1}/d_C$.

Recall that $S_n(A)=S_n(B_d)=k\log2$ at all times at infinite temperature.
Using the purity of the full TFD state, we obtain
\begin{equation*}
 \frac{I_n(A:B_d;t)}{2}=k\log2-\frac12 S_n(C_d;t)
 \geq k\log2-\frac12\log d_C=r_{\min}\log2,
\end{equation*}
where the last equality follows from $d_C=2^{2(K-k)}$ and $r_{\min}=2k-K$.
Since $\rho_{C_d}(0)$ is maximally mixed, the initial state saturates this bound, giving
\begin{equation*}
 \Delta_t\!\left[\frac{I_n(A:B_d)}{2}\right]=\frac12\bigl[\log d_C-S_n(C_d;t)\bigr].
\end{equation*}

Since $I_n/2$ is minimal at $\tau=0$, its first derivative vanishes there. A quadratic term in $\tau$, however, is still possible.
The R\'enyi entropy is stationary at the maximally mixed state, so such a term can arise only if $\rho_{C_d}$ itself changes at first order in $\tau$.
To check whether this is the case, we consider the initial time derivatives of the expectation values of product observables $X_L\otimes Y_R$ on $C_d$.
Here $X_L$ and $Y_R$ act only on the qubit factors associated with the modes outside $A$ on the left copy and outside $B_d$ on the right copy, respectively.
At $\beta=0$, the initial TFD state is maximally entangled between the two copies and satisfies
\begin{equation*}
 \langle X_L\otimes Y_R\rangle_0=\frac{1}{2^K}\operatorname{Tr}(XY^{\mathsf T}),
\end{equation*}
where $X$ and $Y$ denote the corresponding operators on a single copy, and the transpose is taken in the occupation-number basis.
Using the one-sided evolution in \eqref{eq:syk-long-one-sided} and the cyclicity of the trace, we then find
\begin{align*}
 \left.\partial_\tau\langle X_L\otimes Y_R\rangle_t\right|_{\tau=0}
 &=\frac{2i}{J\,2^K}\operatorname{Tr}\!\left([H_L,X]Y^{\mathsf T}\right)\\
 &=\frac{2i}{J\,2^K}\operatorname{Tr}\!\left(H_L[X,Y^{\mathsf T}]\right).
\end{align*}
Since $A$ and $B_d$ together cover all $K$ mode labels, the left and right parts of $C_d$ have no labels in common.
Consequently, even when represented on a single copy, $X$ and $Y^{\mathsf T}$ act on disjoint qubit factors and commute.
The derivative thus vanishes for every such product observable.
Since these observables span the operator space on $C_d$, we conclude that $\partial_\tau\rho_{C_d}(0)=0$ for each disorder realization.

We may therefore write $\rho_{C_d}(\tau)=\mathbf{1}/d_C+\delta\rho(\tau)$, with
\begin{equation*}
 \delta\rho(\tau)=\frac{\tau^2}{2}\partial_\tau^2\rho_{C_d}(0)+O(\tau^3).
\end{equation*}
To see how this affects the R\'enyi entropy, we expand $\operatorname{Tr}\rho_{C_d}^n$ about the maximally mixed state.
Since $\operatorname{Tr}\delta\rho=0$, the linear term vanishes, leaving
\begin{equation*}
 \operatorname{Tr}\rho_{C_d}^n=d_C^{1-n}\left[1+\frac{n(n-1)d_C}{2}\operatorname{Tr}\!\left[(\delta\rho)^2\right]+O(\|\delta\rho\|^3)\right].
\end{equation*}
Taking the logarithm and dividing by $1-n$, we obtain
\begin{equation*}
 S_n(C_d;t)=\log d_C-\frac{n d_C}{2}\operatorname{Tr}\!\left[(\delta\rho)^2\right]+O(\|\delta\rho\|^3).
\end{equation*}
The leading correction is thus quadratic in $\delta\rho$ and hence of order $\tau^4$.
Substituting the expansion of $\delta\rho(\tau)$ into the expression above, we find
\begin{equation}
 \Delta_t\!\left[\frac{I_n(A:B_d)}{2}\right]=\frac{n d_C}{16}\operatorname{Tr}\!\left[\bigl(\partial_\tau^2\rho_{C_d}(0)\bigr)^2\right]\tau^4+O(\tau^5).
 \label{eq:syk-shift-mi-onset}
\end{equation}

Combining \eqref{eq:syk-shift-change} and~\eqref{eq:syk-shift-mi-onset}, we see that $\Delta_t\mathrm{GM}^{(3)}_2$ and $\Delta_t S^{(3)}_2$ differ by only $O(\tau^4)$ near $\tau=0$.
This explains the initial agreement between the two curves in Figure~\ref{fig:syk-shift-mechanism}(a) and (b).
The suppression of the initial change in mutual information follows from the Bell-pair structure and the choice of partition and does not require chaotic dynamics.

At $\beta J=1$, the initial state of $C_d$ is no longer maximally mixed, and the argument leading to \eqref{eq:syk-shift-mi-onset} does not guarantee the same $O(\tau^4)$ suppression.
Nevertheless, for the same shifted blocks in the quartic model, $I_2/2$ changes very little as the GM grows at both temperatures (Figures~\ref{fig:syk-shift-dynamics}(d) and (e) and~\ref{fig:syk-shift-mechanism}(b)).
By \eqref{eq:syk-shift-change}, nearly all of this growth can therefore be attributed to the increase in $S^{(3)}_2$.

For the displaced intervals in the holographic CFT studied in Section~\ref{subsubsec:holo-displaced}, the increase in $S^{(3)}$ accounts for the entire growth of the GM at leading order in $1/G_N$, since all three entanglement entropies remain constant.
The two calculations differ, however, in how the GM begins to grow.
In the high-temperature limit, the holographic GM remains constant until the junctions of the geodesic network begin to cross the horizon, after which it exhibits piecewise linear growth.
In the quartic SYK model at $\beta=0$, by contrast, we find no clear initial plateau in $\mathrm{GM}^{(3)}_2$ (Figure~\ref{fig:syk-shift-mechanism}(b)).

In the comparison above, the holographic result is obtained in the limit $n\to1$, whereas the SYK result in Figure~\ref{fig:syk-shift-mechanism}(b) is for $n=2$.
To see how the choice of R\'enyi index affects the evolution of the GM beyond its initial rise, we compare the growth rates at $n=2$ and $n=3$ in the quartic model at $\beta=0$.
As in Figure~\ref{fig:syk-size}(c), we take $N=12$ to keep the nine-replica contraction at $n=3$ tractable.
With $m$ still fixed at $10$, only one complex fermion mode on each copy now belongs to $C_d$, so that $(d_A,d_B,d_C)=(32,32,4)$.
A shift of $d=3$ again minimizes the overlap between the two blocks, which now share four~mode~labels.

The disorder-averaged GM initially grows for both R\'enyi indices (Figure~\ref{fig:syk-shift-mechanism}(c)).
Figure~\ref{fig:syk-shift-mechanism}(d) shows a subsequent interval in which the growth rate is negative at $n=3$ but still positive at $n=2$\footnote{It remains unclear whether the GM in the SYK model continues to grow over this interval in the $n\to1$ limit.}.

\section{Discussion}
\label{sec:discussion}
In our companion paper~\cite{Anegawa:2026yee}, we showed that the
multi-entropy can probe the growth of the Einstein-Rosen bridge
even after all the entanglement entropies of a fixed partition
have saturated. For aligned intervals $A$ and $B$ on opposite
boundaries of the holographic CFT, we found a regime in which
$\mathrm{GM}^{(3)}$ grows linearly in time while the mutual information remains constant.
For the same setup in the fermion chains and the SYK model, however, 
we did not find a clear time interval in which $\mathrm{GM}^{(3)}_2$
continued to grow after $I_2(A:B)$ had saturated. 

The situation changes when we shift one block relative to the other in the spatially partitioned SYK model, as shown in Section~\ref{subsec:syk-shift}.
In the quartic model, we find that $\mathrm{GM}^{(3)}_2$ can grow while the mutual information between $A$ and the shifted block $B_d$ remains nearly constant.
To see the role of the shift, write the complement of $A\cup B_d$ as $C_d=C_L\cup C_R$, with one component on each copy.
Since the TFD state is pure and each copy remains thermal, $\Delta_t I_n(C_L:C_R)=\Delta_t I_n(A:B_d)$, where $\Delta_t X=X(t)-X(0)$.
At infinite temperature, the initial TFD state consists of Bell pairs between modes with the same label on the two copies.
If each block contains more than half of the modes on its copy and the overlap in mode labels is minimized, no Bell pair connects $C_L$ and $C_R$.
Since $I_2(C_L:C_R;0)=0$, we have $I_2(C_L:C_R;t)=\Delta_t I_2(A:B_d)$.
The short-time expansion in \eqref{eq:syk-shift-mi-onset} then implies that the initial growth of $I_2(C_L:C_R)$ is suppressed in both the quadratic and quartic models.
Our numerical results show that $I_2(C_L:C_R)$ subsequently grows significantly in the quadratic model but remains small in the quartic model (Figure~\ref{fig:syk-shift-mechanism}(a) and (b))\footnote{It was noted in \cite{Hosur:2015ylk} that in the quartic SYK model at infinite temperature, the von Neumann mutual information between an input qubit and an output qubit with a different label remains very small throughout the time evolution.}.
In this regard, the quartic SYK model resembles the holographic CFT with displaced intervals studied in Section~\ref{subsubsec:holo-displaced}, where the mutual information $I(C_L:C_R)$ vanishes at leading order in $1/G_N$ at all times.

For time-reflection symmetric holographic states, the genuine multi-entropy satisfies
the following upper bound~\cite{Bao:2018gck,Ju:2025eyn,Ju:2026zbu},
\begin{equation}
 \mathrm{GM}^{(3)}(A:B:C)
 \leq \frac{1}{2}\min\{I(A:B),I(B:C),I(C:A)\}.
\end{equation}
We find that this bound also holds throughout the time evolution
in both BTZ examples considered in this paper and is saturated
at late times to leading order in the high-temperature limit. The analogous bound for the second R\'enyi counterparts also holds
at infinite temperature in both the spin chains and the SYK model.
At finite temperature, however, we find violations of this bound
in the free hopping model. Interestingly, in the SYK model, the disorder-averaged quantities satisfy the bound even at finite temperature in all the cases
we examined, albeit individual disorder realizations can
violate it. It would be interesting to understand under what conditions
this bound holds beyond holography.

In our holographic calculation,
we have assumed the shortest extremal geodesic
network. In particular, when the two overlaps have different widths, we find two stages of linear growth (Section~\ref{subsubsec:holo-displaced}).
The growth rate of $\mathrm{GM}^{(3)}$ doubles when the second pair
of junctions of the four-vertex network crosses the horizon. If we assumed the multiway maximin prescription instead, however, it is unclear whether the prescription reproduces this doubling, since it may give a smaller value for $S^{(3)}$
than the extremal four-vertex network. A more fundamental difficulty arises even in the static case. For integer $n>2$, a trivalent junction in the quotient cannot be
lifted to a smooth bulk geometry with the full replica
symmetry~\cite{Penington:2022dhr,Gadde:2024taa}.
While this does not affect the CFT calculations around $n=1$ so far, it is unclear how to
justify the analytic continuation to $n=1$ along the lines of
Lewkowycz and Maldacena~\cite{Lewkowycz:2013nqa}.
Deriving the holographic prescription for the multi-entropy,
particularly for time-dependent states, remains an open problem.

The choice of prescription is also relevant to the bound on the
wormhole probing time recently obtained in~\cite{Anegawa:2026hjf}. Assuming that multiway maximin selects
a regular extremal network, they showed that in the BTZ black hole
this time is at most of the order of the system size, irrespective
of the number of parties. It is likely that there is a similar limitation for other probes defined by minimizing the area of codimension-two surfaces whenever there is a
competing surface entirely outside the horizon. A promising probe at much later times is the volume of the
entanglement wedge polygon~\cite{Fujiki:2026ucr}, as like the holographic complexity. 
In our high-temperature TFD setup, the volume of the entanglement
wedge polygon continues to grow forever as long as the semiclassical picture is valid if each subsystem occupies less than half the system. This condition is consistent with previous results on multi-partite
entanglement in Haar-random states and  holography~\cite{Li:2025nxv,Iizuka:2025ioc,Iizuka:2025caq,Iizuka:2025pqq,Anegawa:2025prn,Anegawa:2026yee}. Identifying the boundary dual of such objects would help us understand whether
``multi-partite entanglement is enough''.

\section*{Acknowledgments}
We thank Norihiro Iizuka and Tadashi Takayanagi for fruitful discussions. T.A.~is supported by JSPS KAKENHI Grant No.~26K17161. A.M.~is supported by Grant-in-Aid for JSPS Fellows 26KJ0186. K.T.~is supported by JSPS KAKENHI Grant No.~26K07072. We used OpenAI's GPT-6.2 Astra to assist with the analytic
derivation of the four-vertex solution. We also used
OpenAI's ChatGPT and Anthropic's Claude to assist with
coding for numerical calculations, the preparation of
several figures, and manuscript editing.
We independently reviewed and verified all AI-assisted work,
including the derivation, code, figures, and text.
We take full responsibility for the content of this manuscript.

\appendix
\section{The four-vertex network in embedding space}
\label{app:displaced-embedding}

In this appendix, we construct the four-vertex network of
Section~\ref{subsubsec:holo-displaced} analytically in the large-$r_+$ limit
and compute its length. We also confirm that the approximation is
self-consistent. In Appendix~\ref{app:four-vertex-numerics}, we check the
result by solving the junction conditions numerically at finite $r_+$.

\subsubsection*{Decomposition of the four-vertex network into two trees}
Recall that the angular ranges of $A$ and $B$ overlap in two regions of
widths $L+d-2\pi$ and $L-d$, shown in
Figure~\ref{fig:holo-displaced-two-vertex}(b) and (c), respectively. Let us
first consider the former and denote its width by $\Delta\phi$, so that the
results below also apply to the latter. We choose the origin of $\phi$ on
the covering space such that the endpoints of the overlap are at
$\phi=\mp\Delta\phi/2$.
In the embedding coordinates \eqref{eq:holo-btz-embedding}, the boundary
points $P=\lim_{r_b\to\infty}X/r_b$ at $\phi=-\Delta\phi/2$ on the left
boundary and at $\phi=\Delta\phi/2$ on the right boundary are given by
\begin{align}
 r_+ P_L &=
 \left(\cosh\tfrac{r_+\Delta\phi}{2},\ \sinh(r_+t_L),\
      -\sinh\tfrac{r_+\Delta\phi}{2},\ -\cosh(r_+t_L)\right),\nonumber\\
 r_+ P_R &=
 \left(\cosh\tfrac{r_+\Delta\phi}{2},\ \sinh(r_+t_R),\
       \sinh\tfrac{r_+\Delta\phi}{2},\ \cosh(r_+t_R)\right).
 \label{eq:displaced-local-endpoints}
\end{align}
We take $t_L$ and $t_R$ to increase towards the future on each boundary.
Since $P_L^3$ and $P_R^3$ have opposite signs, the inner product
depends on the sum of the boundary times,
\begin{align}
 -r_+^2P_L\cdot P_R
 &=\cosh(r_+\Delta\phi)+\sinh(r_+t_L)\sinh(r_+t_R)
                         +\cosh(r_+t_L)\cosh(r_+t_R)\nonumber\\
 &=\cosh(r_+\Delta\phi)+\cosh\!\big[r_+(t_L+t_R)\big].
 \label{eq:displaced-boundary-product}
\end{align}
In what follows, we set $t_L=t_R=t$. For the other overlap, the roles of the
left and right boundaries are exchanged; this flips the sign of $X^3$ and
does not change the inner products.

\begin{figure}[t]
 \centering
 \includegraphics[width=.95\linewidth]{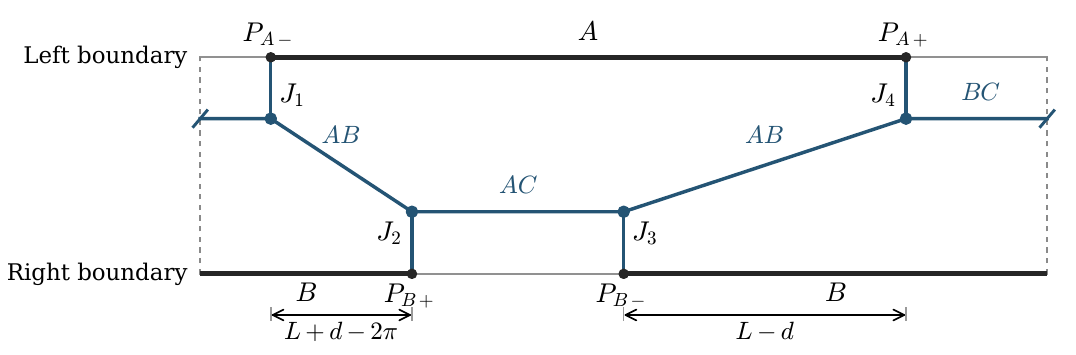}
 \caption{Four-vertex geodesic network for displaced intervals, shown
 schematically over one angular period of the BTZ covering space.
 The arrows indicate the widths of the two overlaps. The vertical
 dashed lines are identified, so the two portions marked by slashes
 form a single $BC$ segment.}
 \label{fig:displaced-endpoints-cover}
\end{figure}

Let us go back to the coordinate in which $A$ is centered at $\phi=0$. We
choose the images of the endpoints as in
Figure~\ref{fig:displaced-endpoints-cover}, where $P_{B+}$ is at
$\phi=d+L/2-2\pi$, so that the four endpoints are ordered as
$P_{A-},P_{B+},P_{B-},P_{A+}$ in the direction of increasing $\phi$. We
denote the junctions attached to them by $J_1,J_2,J_3,J_4$, respectively.
The segments $J_1J_2$ and $J_3J_4$ are the $AB$ segments, which separate the
bulk regions homologous to $A$ and $B$. Let us consider the $AC$ segment
connecting $J_2$ and $J_3$. Its length is determined by the inner product
\begin{align}
 -2J_2\cdot J_3={}&(J_2^0-J_2^2)(J_3^0+J_3^2)
                  +(J_2^0+J_2^2)(J_3^0-J_3^2)\nonumber\\
                  &+2(J_2^1J_3^1-J_2^3J_3^3).
 \label{eq:displaced-angular-product}
\end{align}
The first term on the right-hand side is
$(r_{J_2}r_{J_3}/r_+^2)e^{r_+(\phi_{J_3}-\phi_{J_2})}$.
This term dominates at large $r_+$. We keep only this term and justify the
approximation at the end of this appendix.
Using $L(J_2,J_3)=\operatorname{arccosh}(-J_2\cdot J_3)$, we obtain
\begin{align}
 L(J_2,J_3)&\simeq\log(-J_2\cdot Q_+)+\log(-J_3\cdot Q_-),
 & Q_\pm&=(1,0,\pm1,0).
 \label{eq:displaced-angular-logs}
\end{align}
In \eqref{eq:displaced-angular-logs}, the dependence on $J_2$ enters only
through the first term, $\log(-J_2\cdot Q_+)$. This is nothing but the
$J_2$-dependent part of the regulated length \eqref{eq:embedding-lengths} of
the geodesic connecting $J_2$ and the boundary point $Q_+$,
\[
 L(J_2,Q_+)=\log(2r_b)+\log(-J_2\cdot Q_+).
\]
Therefore, as far as the junction condition at $J_2$ is concerned, we can
replace the $AC$ segment by the geodesic from $J_2$ to $Q_+$. Similarly, at
$J_3$ we can replace it by the geodesic from $J_3$ to $Q_-$.

The $BC$ segment crosses the line of the identification $\phi\sim\phi+2\pi$
in Figure~\ref{fig:displaced-endpoints-cover}; on the covering space, it
connects $J_4$ and the image of $J_1$ at $\phi_{J_1}+2\pi$.
Since $-J_1\cdot Q_-=J_1^0+J_1^2=(r_{J_1}/r_+)e^{r_+\phi_{J_1}}$,
the shift adds $2\pi r_+$ to $\log(-J_1\cdot Q_-)$.
This constant contributes to the total length but does not affect the
junction conditions. If we instead place the cut across the $AC$ segment,
the same constant appears in the length of the $AC$ segment.

\subsubsection*{Location of the junctions}
\begin{figure}[!tp]
 \centering
 \includegraphics[width=.82\linewidth]{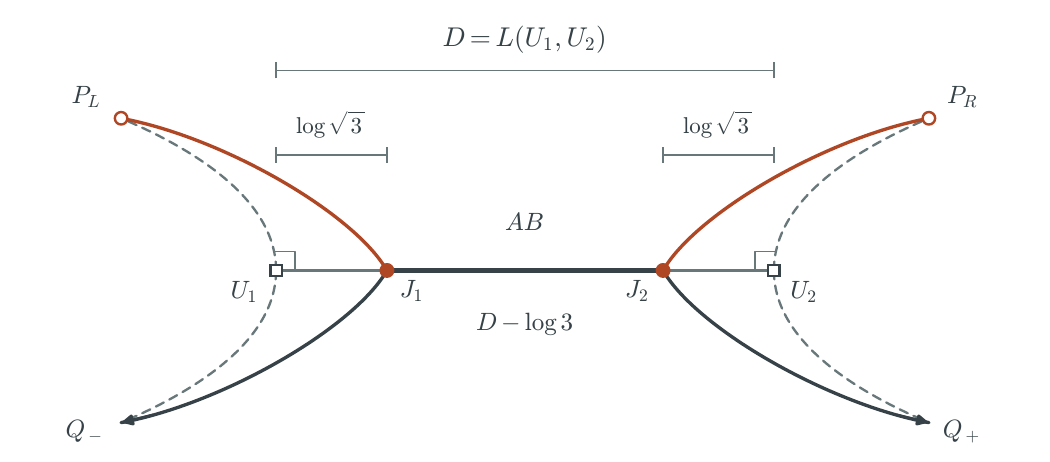}
\caption{Geodesic network for one angular overlap. The dashed
 geodesics are anchored at $(P_L,Q_-)$ and $(P_R,Q_+)$.
 Their common perpendicular intersects them at $U_1$ and $U_2$.
 The junctions $J_1$ and $J_2$ lie on $U_1U_2$, at a proper distance
 $\log\sqrt3$ from $U_1$ and $U_2$, respectively. The solid lines are the
 five segments of the two-vertex tree.}
 \label{fig:displaced-embedding-pair}
\end{figure}

We can now apply the results of Section~\ref{subsec:holo-embedding-space}
for the two-vertex tree to each overlap separately. For the first overlap,
the two complete geodesics connect $(P_L,Q_-)$ and $(P_R,Q_+)$, and the $AB$
segment lies on their common perpendicular, as shown in
Figure~\ref{fig:displaced-embedding-pair}.

The remaining boundary inner products are
\begin{align*}
 -r_+P_L\cdot Q_-=-r_+P_R\cdot Q_+ &= e^{-r_+\Delta\phi/2},\\
 -r_+P_L\cdot Q_+=-r_+P_R\cdot Q_- &= e^{r_+\Delta\phi/2},
 &-Q_-\cdot Q_+&=2 .
\end{align*}
Let $D=L(U_1,U_2)$ be the length of the common perpendicular of the two
geodesics. Substituting the above inner products into
\eqref{eq:embedding-common-perpendicular}, we obtain
\begin{align}
 \cosh D
 &=\frac{\sqrt{(-r_+^2P_L\cdot P_R)(-Q_-\cdot Q_+)}
             +\sqrt{(-r_+P_L\cdot Q_+)(-r_+P_R\cdot Q_-)}}
            {\sqrt{(-r_+P_L\cdot Q_-)(-r_+P_R\cdot Q_+)}}\nonumber\\
 &=e^{r_+\Delta\phi}
   +e^{r_+\Delta\phi/2}
       \sqrt{2\cosh(r_+\Delta\phi)+2\cosh(2r_+t)} .
 \label{eq:displaced-foot-distance}
\end{align}
Note that this expression is exact for the geodesics connecting $(P_L,Q_-)$
and $(P_R,Q_+)$. At large $r_+$ with $\Delta\phi>0$ fixed, it reduces to
\begin{align}
 \cosh D
 &\simeq e^{r_+\Delta\phi}
       \left[1+\sqrt{1+e^{r_+(2t-\Delta\phi)}}\right].
 \label{eq:holo-extremal-overlap}
\end{align}

Both junctions lie on $U_1U_2$, at a proper distance $\log\sqrt3$ from $U_1$
and $U_2$, respectively, and hence their separation is
$\ell=L(J_1,J_2)=D-\log3$. To determine their angular positions, let $v$ be
the unit tangent vector at $J_1$ pointing towards $J_2$. By
\eqref{eq:embedding-boundary-tangent}, the unit tangent vector of the
geodesic from $J_1$ to $Q_-$ is $Q_-/(-J_1\cdot Q_-)-J_1$. Since the two
segments meet at the angle $2\pi/3$ and $v\cdot J_1=0$, we have $v\cdot
Q_-=(J_1\cdot Q_-)/2$. Taking the inner product of
$J_2=J_1\cosh\ell+v\sinh\ell$ with $Q_-$, we find
\begin{align}
 e^{r_+(\phi_{J_2}-\phi_{J_1})}
 =\frac{-J_2\cdot Q_-}{-J_1\cdot Q_-}
 &=\cosh\ell+\tfrac12\sinh\ell
  =\cosh D-\tfrac12\sinh D .
 \label{eq:displaced-junction-angle}
\end{align}
In the first equality, we used the symmetry under the reflection
$(X^2,X^3)\mapsto(-X^2,-X^3)$ for $t_L=t_R$, which exchanges $J_1$ and
$J_2$; hence the two junctions have the same radius and opposite angular
coordinates. From \eqref{eq:displaced-foot-distance} and
\eqref{eq:displaced-junction-angle}, the angular separation of the junctions
at leading order in $r_+$ is $\Delta\phi$ for $2t<\Delta\phi$ and
$t+\Delta\phi/2$ for $2t>\Delta\phi$. In the latter case, each junction is
displaced by the angle $(t-\Delta\phi/2)/2$ beyond the corresponding
boundary endpoint.

\subsubsection*{Length of the four-vertex network}
At $J_1$, \eqref{eq:embedding-pair-product} gives $(-J_1\cdot P_L)(-J_1\cdot
Q_-)=(2/3)(-P_L\cdot Q_-)$. Therefore, the sum of the regulated length of
the leg from $P_L$ to $J_1$ and the $J_1$-dependent part of the length of
the $BC$ segment is
\begin{align}
 L(J_1,P_L)+\log(-J_1\cdot Q_-)
 &=\log\!\left[\tfrac{4r_b}{3}(-P_L\cdot Q_-)\right]
  =\log\frac{4r_b}{3r_+}-\frac{r_+\Delta\phi}{2}.
 \label{eq:displaced-leg-count}
\end{align}
We obtain the same value at $J_2$. Adding the length $D-\log3$ of the $AB$
segment, we find the contribution of one overlap,
\begin{align}
 2\left(\log\frac{4r_b}{3r_+}-\frac{r_+\Delta\phi}{2}\right)
 +D-\log3
 =2\log\frac{r_b}{r_+}-r_+\Delta\phi+D+\log\frac{16}{27}.
 \label{eq:displaced-pair-count}
\end{align}
Summing over both overlaps and including the winding contribution,
we find for the network in Figure~\ref{fig:holo-displaced-two-vertex}(a)
\begin{align}
 \mathcal L_{\rm cyc}(t)\simeq 2\pi r_+
   +\sum_{\text{two overlaps}}
    \left[2\log\frac{r_b}{r_+}+\log\frac{16}{27}
          +D-r_+\Delta\phi\right].
\end{align}
Here $D$ and $\Delta\phi$ are those of each overlap. The time dependence
enters only through $D$. From \eqref{eq:holo-extremal-overlap}, we obtain
\begin{align}
 D(t)-D(0)\simeq
 \log\!\left[\frac{1+\sqrt{1+e^{r_+(2t-\Delta\phi)}}}{2}\right].
\end{align}
Thus the transition takes place within a time interval of order $1/r_+$
around $2t=\Delta\phi$. Away from this interval,
\eqref{eq:displaced-foot-distance} gives
\begin{align}
 D\simeq
 \begin{cases}
    r_+\Delta\phi+\log4, & 2t<\Delta\phi,\\
    r_+(t+\Delta\phi/2)+\log2, & 2t>\Delta\phi .
 \end{cases}
\end{align}
The term of order $r_+$ in $D-r_+\Delta\phi$ vanishes for
$2t<\Delta\phi$ and equals $r_+(t-\Delta\phi/2)$ for $2t>\Delta\phi$.
Since $S(A)$, $S(B)$ and $S(C)$ are time independent in this phase,
the change in $\mathrm{GM}^{(3)}$ follows directly from the change in
the network length,
\begin{align}
 &4G_N\!\left[\mathrm{GM}^{(3)}(t)-\mathrm{GM}^{(3)}(0)\right]\nonumber\\
 &\qquad=r_+\left[
 \max\!\left\{0,t-\frac{L+d-2\pi}{2}\right\}
 +\max\!\left\{0,t-\frac{L-d}{2}\right\}\right]
 +\mathcal O(r_+^0).
 \label{eq:holo-extremal-growth}
\end{align}
At $t=0$, the terms of order $r_+^0$ from the two overlaps sum to
$12\log(2/\sqrt3)$,
in agreement with $\mathrm{GM}^{(3)}(0)\simeq4\kappa$ in
\eqref{eq:holo-displaced-static-GM}.

\subsubsection*{Validity of the large-$r_+$ approximation}
Finally, let us estimate the terms neglected in
\eqref{eq:displaced-angular-product}. We first determine the radial
positions of the junctions. On the complete geodesic
\eqref{eq:embedding-complete-geodesic} connecting $r_+P_L$ and $Q_-$, the
condition \eqref{eq:embedding-perpendicular-stationarity} implies that $U_1$
is located at $e^{4s}=2/[\cosh(r_+\Delta\phi)+\cosh(2r_+t)]$, from which we
find $(U_1^0+U_1^2)^2=1/(\cosh D-e^{r_+\Delta\phi})$.
Taking the inner product of $U_1=(2J_1-v)/\sqrt3$ with $Q_-$ and
using \eqref{eq:displaced-junction-angle}, we obtain
\begin{align}
 \frac{r_{J_1}^2}{r_+^2}
 =(J_1^0+J_1^2)(J_1^0-J_1^2)
 =\frac{4}{3}\,
   \frac{\cosh D-\tfrac12\sinh D}{\cosh D-e^{r_+\Delta\phi}} .
\end{align}
The ratio $r_{J_1}^2/r_+^2$ remains finite around $2t=\Delta\phi$, and at
large $r_+$ it approaches $4/3$ for $2t<\Delta\phi$ and $2/3$ for
$2t>\Delta\phi$. Namely, the junctions move from the exterior to the
interior of the black hole. As a consequence, the logarithm of the first
term in \eqref{eq:displaced-angular-product} is
$r_+(\phi_{J_3}-\phi_{J_2})+\mathcal O(r_+^0)$, while the ratio of the
second term to the first is $e^{-2r_+(\phi_{J_3}-\phi_{J_2})}$.

To evaluate the last term in \eqref{eq:displaced-angular-product},
we use the position of $J_1$ on the common perpendicular,
$J_1=[(2-\coth D)U_1+U_2/\sinh D]/\sqrt3$. The reflection relating
the two geodesics gives $U_2^1=U_1^1$ and $U_2^3=-U_1^3$. Hence
\begin{align}
 \frac{J_1^1}{J_1^0+J_1^2}
 &=\frac{e^{r_+\Delta\phi/2}}{2}
       \left(2-\tanh\tfrac{D}{2}\right)\sinh(r_+t),\\
 \frac{J_1^3}{J_1^0+J_1^2}
 &=-\frac{e^{r_+\Delta\phi/2}}{2}
       \left(2-\coth\tfrac{D}{2}\right)\cosh(r_+t).
\end{align}
The origins of $\phi$ used for the two overlaps differ by $\pi$. Expressing
$J_2$ and $J_3$ in the same coordinates, we find that the ratio of the last
term in \eqref{eq:displaced-angular-product} to the first contains the
factor
$e^{-\pi r_+}e^{r_+(L+d-2\pi)/2}e^{r_+(L-d)/2}=e^{-r_+(2\pi-L)}$.
At leading order in $e^{-D}$ the time dependence cancels through
$\sinh^2(r_+t)-\cosh^2(r_+t)=-1$. The corrections from
$\tanh(D/2)$ and $\coth(D/2)$ are of order $e^{-D}$ for the
respective overlaps.
The short overlap, of width $L+d-2\pi$, has the smaller value of $D$.
Using \eqref{eq:displaced-foot-distance}
for this overlap, we find that the ratio is of order
\begin{align}
 \exp\!\left[-r_+\left(2\pi-L
       -\max\left\{0,t-\tfrac{L+d-2\pi}{2}\right\}\right)\right].
\end{align}
The expression in parentheses is positive in the region where the
four-vertex network is strictly shorter than the exterior loop with a
complementary cap. The same estimate holds for the $BC$ segment after
the angular identification. This justifies \eqref{eq:displaced-angular-logs}
for both segments as long as the four-vertex network is dominant.

Therefore, the above solution is self-consistent at large $r_+$ in the
regime where the four-vertex network dominates. As we show in
Appendix~\ref{app:four-vertex-numerics}, the numerical solution indeed
approaches it as $r_+$ increases.

\section{Numerical check of the four-vertex solution}
\label{app:four-vertex-numerics}

In Appendix~\ref{app:displaced-embedding}, we constructed the four-vertex
network analytically in the large-$r_+$ limit. Here we check this result by
solving the junction conditions numerically at finite $r_+$, keeping the
exact lengths of the $AC$ and $BC$ segments and varying the four junctions
independently. We find that the numerical solution approaches the analytic
one as $r_+$ increases.

We label the boundary endpoints $P_i$ in the order
$P_{A-},P_{B+},P_{B-},P_{A+}$, using the image of $P_{B+}$ at
$\phi=d+L/2-2\pi$. To account for the winding, we take $J_5$ to be
the image of $J_1$ at $\phi_{J_1}+2\pi$ and $J_0$ the image of $J_4$
at $\phi_{J_4}-2\pi$.

As in Section~\ref{subsec:holo-embedding-space}, the lengths of the legs are
given by \eqref{eq:embedding-lengths} and those of the internal segments by
$L(J_i,J_j)=\operatorname{arccosh}(-J_i\cdot J_j)$. The total length is thus
\begin{align}
 \mathcal L_{\rm cyc}-4\log(r_b/r_+)
 &=\sum_{i=1}^4\log(-2r_+J_i\cdot P_i)
       +\sum_{i=1}^4 L(J_i,J_{i+1}).
 \label{eq:four-vertex-numeric-length}
\end{align}
We extremize this expression with respect to the four junctions $J_i$,
imposing the constraints $J_i\cdot J_i=-1$ by adding the Lagrange multiplier
terms $\tfrac12\sum_i\lambda_i(J_i\cdot J_i+1)$. The stationarity conditions
are
\begin{align}
 \lambda_iJ_i&=\frac{P_i}{-J_i\cdot P_i}
   +\sum_{j=i\pm1}\frac{J_j}{\sinh L(J_i,J_j)},&
 \lambda_i&=1+\sum_{j=i\pm1}\coth L(J_i,J_j).
 \label{eq:four-vertex-numeric-equations}
\end{align}
Here the second equation follows from the first by contracting it with
$J_i$. The components of the first equation tangent to the hyperboloid are
equivalent to the junction condition \eqref{eq:embedding-junction}.

We parametrize each junction by three independent coordinates on the
hyperboloid that are regular at the horizon. Starting from the solution at
$t=0$ with the four junctions perturbed independently, we follow the
solution up to $t=\pi/2$ at 61 equally spaced times and refine the roots
with 100-digit arithmetic. For $r_+=8$ with the parameters of
Figure~\ref{fig:displaced-networks-and-gm}, we also solve
\eqref{eq:four-vertex-numeric-equations} directly for the 16 embedding
coordinates and the four Lagrange multipliers. The total lengths obtained by
the two methods agree within $5.1\times10^{-13}$ at all the sampled times.

In Table~\ref{tab:four-vertex-el}, we compare the numerical solution with
the analytic solution of Appendix~\ref{app:displaced-embedding}, which we
call the two-vertex approximation, for $L=3\pi/2$ and $d=5\pi/6$ at the
second transition time $t=(L-d)/2=\pi/3$. For each of the two overlaps,
$\Delta\phi=L+d-2\pi$ and $\Delta\phi=L-d$, we evaluate the length
$L(U_1,U_2)$ of the common perpendicular by
\eqref{eq:displaced-foot-distance}. Including the terms of order $r_+^0$ in
\eqref{eq:displaced-pair-count}, the analytic result is
\begin{align}
 \mathcal L_{\rm cyc}-4\log(r_b/r_+)
 \ \simeq\ 2\pi r_+
 +\sum_{\text{two overlaps}}
   \big[L(U_1,U_2)-r_+\Delta\phi+\log(16/27)\big].
 \label{eq:four-vertex-numeric-comparison}
\end{align}
\begin{table}[!t]
 \centering
 \caption{Absolute errors of the two-vertex approximation at
 $L=3\pi/2$, $d=5\pi/6$, $t=\pi/3$. The last two columns give the
 maxima over the eight segments and over the four junctions, respectively.}
 \label{tab:four-vertex-el}
 \smallskip
 \small
 \begin{tabular}{@{}rccc@{}}
 \toprule
 $r_+$ & Total length & Individual segment length & Junction radius $r_J/r_+$\\
 \midrule
 4  & $5.22\times10^{-3}$  & $8.17\times10^{-3}$  & $1.39\times10^{-3}$\\
 8  & $1.10\times10^{-4}$  & $1.16\times10^{-4}$  & $2.95\times10^{-5}$\\
 12 & $1.74\times10^{-6}$  & $1.75\times10^{-6}$  & $4.63\times10^{-7}$\\
 16 & $2.64\times10^{-8}$  & $2.64\times10^{-8}$  & $7.05\times10^{-9}$\\
 24 & $6.08\times10^{-12}$ & $6.08\times10^{-12}$ & $1.62\times10^{-12}$\\
 32 & $1.40\times10^{-15}$ & $1.40\times10^{-15}$ & $3.73\times10^{-16}$\\
 \bottomrule
 \end{tabular}
\end{table}

\begin{figure}[!t]
 \centering
 \includegraphics[width=.94\linewidth]{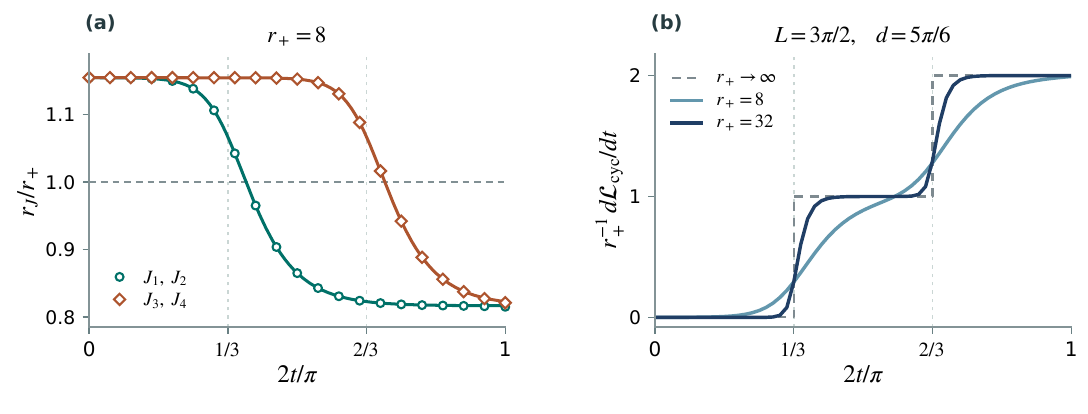}
 \caption{Time evolution for $L=3\pi/2$ and $d=5\pi/6$. (a) Junction
 radii at $r_+=8$ from the numerical solution (points) and the
 two-vertex approximation (curves). The dashed line marks the horizon.
 (b) Slope of the total length at $r_+=8,32$ and its large-$r_+$ limit
 in \eqref{eq:holo-displaced-cycle-ext}. The vertical lines mark
 $2t=\pi/3,\,2\pi/3$.}
 \label{fig:four-vertex-el}
\end{figure}

For $r_+=8$, the left-hand side of \eqref{eq:four-vertex-numeric-comparison}
is $55.6907188$ numerically, while the two-vertex approximation gives
$55.6906084$. The errors of the two $AB$ segments have opposite signs. As
shown in the third column of Table~\ref{tab:four-vertex-el}, the error of
each segment also decreases as $r_+$ increases.

The two horizon crossings can also be seen in
Figure~\ref{fig:four-vertex-el}(a). At $r_+=8$ and $t=\pi/4$, between
the two crossings, the numerical solution gives $r_J/r_+=0.864953$
for $J_1,J_2$ and $1.152532$ for $J_3,J_4$.
Thus only the junctions in the short overlap have crossed the horizon.
Figure~\ref{fig:four-vertex-el}(b)
shows the corresponding change in the slope of the total length.
At $r_+=32$, the values of $r_+^{-1}d\mathcal L_{\rm cyc}/dt$ at
$2t/\pi=1/6,\,1/2,\,5/6$ are $2.64\times10^{-8}$, $0.999770$ and
$1.999770$, respectively, in agreement with the large-$r_+$ slopes
$0$, $1$ and $2$.
Note that these results are for the extremal four-vertex network
continuously connected to the one at $t=0$. Its length is compared with
those of the other networks in Section~\ref{subsubsec:holo-displaced}.
\bibliographystyle{JHEP}
\bibliography{reference.bib}
\end{document}